\documentclass[11pt]{article}
\usepackage[margin=2.5cm]{geometry}
\PassOptionsToPackage{numbers}{natbib}
\usepackage{amsmath,amssymb,graphicx,booktabs,natbib,xcolor,hyperref,caption,subcaption,tikz,algorithm,algpseudocode,float,needspace}
\usepackage{array}
\usepackage{pgfplots}\pgfplotsset{compat=1.17}\usepgfplotslibrary{fillbetween}
\usetikzlibrary{positioning,arrows.meta,fit,backgrounds,calc,decorations.pathreplacing}
\hypersetup{colorlinks=true,linkcolor=black,citecolor=black,urlcolor=black}

\newcommand{\CTG}{C_T^{G}}
\newcommand{\sinsq}{\langle\sin^2\theta\rangle}
\newcommand{\bz}{\boldsymbol z}

\newcommand{\NTotal}{2,188}
\newcommand{\NCensored}{527}
\newcommand{\NFirstRound}{1,877}
\newcommand{\NSecondRound}{311}
\newcommand{\NUsable}{1,776}
\newcommand{\BugPct}{56}
\newcommand{\VOneErr}{$2.3\times10^{-13}$}
\newcommand{\VThreeSlope}{6.22 / 6.21 / 6.21}
\newcommand{\VThreeAlz}{-2.05$^\circ$ / -4.10$^\circ$}
\newcommand{\VThreeAlzT}{-2.08$^\circ$ / -4.15$^\circ$}
\newcommand{\VFourLift}{0.9}
\newcommand{\VFourThrust}{0.9}
\newcommand{\VFiveErr}{3}
\newcommand{\VSixA}{0.8}
\newcommand{\VSixB}{1.6}
\newcommand{\VSixC}{3.2}
\newcommand{\VEightS}{1.8}
\newcommand{\VEightF}{1.4}
\newcommand{\VNineRms}{0.0077}
\newcommand{\SAll}{0.75}
\newcommand{\SZeroLolo}{0.860}
\newcommand{\LoloMOneL}{0.746}
\newcommand{\LoloMOneK}{0.803}
\newcommand{\LoloMTwo}{0.880}
\newcommand{\SZeroBlindA}{0.81}
\newcommand{\SZeroBlindB}{0.94}
\newcommand{\SZeroBlindC}{0.79}
\newcommand{\SMin}{0.46}
\newcommand{\SMax}{1.09}
\newcommand{\NSubsets}{245,505}
\newcommand{\NWithinSE}{191}
\newcommand{\OneSE}{0.029}
\newcommand{\FrontOne}{0.818}
\newcommand{\FrontSix}{0.897}
\newcommand{\QieaHitsU}{0}
\newcommand{\QieaHitsP}{3}
\newcommand{\QieaWithinU}{20}
\newcommand{\QieaRankU}{5}
\newcommand{\NFeasU}{163,394}
\newcommand{\QieaEvalsU}{666}
\newcommand{\QieaPctU}{0.27}

\newcommand{\QieaWithinP}{20}
\newcommand{\QieaRankP}{15}
\newcommand{\NFeasP}{10,475}

\newcommand{\QieaPctP}{0.06}

\newcommand{\BlindMedA}{-0.03}
\newcommand{\SRLolo}{0.829}
\newcommand{\RLabMin}{0.70}
\newcommand{\RLabMax}{1.00}

\newcommand{\RedNoise}{4}
\newcommand{\RedSim}{6}
\newcommand{\FamGor}{11}
\newcommand{\FamGar}{18}
\newcommand{\ToyRuns}{6}
\newcommand{\ToySRBest}{0.983}
\newcommand{\ToySRWorst}{0.942}
\newcommand{\ToyIngr}{7}
\newcommand{\ToyLib}{89}
\newcommand{\ToyLaws}{$6.2\times10^{26}$}
\newcommand{\ToyEvals}{10,408}
\newcommand{\ToyHits}{8}
\newcommand{\ToyBlind}{0.999}
\newcommand{\ToyLSa}{1.968}
\newcommand{\ToyLSb}{-0.489}
\newcommand{\ToySRa}{$St\,(St\sin\sqrt{St}+St-\alpha)/\sin\sqrt{St}$}
\newcommand{\ToySRb}{$0.813\,St^{0.5}+St^2-\alpha$}
\newcommand{\ToySRc}{$St^{0.5}(St+St^{1.5}-\alpha)$}
\newcommand{\ToyMa}{8}
\newcommand{\ToyMb}{-2}
\newcommand{\ToyLaw}{$2\,St^2\cos\alpha-\tfrac12\alpha^2$}
\newcommand{\QuboToyHits}{1}
\newcommand{\QuboToyRestarts}{8}
\newcommand{\VlmN}{1,607}
\newcommand{\VlmHours}{6.3}
\newcommand{\VlmBinAn}{562}
\newcommand{\VlmBinAmed}{1.018}
\newcommand{\VlmBinAfrac}{10}
\newcommand{\VlmBinBn}{625}
\newcommand{\VlmBinBmed}{1.075}
\newcommand{\VlmBinBfrac}{43}
\newcommand{\VlmBinCn}{341}
\newcommand{\VlmBinCmed}{1.116}
\newcommand{\VlmBinCfrac}{61}
\newcommand{\VlmBinDn}{79}
\newcommand{\VlmBinDmed}{1.130}
\newcommand{\VlmBinDfrac}{59}

\title{Quantum-inspired symbolic regression of flapping-foil thrust}
\author{Khemraj Shukla and George Em Karniadakis\thanks{Corresponding author. E-mail: george\_karniadakis@brown.edu}\\[4pt] \small Division of Applied Mathematics, Brown University, Providence, RI 02912, USA}
\date{}

\definecolor{new3d}{HTML}{B0287A} 
\begin{document}
\maketitle

\begin{abstract}
We seek a universal formula for the mean thrust of a heaving and pitching foil that holds for diverse data collected across
many laboratories. Symbolic regression is the usual tool for such a task, however it returns a different approximate formula on
every run, it cannot impose physical constraints and it does not recognize exact constants. To address this issue, we
present a discovery framework in which symbolic regression only proposes the ingredients of a law, a quantum-inspired
evolutionary algorithm (QIEA) selects which terms to keep under a cross-laboratory score and physical constraints, and a
quadratic unconstrained binary optimization (QUBO) fixes the constants exactly. Both QIEA and QUBO work on binary choices
rather than formulas, and therefore the selection can be scored on the laboratories which are not used for fitting. The data
consist of \NUsable{} mean-thrust values from eleven experimental and computational studies of incompressible
flow ($Re=500$--$4\times10^4$), recovered from the published figures and expressed in one kinematic convention. Starting
from the linear potential-flow thrust of Garrick (1936), which we verify independently with a vortex-lattice code, the
framework builds a hierarchy of laws that adds the viscous losses, the dynamic stall and a Strouhal-number term. On designed
data, QIEA and QUBO recover the formulas of Garrick and Gordillo exactly, term-by-term and constant-by-constant, whereas
symbolic regression alone fails to do so. On the literature data, QIEA finds a law within one standard error of the exhaustive
optimum in \QieaWithinU{} of 20 runs while evaluating only \QieaPctU\,\% of the candidates. The one-constant law
$C_T=s\,\CTG-C_{D0}-2\sinsq$, with a thrust-efficiency factor $s=\SAll$, is the most robust on three blind data sets, since
the differences between laboratories mask the dynamic-stall and Strouhal effects. To test the discovered terms on data where
these effects are separated, we perform two-dimensional Navier--Stokes simulations with Nektar++ \cite{moxey2020, cantwell2015}, changing
one parameter at a time. The simulations confirm the thrust-efficiency factor ($s=0.72\pm0.03$), and each term selected by
QIEA improves the prediction along the hierarchy, with $R^2$ increasing from 0.81 to 0.91 and 0.975 for the full law.
Moreover, the simulations show that $s$ grows with the Reynolds number, from 0.44 at $Re=500$ to 0.83 at $Re=32{,}000$,
which confirms the viscous factor $g(\alpha_e,Re)$ discovered by the framework. Finally, three-dimensional
simulations at $Re=32{,}000$, started from a large spanwise disturbance, show that the wake breaks down along the span but
returns to two-dimensional shedding, and that for spans of one and four chords the mean thrust differs from the
two-dimensional value by less than 0.4\,\%, so that the laws hold for three-dimensional flow at this condition.
\end{abstract}

\section{Introduction}
A foil that heaves and pitches in a stream produces thrust. This is how fish and birds swim and fly, and how many of the
proposed underwater and micro-air vehicles would propel themselves. The computation of this thrust has a long history. The
classical prediction of the mean thrust is given by Garrick~\cite{garrick1936}, who obtained it from the linear potential-flow
theory of the oscillating thin airfoil developed by Theodorsen~\cite{theodorsen1935}. Around the same time, von K\'arm\'an and
Sears~\cite{vonkarman1938} formulated the unsteady airfoil problem in terms of the vorticity shed into the wake, and later
Wu~\cite{wu1961} and Lighthill~\cite{lighthill1969} extended the linear theory to the swimming of flexible plates and aquatic
animals. The linear theory is still extended today; for example, Rehman and Floryan~\cite{rehman2025} used it for an elastically
mounted foil heaving in a wavy stream, and showed that the waves can produce resonance, antiresonance and a destructive
self-interference of the thrust. In parallel, experiments in water tunnels and towing tanks related the thrust to the structure of the wake. In
particular, Koochesfahani~\cite{koochesfahani1989} showed that the wake of a pitching foil changes from a drag-producing to a
thrust-producing vortex street as the frequency increases, and Triantafyllou et al.~\cite{triantafyllou1993} and Anderson et
al.~\cite{anderson1998} showed that the thrust is produced most efficiently for Strouhal numbers between 0.2 and 0.4.
Numerical simulations of the Navier--Stokes equations have since been used to study the effects of amplitude, frequency and
Reynolds number on the thrust and the wake, see for example~\cite{young2004,senturk2019,sanmiguel2022}, and the progress in
this field is reviewed in~\cite{platzer2008}. More recently, several scaling laws for the thrust have been proposed, which
combine the added-mass and circulatory forces of the linear theory with empirical corrections for the drag, see for
example~\cite{dewey2013,quinn2014,floryan2017,moored2019,vanburen2019}.

The derivation of Garrick's thrust has also been revisited recently. Fern\'andez-Feria~\cite{fernandezferia2016} obtained a
different result from the vortex impulse, and Gordillo~\cite{gordillo2025} showed that the two results agree when the wake is
treated self-consistently. Gordillo~\cite{gordillo2025} also derived a new formula for wakes convected straight downstream.
However, real foils depart from the linear theory due to viscous drag, flow separation and dynamic stall, finite span and
facility effects, and each of the scaling laws mentioned above is calibrated on the data of a single laboratory or a single
type of simulation.
Therefore, it is not clear which of these corrections hold for data collected across many laboratories.

In recent years, there has been a surge of data-driven methods for discovering governing laws directly from data. Symbolic
regression (SR) is one of the most popular among them. It searches over mathematical expressions, built from the variables and a
few operations, for the one that best fits the data, and it is usually solved by genetic programming~\cite{koza1992}. Bongard
and Lipson~\cite{bongard2007} and Schmidt and Lipson~\cite{schmidt2009} showed that SR can recover the equations of motion of
nonlinear dynamical systems from measured data. The sparse identification of nonlinear dynamics (SINDy)~\cite{brunton2016}
replaced the search over expressions by sparse regression over a library of candidate terms. Udrescu and
Tegmark~\cite{udrescu2020} used dimensional analysis and symmetries to reduce the search space of SR, and Cranmer et
al.~\cite{cranmer2020} combined graph neural networks with SR to extract symbolic models from trained networks. The PySR
library~\cite{cranmer2023} provides a high-performance implementation of SR, which is now widely used in the physical sciences.
In our previous work, Kiyani et al.~\cite{kiyani2023} coupled SR with the extended physics-informed neural networks (XPINNs) \cite{shukla2021parallel, shukla2020physics,rasht2022physics,jnini2026curvature}
for gray-box learning of the equations of motion from data, where the neural networks learn the unknown part of the dynamics
and SR converts it into a closed-form expression. In another work, Kiyani et al.~\cite{kiyani2024} used physics-informed
neural networks together with SR to obtain closed-form expressions for the partial wetting of molten
calcium--magnesium--alumino-silicate (CMAS) droplets from many-body dissipative particle dynamics simulations. In another study, Ahmadi et al.~\cite{ahmadi2024ai} combined PINNs with symbolic regression to model pharmacokinetics and pharmacodynamics. Along similar lines, Zhang et al.~\cite{zhang2024discovering} used PINNs together with symbolic regression to discover a reaction--diffusion model of Alzheimer's disease.

However, there are two major limitations when SR is applied to the flapping-foil problem. First, SR returns a different
approximate formula on every run, and in our experience none of them is the correct one even when the data are generated from a
known law. Moreover, SR cannot impose physical constraints, for example that the law must return Garrick's thrust in the
inviscid limit, and it does not recognize exact constants such as $\tfrac12$ or $\pi/4$. Second, the data assembled from many
laboratories invite formulas which fit the differences between the laboratories rather than the physics. A remedy for the
second issue is to score every candidate law on the laboratories that are not used for fitting, however such a score is not
differentiable and cannot be minimized by the gradient-based or genetic search inside SR.

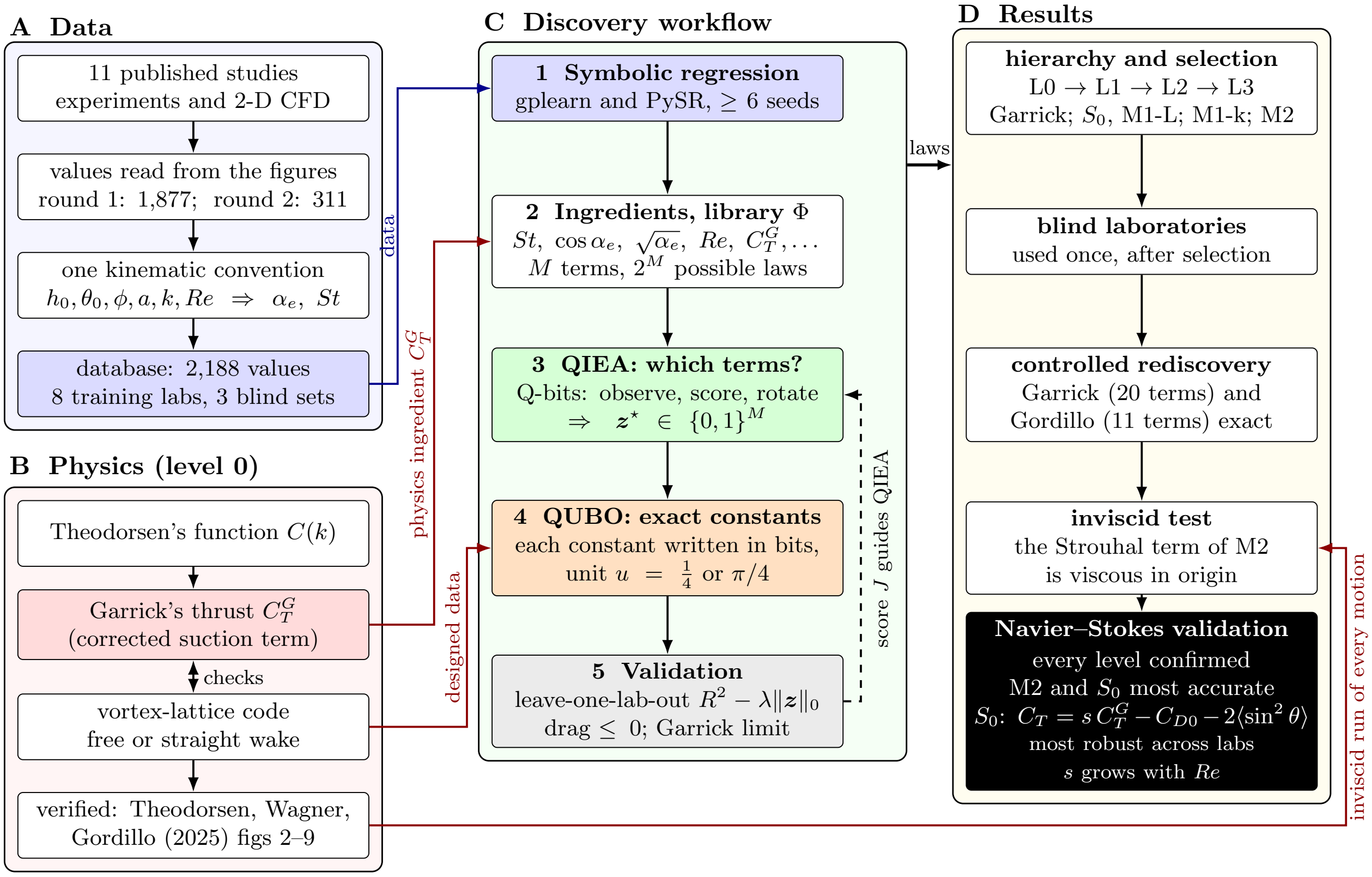
\begin{figure}[t]
\centering
\resizebox{\textwidth}{!}{%
\begin{tikzpicture}[font=\footnotesize, >={Latex[length=2mm]},
  st/.style={draw, rounded corners=2pt, align=center, text width=4.6cm, inner sep=3pt, minimum height=9mm, fill=white},
  grp/.style={draw, rounded corners=4pt, inner sep=5pt, line width=0.6pt},
  ttl/.style={font=\small\bfseries, anchor=south west, inner sep=2pt},
  ar/.style={->, thick}, sl/.style={font=\scriptsize, midway, sloped, above, inner sep=1pt}]
\def\xA{2.4}\def\xC{8.9}\def\xD{15.4}
\node[st] (d1) at (\xA,0) {11 published studies\\ experiments and 2-D CFD};
\node[st] (d2) at (\xA,-1.35) {values read from the figures\\ round 1: \NFirstRound;\ \ round 2: \NSecondRound};
\node[st] (d3) at (\xA,-2.7) {one kinematic convention\\ $h_0,\theta_0,\phi,a,k,Re\ \Rightarrow\ \alpha_e,\ St$};
\node[st, fill=blue!14] (d4) at (\xA,-4.05) {database: \NTotal{} values\\ 8 training labs, 3 blind sets};
\foreach \a/\b in {d1/d2,d2/d3,d3/d4} \draw[ar] (\a) -- (\b);
\begin{scope}[on background layer]\node[grp, fill=blue!4, fit=(d1)(d4)] (G1) {};\end{scope}
\node[ttl] at (G1.north west) {A\; Data};
\node[st] (p1) at (\xA,-6.1) {Theodorsen's function $C(k)$};
\node[st, fill=red!14] (p2) at (\xA,-7.35) {Garrick's thrust $C_T^G$\\ (corrected suction term)};
\node[st] (p3) at (\xA,-8.75) {vortex-lattice code\\ free or straight wake};
\node[st] (p4) at (\xA,-10.1) {verified: Theodorsen, Wagner,\\ Gordillo (2025) figs 2--9};
\draw[ar] (p1) -- (p2); \draw[<->, thick] (p2) -- node[right, font=\scriptsize]{checks} (p3); \draw[ar] (p3) -- (p4);
\begin{scope}[on background layer]\node[grp, fill=red!4, fit=(p1)(p4)] (G2) {};\end{scope}
\node[ttl] at (G2.north west) {B\; Physics (level 0)};
\node[st, fill=blue!14] (e1) at (\xC,0) {\textbf{1\; Symbolic regression}\\ gplearn and PySR, $\ge6$ seeds};
\node[st] (e2) at (\xC,-2.1) {\textbf{2\; Ingredients, library $\Phi$}\\ $St,\ \cos\alpha_e,\ \sqrt{\alpha_e},\ Re,\ C_T^G,\dots$\\ $M$ terms, $2^M$ possible laws};
\node[st, fill=green!16] (e3) at (\xC,-4.2) {\textbf{3\; QIEA: which terms?}\\ Q-bits: observe, score, rotate\\ $\Rightarrow\ \boldsymbol z^\star\in\{0,1\}^M$};
\node[st, fill=orange!24] (e4) at (\xC,-6.3) {\textbf{4\; QUBO: exact constants}\\ each constant written in bits,\\ unit $u=\tfrac14$ or $\pi/4$};
\node[st, fill=gray!16] (e5) at (\xC,-8.4) {\textbf{5\; Validation}\\ leave-one-lab-out $R^2-\lambda\|\boldsymbol z\|_0$\\ drag $\le0$; Garrick limit};
\foreach \a/\b in {e1/e2,e2/e3,e3/e4,e4/e5} \draw[ar] (\a) -- (\b);
\draw[ar, dashed] (e5.east) -- (11.55,-8.4) |- (e3.east);
\node[font=\scriptsize, rotate=90] at (11.85,-6.3) {score $J$ guides QIEA};
\begin{scope}[on background layer]\node[grp, fill=green!4, fit={(e1)(e5)(12.0,-6.3)}] (G3) {};\end{scope}
\node[ttl] at (G3.north west) {C\; Discovery workflow};
\node[st] (r1) at (\xD,0) {\textbf{hierarchy and selection}\\ L0 $\to$ L1 $\to$ L2 $\to$ L3\\ Garrick; $S_0$, M1-L; M1-k; M2};
\node[st] (r2) at (\xD,-2.1) {\textbf{blind laboratories}\\ used once, after selection};
\node[st] (r3) at (\xD,-4.2) {\textbf{controlled rediscovery}\\ Garrick (20 terms) and\\ Gordillo (11 terms) exact};
\node[st] (r4) at (\xD,-6.3) {\textbf{inviscid test}\\ the Strouhal term of M2\\ is viscous in origin};
\node[st, fill=black, text=white] (r5) at (\xD,-8.4) {\textbf{Navier--Stokes validation}\\[1pt] every level confirmed\\ M2 and $S_0$ most accurate\\ $S_0$: $C_T=s\,C_T^G-C_{D0}-2\langle\sin^2\theta\rangle$\\[1pt] \scriptsize most robust across labs\\ \scriptsize $s$ grows with $Re$};
\foreach \a/\b in {r1/r2,r2/r3,r3/r4,r4/r5} \draw[ar] (\a) -- (\b);
\begin{scope}[on background layer]\node[grp, fill=yellow!7, fit=(r1)(r5)] (G4) {};\end{scope}
\node[ttl] at (G4.north west) {D\; Results};
\draw[ar, blue!55!black] (d4.east) -- (5.2,-4.05) -- node[sl]{data} (5.2,0) -- (e1.west);
\draw[ar, red!55!black] (p2.east) -- (5.7,-7.35) -- node[sl]{physics ingredient $C_T^G$} (5.7,-2.1) -- (e2.west);
\draw[ar, red!55!black] (p3.east) -- (6.15,-8.75) -- node[sl]{designed data} (6.15,-6.3) -- (e4.west);
\draw[ar, very thick] (G3.east |- 0,-1.05) -- node[above, font=\scriptsize]{laws} (G4.west |- 0,-1.05);
\draw[ar, red!55!black] (p4.east) -- (18.2,-10.1) -- node[sl, below]{inviscid run of every motion} (18.2,-6.3) -- (r4.east);
\end{tikzpicture}}
\caption{Overview of our study. (A) Thrust values are read from the figures of eleven studies and expressed in one kinematic
convention. (B) The inviscid baseline, Garrick's thrust, is checked with a vortex-lattice code, which also supplies designed data
and an inviscid simulation of every measured motion. (C) The discovery workflow: symbolic regression proposes ingredients, QIEA
selects the terms, QUBO fixes exact constants, and every candidate is scored on laboratories it was not fitted on. (D) Final result: every level of the hierarchy is confirmed by Navier--Stokes simulations, in which the full law M2 and the
one-constant law $S_0$ are the most accurate, while $S_0$ is the most robust on the pooled data of the blind laboratories.}\label{fig:master}
\end{figure}

To address these issues, we separate the search for a law into three steps. In the first step, SR is used only to propose the
ingredients of a law, i.e., the variables and the functions through which they enter. In the second step, the quantum-inspired
evolutionary algorithm (QIEA)~\cite{han2002} selects which products of the ingredients to keep. Since QIEA needs only the value
of the score, the cross-laboratory score and the physical constraints enter it directly. In the third step, each constant is
written with a few bits, and the search for exact constants becomes a quadratic unconstrained binary optimization
(QUBO)~\cite{lucas2014}. We note that both QIEA and QUBO work on binary choices rather than on formulas, and the QUBO is the
native problem of quantum annealers. An overview of our study, from the published figures (A) to the validated laws (D), is shown
in Fig.~\ref{fig:master}.

The main contributions of this paper are:
\begin{itemize}
\item We present a database of \NUsable{} mean-thrust values from eleven studies, which are extracted from the published
figures with documented methods and expressed in one kinematic convention.
\item We construct a hierarchy of thrust laws, whose inviscid level is verified against the classical results using an
independent unsteady vortex-lattice code.
\item We present a discovery framework in which SR proposes the ingredients, QIEA selects the terms under a cross-laboratory
score and physical constraints, and QUBO fixes exact constants. We show that, unlike SR alone, the framework recovers the
formulas of Garrick and Gordillo exactly from designed data, every term and every constant.
\item We show that QIEA finds near-optimal laws on the literature data while evaluating a fraction of a percent of the
candidates, and we identify the levels of the hierarchy that transfer between the laboratories.
\item We validate the hierarchy against two-dimensional Navier--Stokes simulations with Nektar++, in which one parameter is
changed at a time and the thrust term of the laws is separated from their drag term. We show that each term selected by QIEA
improves the prediction of the simulations, and that the thrust-efficiency factor depends on the Reynolds number, as
anticipated by the viscous factor discovered by the framework.
\end{itemize}

The paper is organized as follows. Section~\ref{sec:data} describes the kinematics, the flow regimes and the data used in this
study. In Section~\ref{sec:hier}, the hierarchy of thrust laws is presented along with the vortex-lattice method used to verify
its inviscid level. Section~\ref{sec:method} gives the details of the discovery workflow, where each optimizer is also
illustrated on a toy problem. In Section~\ref{sec:results}, we present the results on the literature data, and in
Section~\ref{sec:nektar} we validate the hierarchy against Navier--Stokes simulations. A discussion is given in
Section~\ref{sec:disc}. Finally, we summarize our findings in Section~\ref{sec:conc}.

\section{Data and flow conditions}\label{sec:data}
In this section, we first define the motion of the foil and the quantities derived from it (Section~\ref{sec:kin}). Next, we
describe the flow regimes spanned by the data, from a thin wake to the dynamic stall (Section~\ref{sec:regimes}). Finally, we
describe how the values are recovered from the published figures and mapped to one convention (Section~\ref{sec:sources}).
\begin{figure}[!htbp]
\centering\includegraphics[width=0.88\textwidth]{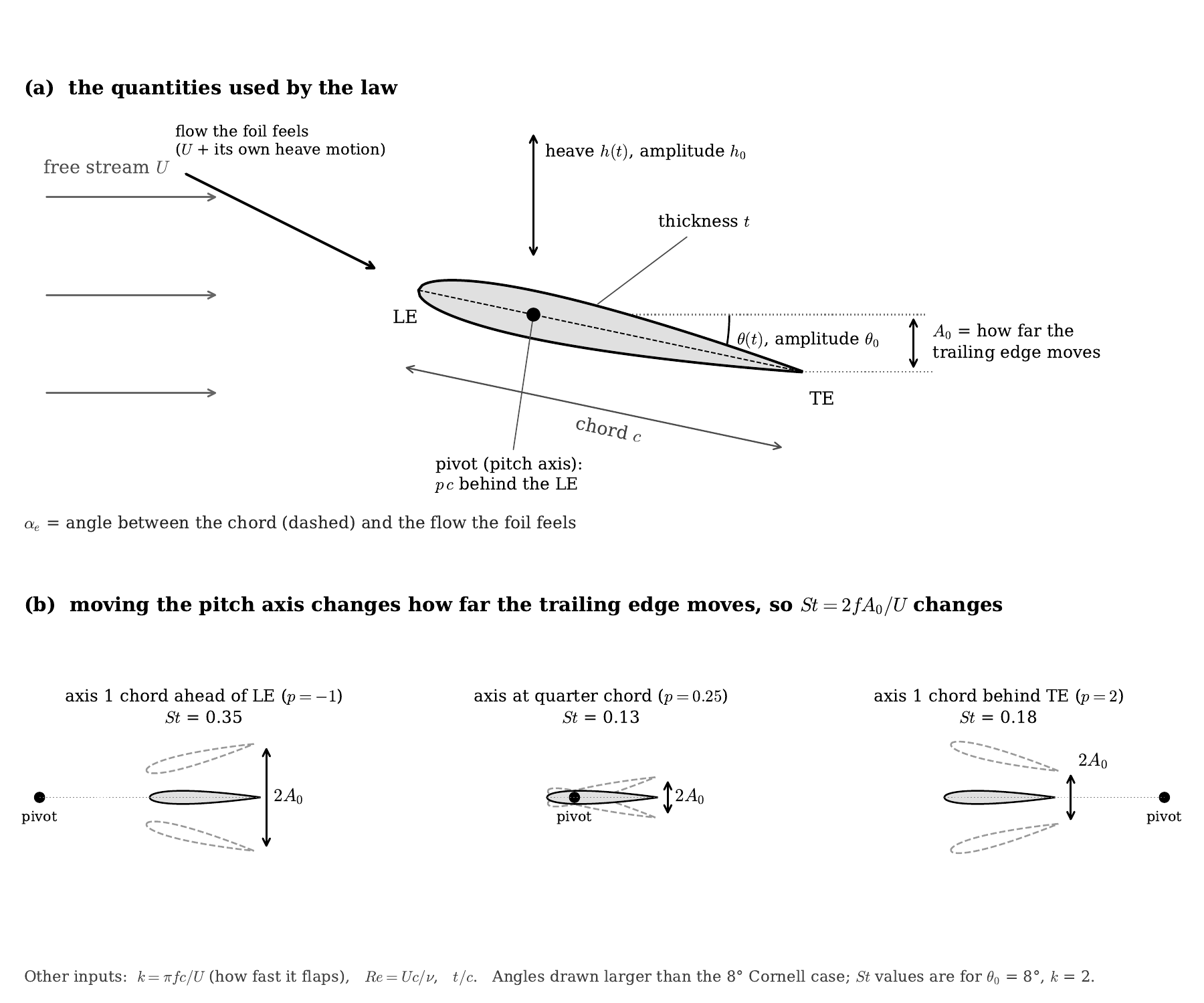}
\caption{(a) Quantities used by the laws: heave $h$ (amplitude $h_0$), pitch $\theta$ (amplitude $\theta_0$) about the pitch axis,
chord $c$, thickness $t$, the flow seen by the foil (stream plus heave motion) and the trailing-edge excursion $A_0=A_{te}/2$.
(b) The blind experiment of Mackowski and Williamson~\cite{mackowski2014}: pure pitch with $\theta_0=8^\circ$ and $k=2$, where
the pitch axis is moved from one chord ahead of the leading edge to one chord behind the trailing edge ($p=x_p/c=(1+a)/2$ from
$-1$ to $2$). The trailing edge sweeps most when the axis is far ahead and least near the trailing edge, and therefore $St$
changes from 0 to 0.35.}\label{fig:params}
\end{figure}
\subsection{Kinematics and derived quantities}\label{sec:kin}
\begin{figure}[!htbp]
\centering\input{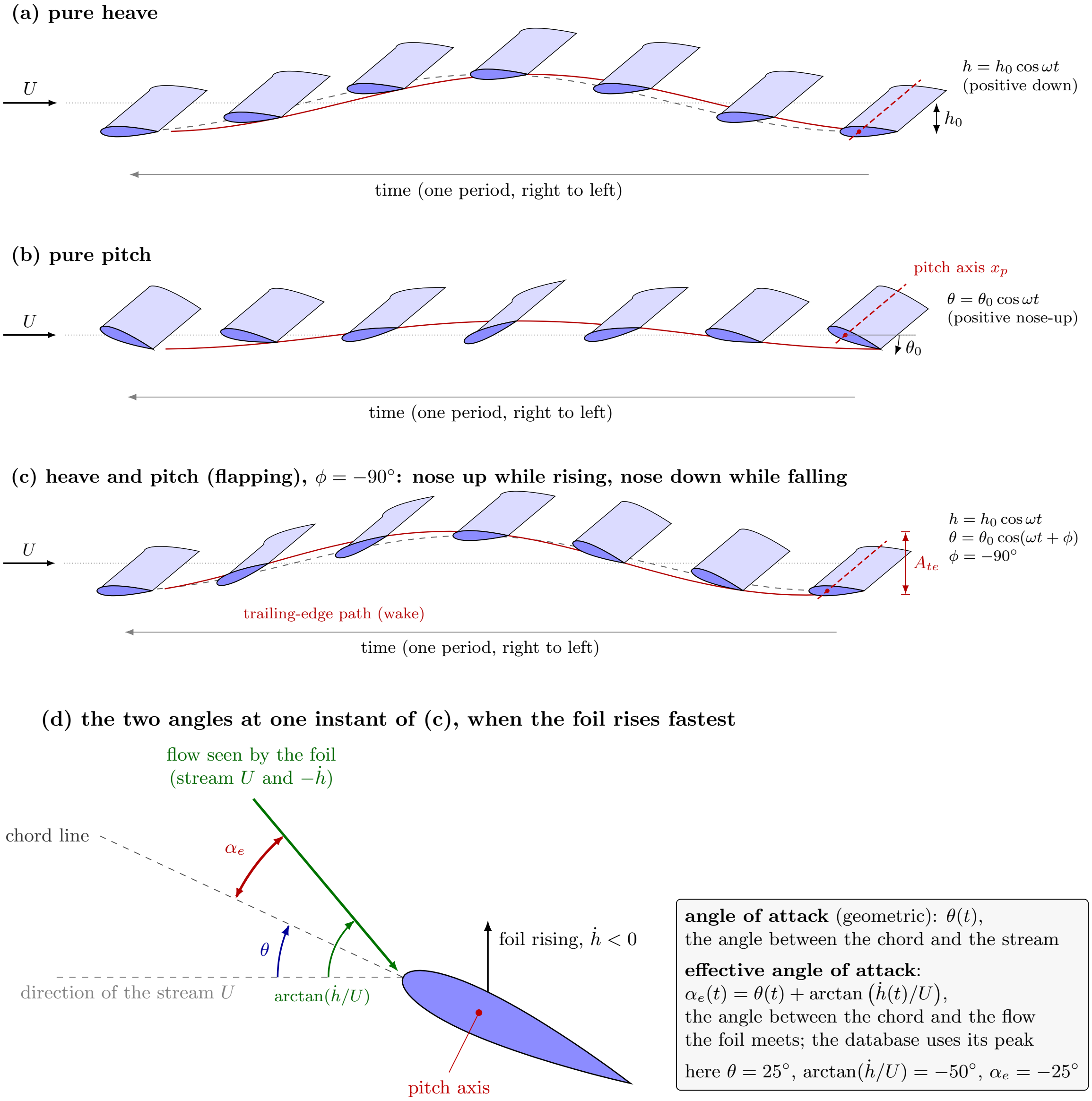}
\caption{The three families of motion in the database, drawn in three dimensions over one period. The foil is shown at seven
equally spaced instants in the frame of the still fluid, through which it advances to the left at speed $U$ (equivalently, a
stream $U$ from the left); time therefore runs from right to left. Red: path of the trailing edge, along which the wake is shed;
dashed: path of the pitch axis (red dashed line along the span). (a) Pure heave, $h=h_0\cos\omega t$, the foil stays level.
(b) Pure pitch, $\theta=\theta_0\cos\omega t$, about an axis at $x_p=c/3$. (c) Heave and pitch with $\phi=-90^\circ$; with heave
positive downward this is pitch leading the \emph{upward} heave by $90^\circ$, the classical propulsive motion: the foil is nose up
while it rises and nose down while it falls, so the flow it meets stays closer to its chord. $A_{te}$ is the peak-to-peak
excursion of the trailing edge that defines $St$. (d) Cross-section at the instant the foil in (c) rises fastest (illustrative
angles). The geometric angle of attack $\theta$ is the angle between the chord and the stream. The effective angle of attack
$\alpha_e=\theta+\arctan(\dot h/U)$ is the angle between the chord and the flow the foil actually meets, which includes the foil's
own heave velocity; the database uses its peak over the cycle.}\label{fig:kin}
\end{figure}

We consider a foil of chord $c$ and thickness $t$, which moves in a stream of speed $U$. The foil heaves as $h(t)=h_0\cos\omega
t$ (positive downward) and pitches as $\theta(t)=\theta_0\cos(\omega t+\phi)$ (positive nose-up) about an axis located at $a$
half-chords from the mid-chord, i.e., at $x_p=(1+a)c/2$ behind the leading edge (Fig.~\ref{fig:params}a). The reduced
frequency is defined as $k=\omega c/2U=\pi fc/U$. The flow is organized by two derived quantities, namely the peak effective
angle of attack $\alpha_e$ and the Strouhal number $St=fA_{te}/U$. Here, $\alpha_e$ is the largest angle between the chord and
the flow seen by the foil, and $A_{te}$ is the peak-to-peak excursion of the trailing edge. We note that moving the pitch axis
changes $A_{te}$, and therefore $St$, at a fixed frequency and amplitude. This is the experiment of Mackowski and
Williamson~\cite{mackowski2014}, which we use as a blind test (Fig.~\ref{fig:params}b). Fig.~\ref{fig:kin} shows the three
families of motion over one cycle in three dimensions, as seen from the still fluid through which the foil advances, and
Table~\ref{tab:symbols} collects the symbols used in this paper. Throughout this paper, we use the convention of
Theodorsen~\cite{theodorsen1935}, Garrick~\cite{garrick1936} and Gordillo~\cite{gordillo2025}, and convert each source to it.

\begin{table}[!tbp]
\centering\footnotesize
\caption{Symbols. Lengths are scaled with the chord $c$ where stated as ratios; forces are per unit span.}\label{tab:symbols}
\begin{tabular}{@{}lp{0.35\textwidth}@{\hspace{3mm}}lp{0.35\textwidth}@{}}
\toprule
\multicolumn{2}{@{}l}{\textit{Foil, flow and motion}} & \multicolumn{2}{l@{}}{\textit{Thrust laws}}\\\midrule
$c$, $t$ & chord, maximum thickness & $C_T$ & mean thrust coefficient, $\overline T/(\tfrac12\rho U^2c)$\\
$U$, $\rho$, $\nu$ & stream speed, density, kinematic viscosity & $\CTG$ & Garrick's inviscid mean thrust coefficient\\
$Re$ & Reynolds number, $Uc/\nu$ & $C(k)=F+iG$ & Theodorsen's function\\
$f$, $\omega$ & frequency of heave and pitch, $\omega=2\pi f$ & $G_\Gamma,F_\Gamma$ & Gordillo's straight-wake functions\\
$k$ & reduced frequency, $\omega c/2U=\pi fc/U$ & $C_{D0}$ & drag coefficient of the foil at rest\\
$h(t)$, $h_0$ & heave (positive down), heave amplitude & $\sinsq$ & cycle mean of $\sin^2\theta$ (pitch drag)\\
$\theta(t)$, $\theta_0$ & pitch (positive nose-up), pitch amplitude; $a_0=\theta_0$ & $s$ & thrust-efficiency factor of law $S_0$ (not the propulsive efficiency $\eta$)\\
$\phi$ & phase by which pitch leads heave & $g(\alpha_e,Re)$ & thrust factor of law M1-L\\
$a$, $x_p$ & pitch axis: $a$ half-chords from mid-chord, $x_p=(1+a)c/2$ behind the leading edge & $\gamma,H,k^*$ & dynamic-stall term of M1-k\\
$A_{te}$ & peak-to-peak excursion of the trailing edge & $\delta$ & coefficient of the Strouhal term of M2\\
$St$ & Strouhal number, $fA_{te}/U$ & & \\
$\alpha_e$ & peak effective angle of attack: largest angle between chord and the flow the foil meets & & \\[3pt]
\multicolumn{2}{@{}l}{\textit{Vortex-lattice method}} & \multicolumn{2}{l@{}}{\textit{Discovery method}}\\\midrule
$N$ & number of panels & $\ell_i$, $L$ & laboratory of value $i$; number of training laboratories\\
$\Gamma_n$, $\Gamma_s$, $\Gamma_w$ & bound, newly shed and wake circulations & $T_j$, $M$ & library term $j$; number of terms\\
$\Delta t$, $\delta$ & time step $c/(NU)$; vortex core radius & $\bz$, $c_j$ & on/off vector of terms; coefficient of term $j$\\
$\boldsymbol P$ & impulse of the vortex system & $\omega_l$ & weight of laboratory $l$, $1/(n_l\mathrm{Var}\,y_l)$\\
$\boldsymbol q$, $\boldsymbol V_b$ & fluid velocity; velocity of the foil surface & $J$, $\lambda$ & score (LOLO $R^2-\lambda\|\bz\|_0$); cost per term\\
& & $\theta_j$, $\Delta\theta$ & Q-bit angle ($P(\text{on})=\sin^2\theta_j$); rotation step\\
& & $Q$, $\boldsymbol h$ & QUBO matrix and vector, $E=\bz^{\mathsf T}Q\bz+\boldsymbol h^{\mathsf T}\bz$\\
& & $u$, $b$, $m_j$, $x_{jr}$ & unit, bits per constant, offset, bits of a constant\\\bottomrule
\end{tabular}
\end{table}

\subsection{Flow regimes}\label{sec:regimes}
\begin{figure}[!tb]
\centering\includegraphics[width=\textwidth]{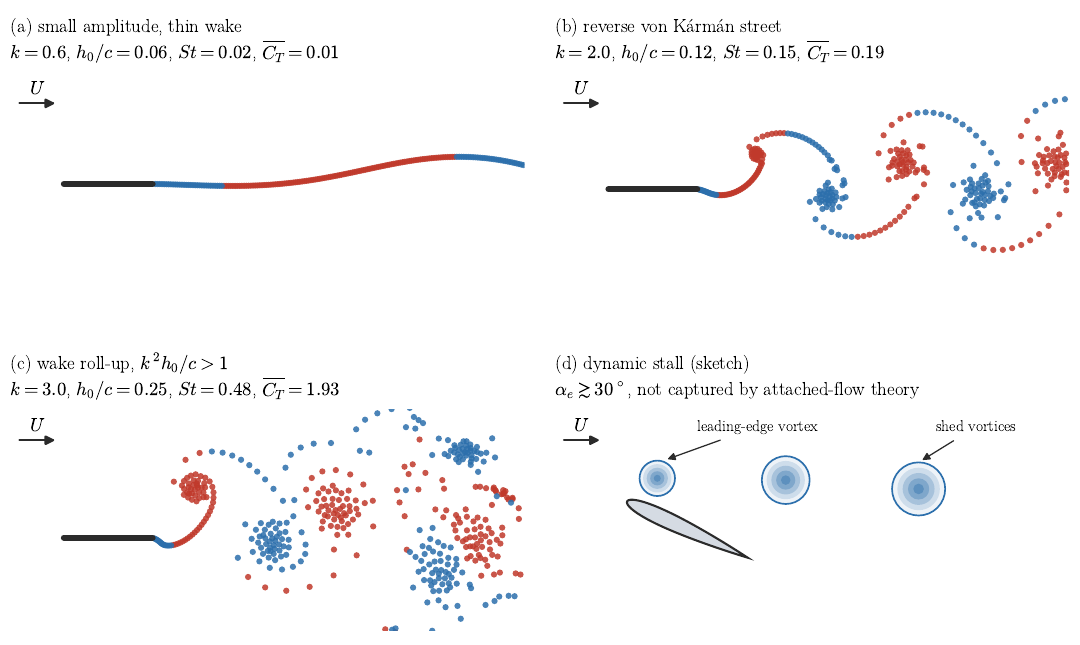}
\caption{Flow regimes. (a)--(c) Wakes of a heaving flat plate computed with the free-wake vortex-lattice code after four
cycles (red: counter-clockwise vortices; blue: clockwise; thick line: the foil). (d) Sketch of dynamic stall.}\label{fig:wakes}
\end{figure}

Fig.~\ref{fig:wakes} shows the wakes computed with the free-wake vortex-lattice code described in Section~\ref{sec:vlm}. At
small amplitude and low $St$, the shed vorticity forms a thin sheet and the thrust is small (Fig.~\ref{fig:wakes}a). At moderate
$St$, the sheet rolls up into the reverse von K\'arm\'an street of a propulsive wake (Fig.~\ref{fig:wakes}b). When $k^2h_0/c$
exceeds one, which is the regime identified by Gordillo~\cite{gordillo2025}, the vorticity rolls up into compact vortices close
behind the foil (Fig.~\ref{fig:wakes}c). At large effective angles, a leading-edge vortex forms and is shed, which is known as
the dynamic stall (Fig.~\ref{fig:wakes}d). We note that this regime is not captured by any attached-flow model.

\subsection{Sources, extraction and derived quantities}\label{sec:sources}
\begin{figure}[!htbp]
\centering\includegraphics[width=\textwidth]{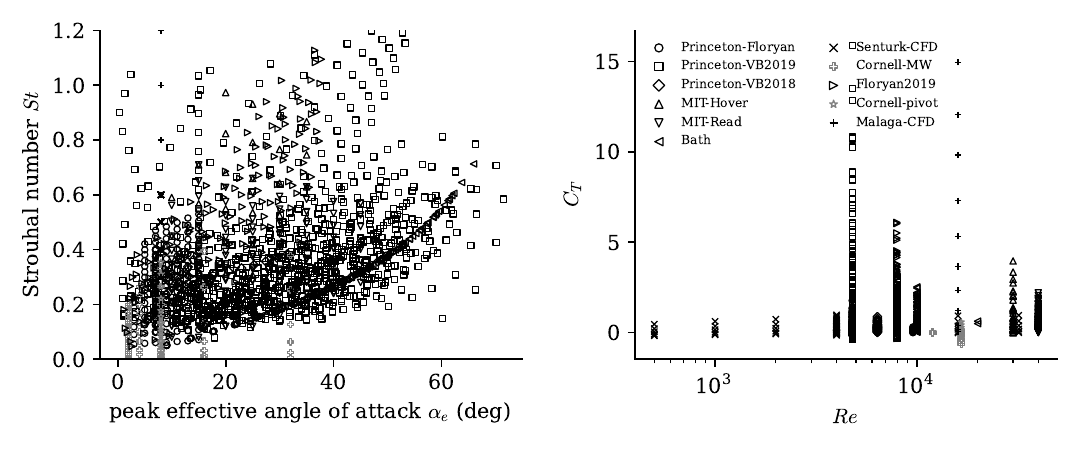}
\caption{Coverage of the database: peak effective angle of attack against Strouhal number (left), measured thrust against
Reynolds number (right). Black: training laboratories; gray: blind sets.}\label{fig:database}
\end{figure}

The data sets used in this study are listed in Table~\ref{tab:sources}. All of it is \emph{incompressible}: every experiment was made in water (water channels, water tunnels and towing tanks) and every computation solves the incompressible Navier--Stokes equations, so the free-stream Mach number is essentially zero and far below the value Mach number $Ma\approx0.3$ at which compressibility begins to matter. The chord Reynolds number spans $Re=500$ to $4\times10^4$. The laws of this paper are therefore established for incompressible flow in this range of $Re$ only.
The values are recovered from the published figures by using three methods. In the first method, the vector graphics are read
exactly from the PDF files. In the second method, the contour and color maps are inverted through their levels or color bar.
In the third method, the raster markers are located by template matching and overlaid on the original figure for checking.
Where a paper prints the values, we compare the recovered values with the printed ones; for example, we recover $C_T=3.962$
against $3.96$ printed by Hover et al.~\cite{hover2004}. The color-map values of Van Buren et al.~\cite{vanburen2019} below the
lower end of the color bar are known only as an upper bound, and therefore these \NCensored{} values are excluded. The database
holds \NTotal{} values from 19 figures, out of which \NUsable{} values are used in the analysis (Fig.~\ref{fig:database}). For
every case, we compute Garrick's thrust $\CTG$, $\alpha_e$, $St$, the cycle mean $\sinsq$ and the drag of the foil at rest,
$C_{D0}=2C_f\,(1+2t/c+60(t/c)^4)$, where $C_f$ is the laminar or turbulent flat-plate friction coefficient.
\begin{table}[!htbp]
\centering\footnotesize
\caption{Data sets. E: experiment; C: 2-D Navier--Stokes computation. Training laboratories are used for selection and
cross-validation; blind sets are used once, after selection.}\label{tab:sources}
\begin{tabular}{llllrl}
\toprule
Laboratory & Source & Type & Motion & $n$ & Role\\\midrule
Princeton-Floryan & \cite{floryan2017} & E & heave, pitch, both & 247 & training\\
Princeton-VB2019 & \cite{vanburen2019} & E & heave + pitch & 887 & training\\
Princeton-VB2018 & \cite{vanburen2018} & E & pitch, heave, both & 33 & training\\
MIT-Hover & \cite{hover2004} & E & heave + pitch & 37 & training\\
MIT-Read & \cite{read2003} & E & heave + pitch & 135 & training\\
Bath & \cite{heathcote2007,cleaver2012} & E & heave & 84 & training\\
Senturk-CFD & \cite{senturk2019} & C & pitch & 78 & training\\
Floryan2019 & \cite{floryan2019} & E & heave + pitch & 177 & training\\\midrule
Cornell-MW & \cite{mackowski2015} & E & pitch & 69 & blind\\
Cornell-pivot & \cite{mackowski2014} & E & pitch, pivot moved & 18 & blind\\
Malaga-CFD & \cite{sanmiguel2022} & C & pitch, $St\le2$ & 11 & blind\\\bottomrule
\end{tabular}
\end{table}

\section{A hierarchy of thrust laws}\label{sec:hier}
\begin{figure}[t]
\centering
\begin{tikzpicture}[node distance=4mm, box/.style={draw,thick,rounded corners=2pt,align=left,font=\small,text width=0.86\textwidth,inner sep=5pt}]
\node[box] (l0) {\textbf{Level 0 -- inviscid, linear} \citep{garrick1936}: \ $C_T=\CTG(k,h_0,\theta_0,\phi,a)$\\
\footnotesize thin airfoil, attached flow, planar wake};
\node[box,below=of l0] (l1) {\textbf{Level 1 -- viscous losses}: \ $C_T=\CTG\,F-C_{D0}-2\sinsq$\\
\footnotesize M1-L: $F=g(\alpha_e,Re)=\cos\alpha_e[\sqrt{\alpha_e}+(1-\sqrt{\alpha_e})(1-e^{-Re/10^5})]$; \quad $S_0$: $F=s$ (one constant)};
\node[box,below=of l1] (l2) {\textbf{Level 2 -- dynamic stall} (M1-k): \ $F\to F\,[1+\gamma H(\alpha_e)\ln(k/k^*)]_+$\\
\footnotesize $H=\max(0,(\alpha_e-0.52)/0.52)$, $k^*=1.8$};
\node[box,below=of l2] (l3) {\textbf{Level 3 -- Strouhal term} (M2): \ $+\,\delta\,St^2\cos^2\alpha_e$};
\foreach \a/\b in {l0/l1,l1/l2,l2/l3} \draw[-{Latex},thick] (\a) -- (\b);
\end{tikzpicture}
\caption{The hierarchy of thrust laws. The terms of each level are selected by the workflow of Section~\ref{sec:method}.}\label{fig:hierarchy}
\end{figure}
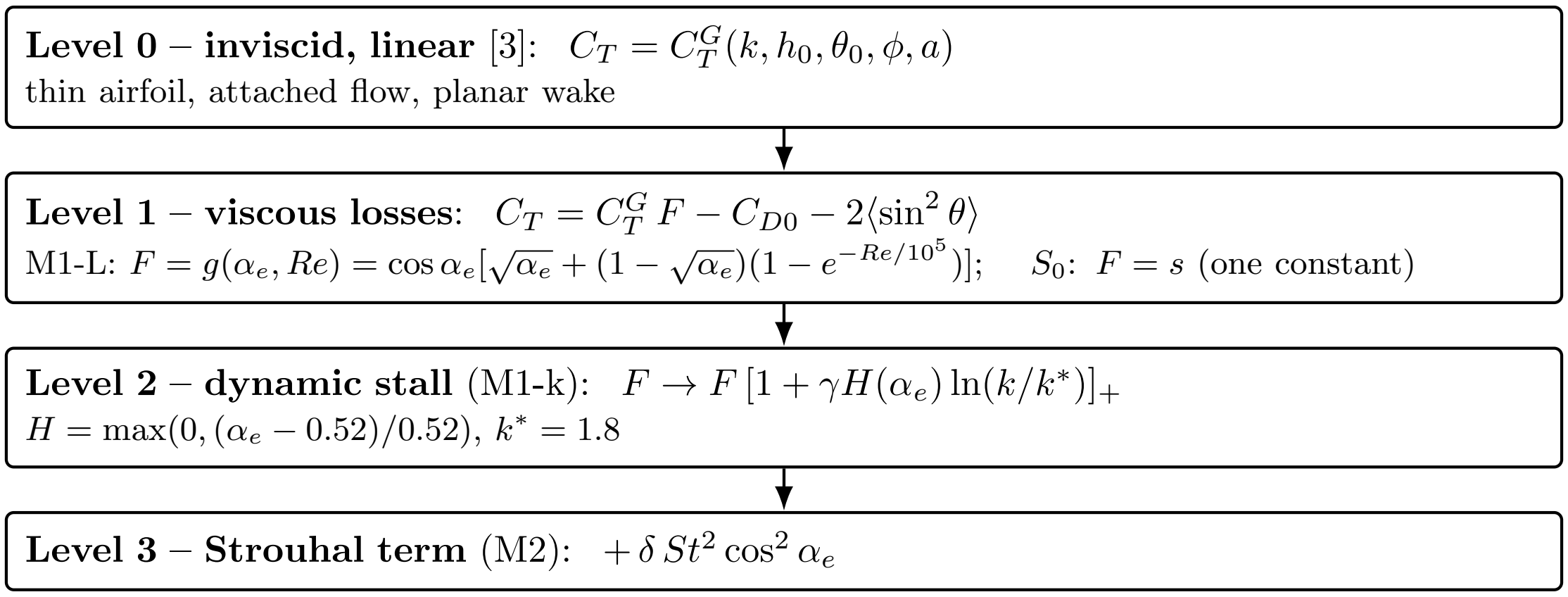

The thrust laws are organized in four levels, as shown in Fig.~\ref{fig:hierarchy}. Each level keeps the previous one and adds
one physical effect, and therefore a level is justified only if the added effect improves the prediction of the laboratories it
is not fitted on. Level~0 is the classical inviscid result, which contains no fitted constant. Since it is the baseline on which
every other level is built, we establish it with particular care. It is stated in Section~\ref{sec:l0}, computed independently
with an unsteady vortex-lattice method in Section~\ref{sec:vlm}, and verified against the classical results in
Section~\ref{sec:verify}. The viscous levels are introduced in Section~\ref{sec:l123}.

\subsection{Level 0: inviscid thrust of Garrick}\label{sec:l0}
For a thin airfoil in attached and linearized potential flow, the mean thrust is the leading-edge suction minus the streamwise
component of the pressure force. In the notation of Gordillo~\cite{gordillo2025} (eq.~4.21) with $a_0=\theta_0$, the mean
thrust coefficient is given by
\begin{equation}
\begin{aligned}
\CTG ={}& 4\pi k^2|C|^2h_0^2
 + \pi a_0^2\Big[|C|^2\big(1+k^2(\tfrac12-a)^2\big)+(a-\tfrac12)(F-\tfrac12)k^2-(a+\tfrac12)kG-F\Big]\\
 &+ \pi a_0h_0\Big[4k|C|^2\sin\phi+4k^2(\tfrac12-a)|C|^2\cos\phi-2k^2(G\sin\phi+F\cos\phi)\\
 &\hspace{4.2em}+2k(G\cos\phi-F\sin\phi)+k^2\cos\phi\Big],
\end{aligned}
\label{eq:garrick}
\end{equation}
where $C(k)=F+iG=K_1(ik)/(K_0(ik)+K_1(ik))$ is Theodorsen's function. We evaluate $\CTG$ in two independent ways. The first
is the closed form in Eq.~\eqref{eq:garrick}, and the second is Garrick's original construction from Theodorsen's lift and
moment plus the leading-edge suction $\pi\rho b\,\overline{S^2}$ with $S\propto2C(k)Q-b\dot\alpha$. We note that an earlier
version of our implementation used $b\dot\alpha/2$ in $S$, which overstated the thrust of pitching motions by up to
\BugPct\,\% on the database. All the results reported in this paper use the corrected form.

\begin{figure}[!htbp]
\centering\includegraphics[width=0.95\textwidth]{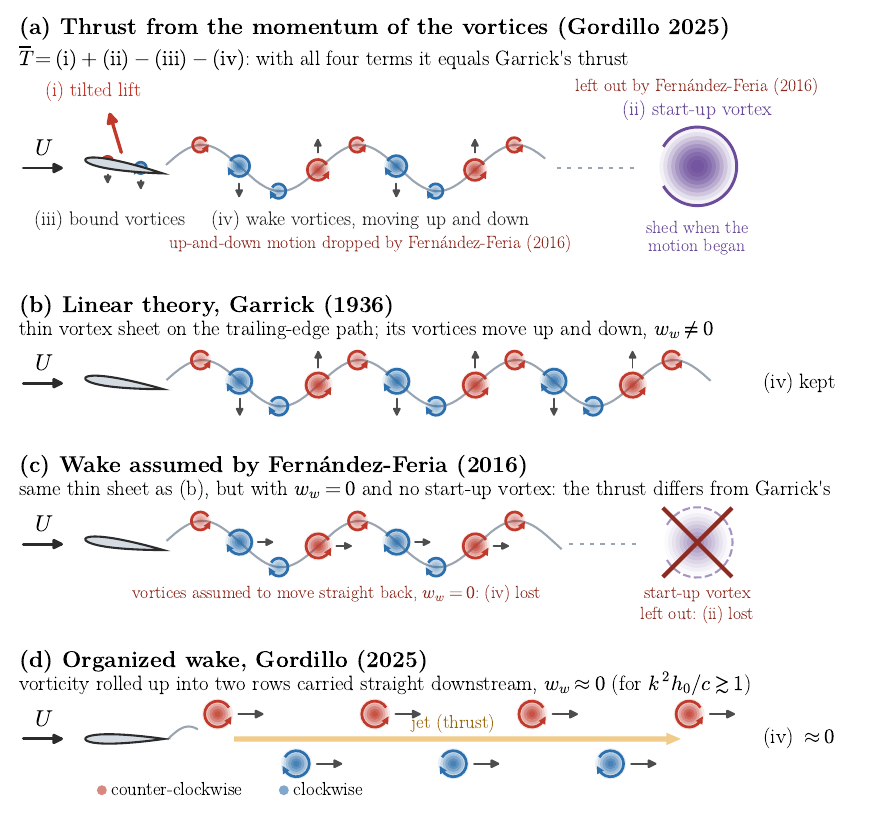}
\caption{Garrick's formula and the two wake models. (a) The thrust from the momentum of the vortices
\citep[eq.~2.37]{gordillo2025}: (i) the lift tilted by the pitch angle, (ii) the start-up vortex shed when the motion began, (iii)
the bound vortices and (iv) the wake vortices, both moving up and down. Fern\'andez-Feria~\cite{fernandezferia2016} left out (ii) and, by assuming a
wake that moves straight back, (iv), and found a thrust different from Garrick's; with all four terms the two routes agree exactly.
(b) Linear theory \citep{garrick1936}: the wake is a thin vortex sheet on the path of the trailing edge whose vortices move up and
down ($w_w\neq0$), so term (iv) is kept. (c) The wake assumed by Fern\'andez-Feria~\cite{fernandezferia2016}: the same thin sheet
as in (b), but with its vortices moving straight back ($w_w=0$) and without the start-up vortex, so that the terms (ii) and
(iv) are lost and the thrust differs from Garrick's. (d) Organized wake \citep{gordillo2025}, for $k^2h_0/c\gtrsim1$: the vorticity has rolled
up into two rows of opposite sign carried straight downstream ($w_w\approx0$), with a jet between them; term (iv) vanishes and the
thrust is Gordillo's eq.~4.20. Red: counter-clockwise circulation; blue: clockwise; gray arrows: velocity of the vortices.}\label{fig:wakemodels}
\end{figure}

\paragraph{Wake models of Garrick~\cite{garrick1936} and Gordillo~\cite{gordillo2025}} The thrust can be obtained in two
ways, either from the pressure on the foil, as done by Garrick, or from the momentum carried by the vortices of the foil and its
wake, i.e., the vortex impulse. Gordillo~\cite{gordillo2025} (his eq.~2.37) writes the second route as a sum of four terms
(Fig.~\ref{fig:wakemodels}a), namely (i) the lift tilted by the pitch angle, (ii) a contribution of the start-up vortex shed
when the motion began, (iii) the bound vortices moving up and down with the foil, $-\rho\int\gamma_a w_a\,dx$, and (iv) the
wake vortices moving up and down, $-\rho\int\gamma_w w_w\,dx$, where $\gamma_w$ is the strength of the wake vorticity and $w_w$
is its vertical velocity. Fern\'andez-Feria~\cite{fernandezferia2016} used the impulse route, but left out the start-up vortex
and assumed that the wake moves straight back, which drops the term (iv) (Fig.~\ref{fig:wakemodels}c). As a result, he obtained a thrust different from that
of Garrick and concluded that Garrick's formula was in error. Gordillo~\cite{gordillo2025} showed that when all the four terms
are retained and the vertical motion of the wake is computed consistently, the impulse route gives exactly Garrick's thrust.
Therefore, the two routes agree, and Garrick's formula is correct within the linear theory. In the linear theory, the wake is a
thin vortex sheet on the path of the trailing edge, whose vortices move up and down with the velocity they induce
(Fig.~\ref{fig:wakemodels}b), and hence the term (iv) is kept. On the other hand, when $k^2h_0/c\gtrsim1$, the shed vorticity
rolls up into two rows of opposite sign, which are carried straight downstream (Fig.~\ref{fig:wakemodels}d). In this case,
$w_w\approx0$ is not an approximation but the physics of the flow, the term (iv) vanishes, and the thrust is given by Gordillo's
eq.~4.20, in which Theodorsen's function is replaced by his wake functions $G_\Gamma$ and $F_\Gamma$. The vortex-lattice code
of Section~\ref{sec:vlm} reproduces both results. With a free wake it returns Garrick's thrust in the linear limit, and with a
straight wake it returns Gordillo's thrust (Table~\ref{tab:verify}).

\paragraph{Role of the reduced frequency and the Strouhal number} We note that $k$ and $St$
are variables of level~0. For pure heave ($h_0$ in chords), the trailing-edge excursion is $A_{te}=2h_0$, which gives
$St=2kh_0/\pi$, and therefore Eq.~\eqref{eq:garrick} reduces to
\begin{equation}
\CTG=\pi^3\,|C(k)|^2\,St^2 .
\label{eq:heaveSt}
\end{equation}
Eq.~\eqref{eq:heaveSt} shows that the Strouhal number sets the size of the thrust, which grows as $St^2$. The reduced frequency
enters only through $|C(k)|^2$, which decreases from 1 as $k\to0$ to $\tfrac14$ as $k\to\infty$. It represents the weakening of
the force at high frequency due to the vorticity shed into the wake. For pitching and combined motions, the pitch amplitude,
the phase and the pitch axis enter through the other terms of Eq.~\eqref{eq:garrick}. Therefore, every law of the hierarchy
depends on $k$ and $St$ through $\CTG$. Levels~2 and~3 add further empirical dependences on $k$ and $St$, namely a factor
$\ln(k/k^*)$ for the dynamic stall and a term $St^2\cos^2\alpha_e$. In Section~\ref{sec:results}, we examine whether these
additions transfer between the laboratories.

\subsection{Unsteady vortex-lattice method for level 0}\label{sec:vlm}
Garrick's formula rests on three assumptions, namely small amplitudes, attached flow, and a wake that stays on the plane of the
mean motion. To test these assumptions independently of the formula, and to generate inviscid data where the formula does not
apply, we solve the same potential-flow problem numerically without linearization. To this end, we use a two-dimensional
unsteady vortex-lattice method (UVLM)~\cite{katz2001}.

\begin{figure}[t]
\centering\includegraphics[width=0.9\textwidth]{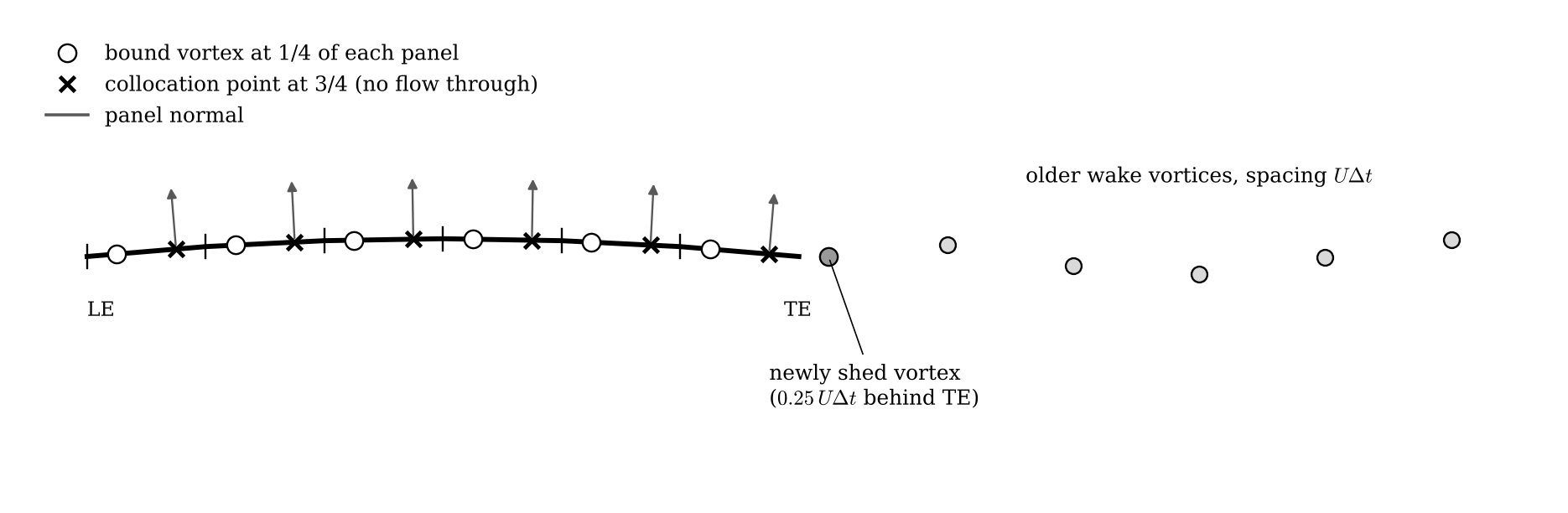}
\caption{Discretization of the vortex-lattice method: a bound vortex at the quarter point and a collocation point at the
three-quarter point of each panel; one vortex is shed per time step, $0.25\,U\Delta t$ behind the trailing edge.}\label{fig:vlmdisc}
\end{figure}

\paragraph{Formulation} The lengths are scaled with the chord $c$, the velocities with $U$ and the time with $c/U$. The foil
is represented by its camber line (a flat plate for all thrust runs), which is divided into $N$ equal panels. Panel $n$ carries
a point vortex $\Gamma_n$ at its quarter point $\boldsymbol r^b_n$, and a collocation point $\boldsymbol r^c_n$ with unit normal
$\boldsymbol n_n$ at its three-quarter point (Fig.~\ref{fig:vlmdisc}). This pairing reproduces the thin-airfoil lift slope
$2\pi$ with a single panel. A point $\xi$ of the camber line moves rigidly with the heave $h(t)$ and the pitch $\theta(t)$
about the axis $\xi_p$, which is given by
\begin{equation}
X=\xi_p+(\xi-\xi_p)\cos\theta+\zeta\sin\theta,\qquad Z=-h-(\xi-\xi_p)\sin\theta+\zeta\cos\theta,
\end{equation}
with velocity $\boldsymbol V_b=(\dot X,\dot Z)$. The velocity induced at $\boldsymbol r$ by a vortex of strength $\Gamma$ at
$\boldsymbol r_0$ is given by
\begin{equation}
\boldsymbol u(\boldsymbol r;\boldsymbol r_0,\Gamma)=\frac{\Gamma}{2\pi}\,\frac{\big(-(z-z_0),\;x-x_0\big)}{|\boldsymbol r-\boldsymbol r_0|^2+\delta^2},
\label{eq:bs}
\end{equation}
where the core radius $\delta$ is zero for the bound vortices and $\delta=\tfrac12U\Delta t$ for the wake, i.e., a Krasny
core~\cite{krasny1986}. At each time step $t_k=k\Delta t$, three conditions determine the $N$ bound circulations and the
strength $\Gamma_s$ of one new wake vortex, which is placed at $\boldsymbol r_s=\boldsymbol r_{TE}+0.25\,U\Delta t\,\boldsymbol
e_x$ just behind the trailing edge. Let
\begin{equation}
\boldsymbol q(\boldsymbol r)=U\boldsymbol e_x+\sum_{n=1}^{N}\boldsymbol u(\boldsymbol r;\boldsymbol r^b_n,\Gamma_n)
+\boldsymbol u(\boldsymbol r;\boldsymbol r_s,\Gamma_s)+\sum_{w}\boldsymbol u(\boldsymbol r;\boldsymbol r_w,\Gamma_w)
\label{eq:q}
\end{equation}
be the fluid velocity, which consists of the free stream, the bound vortices, the new vortex and the older wake vortices
$(\boldsymbol r_w,\Gamma_w)$. Then, the conditions are given by
\begin{align}
\text{no flow through the foil:}\quad&\big[\boldsymbol q(\boldsymbol r^c_m)-\boldsymbol V_b(\boldsymbol r^c_m)\big]\cdot\boldsymbol n_m=0,\qquad m=1,\dots,N,\label{eq:nopen}\\
\text{Kelvin's theorem:}\quad&\sum_{n=1}^{N}\Gamma_n+\Gamma_s+\sum_w\Gamma_w=0.\label{eq:kelvin}
\end{align}
After the new vortex joins the wake, every wake vortex moves with the local velocity, which gives the two wake models used
throughout this paper,
\begin{equation}
\boldsymbol r_w\leftarrow\boldsymbol r_w+\Delta t\,\times
\begin{cases}\boldsymbol q(\boldsymbol r_w) & \text{free wake (rolls up; nonlinear)},\\
U\boldsymbol e_x & \text{straight wake \citep[the assumption of][]{gordillo2025}}.\end{cases}
\label{eq:wake}
\end{equation}
The force is obtained from the impulse of the whole vortex system rather than from the surface pressures, which avoids the
leading-edge singularity of the flat plate. With $\boldsymbol P=\rho\sum_k\Gamma_k\,(z_k,-x_k)$ over the bound and wake
vortices, the thrust is $T=dP_x/dt$, and its mean over an interval $[t_0,t_1]$ is exactly given by
\begin{equation}
\overline{C_T}=\frac{P_x(t_1)-P_x(t_0)}{\tfrac12\rho U^2c\,(t_1-t_0)}.
\label{eq:impulse}
\end{equation}
Since the geometry is exact and nothing is linearized, the code includes the large-amplitude effects that are omitted in
Garrick's formula. Moreover, in the free-wake mode it also includes the roll-up of the wake into the reverse von K\'arm\'an
street (Fig.~\ref{fig:wakes}).

\begin{figure}[t]
\centering\includegraphics[width=0.6\textwidth]{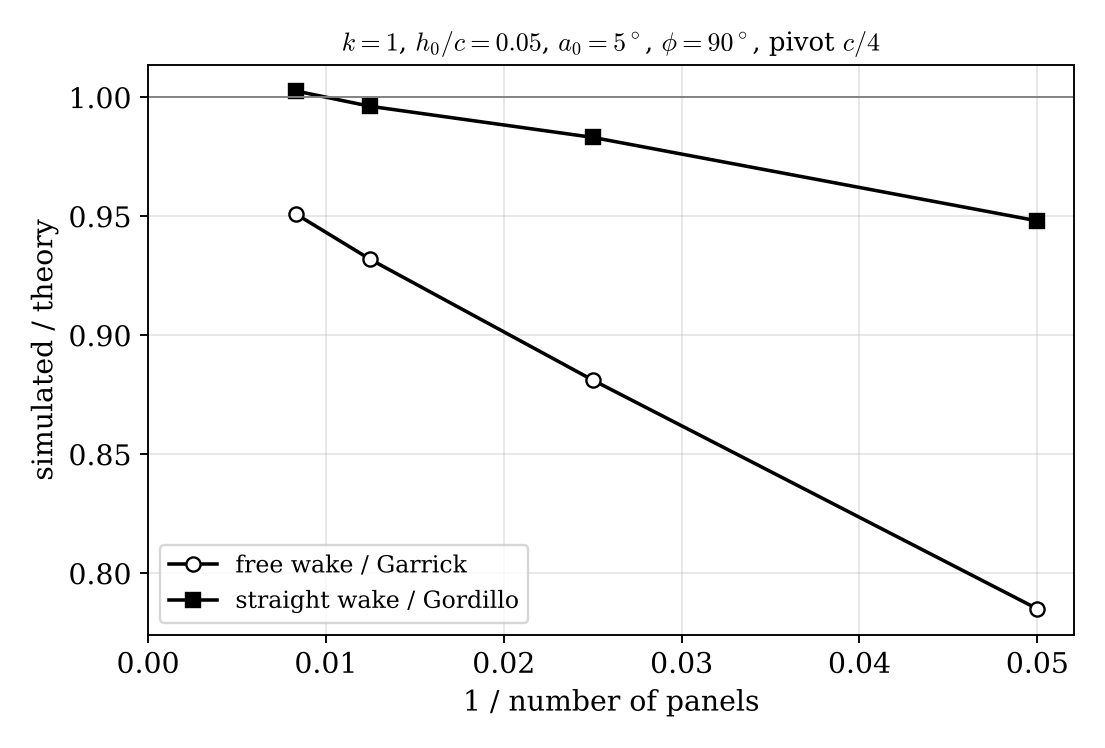}
\caption{Convergence with the number of panels at $k=1$, $h_0/c=0.05$, $a_0=5^\circ$, $\phi=90^\circ$, pivot at $c/4$. Both wake
models approach their theory linearly in $1/N$; the free-wake values are therefore extrapolated from $N$ and $2N$ panels.}\label{fig:vlmconv}
\end{figure}

\paragraph{Implementation} In the body frame, the influence of the bound vortices on the collocation points does not change
with time, since the foil is rigid. Therefore, the $N\times N$ matrix $A$ of Eq.~\eqref{eq:nopen} is LU-factorized only once,
and at each step the bordered system \eqref{eq:nopen}--\eqref{eq:kelvin} is solved with two back-substitutions
(Algorithm~\ref{alg:vlm}). The cost of a step is dominated by the wake-on-wake sum in $\boldsymbol q(\boldsymbol r_w)$ in
Eq.~\eqref{eq:wake}, which is $O(n_w^2)$ for $n_w$ wake vortices, and therefore a free-wake run costs $O(n_{\rm steps}^2)$.
The Biot--Savart sums are compiled with Numba. The time step is chosen as $\Delta t=c/(NU)$, so that the wake spacing equals the
panel length, and the number of panels is $N=\max\big(40,\lceil120k/\pi\rceil\big)$, which gives at least 40 panels and at least
120 steps per period. Each motion is run for five periods, where the amplitude is ramped smoothly in the first period, and
$\overline{C_T}$ is computed over the last two periods with Eq.~\eqref{eq:impulse}. Fig.~\ref{fig:vlmconv} shows that the
free-wake thrust converges linearly in $1/N$. Therefore, every free-wake value is computed with $N$ and $2N$ panels and
extrapolated as $C_T\approx2C_T(2N)-C_T(N)$. The straight-wake result converges faster and is computed with $N$ panels. The
computation of the \VlmN{} database motions used in Section~\ref{sec:inviscid} took \VlmHours{}\,h in total.

\begin{algorithm}[H]
\caption{One time step of the unsteady vortex-lattice method}\label{alg:vlm}
\begin{algorithmic}[1]
\Require bound points $\boldsymbol r^b_n$, collocation points $\boldsymbol r^c_m$, normals $\boldsymbol n_m$ (body frame);
LU factors of $A$, $A_{mn}=\boldsymbol u(\boldsymbol r^c_m;\boldsymbol r^b_n,1)\cdot\boldsymbol n_m$; wake $\{(\boldsymbol r_w,\Gamma_w)\}$; time $t$
\State place the foil at $h(t)$, $\theta(t)$; compute $\boldsymbol r^b_n,\boldsymbol r^c_m,\boldsymbol n_m,\boldsymbol V_b(\boldsymbol r^c_m)$
\State $\boldsymbol r_s\gets\boldsymbol r_{TE}+0.25\,U\Delta t\,\boldsymbol e_x$ \Comment{position of the new wake vortex}
\State $r_m\gets-\big[U\boldsymbol e_x+\sum_w\boldsymbol u(\boldsymbol r^c_m;\boldsymbol r_w,\Gamma_w)-\boldsymbol V_b(\boldsymbol r^c_m)\big]\cdot\boldsymbol n_m$;\quad
$b_m\gets\boldsymbol u(\boldsymbol r^c_m;\boldsymbol r_s,1)\cdot\boldsymbol n_m$
\State $\boldsymbol y\gets A^{-1}\boldsymbol r$,\quad $\boldsymbol\zeta\gets A^{-1}\boldsymbol b$ \Comment{two back-substitutions with the stored LU factors}
\State $\Gamma_s\gets\big(-\sum_w\Gamma_w-\boldsymbol 1^{\mathsf T}\boldsymbol y\big)/\big(1-\boldsymbol 1^{\mathsf T}\boldsymbol\zeta\big)$,\quad
$\boldsymbol\Gamma\gets\boldsymbol y-\Gamma_s\boldsymbol\zeta$ \Comment{eqs.~\eqref{eq:nopen}--\eqref{eq:kelvin}}
\State append $(\boldsymbol r_s,\Gamma_s)$ to the wake; record $P_x=\sum_k\Gamma_kz_k$ \Comment{impulse, eq.~\eqref{eq:impulse}}
\State move the wake with eq.~\eqref{eq:wake} (free or straight); $t\gets t+\Delta t$
\end{algorithmic}
\end{algorithm}

\subsection{Verification}\label{sec:verify}
\begin{figure}[!htbp]
\centering
\includegraphics[width=0.8\textwidth]{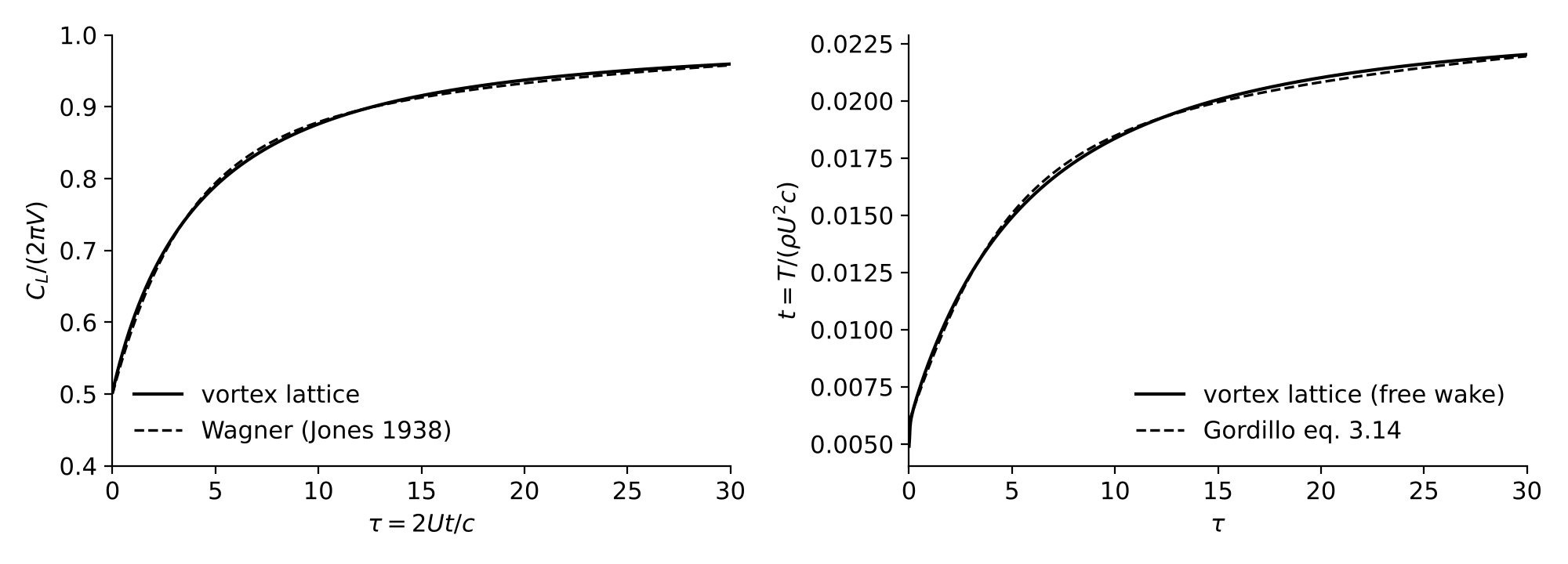}\\
\includegraphics[width=0.8\textwidth]{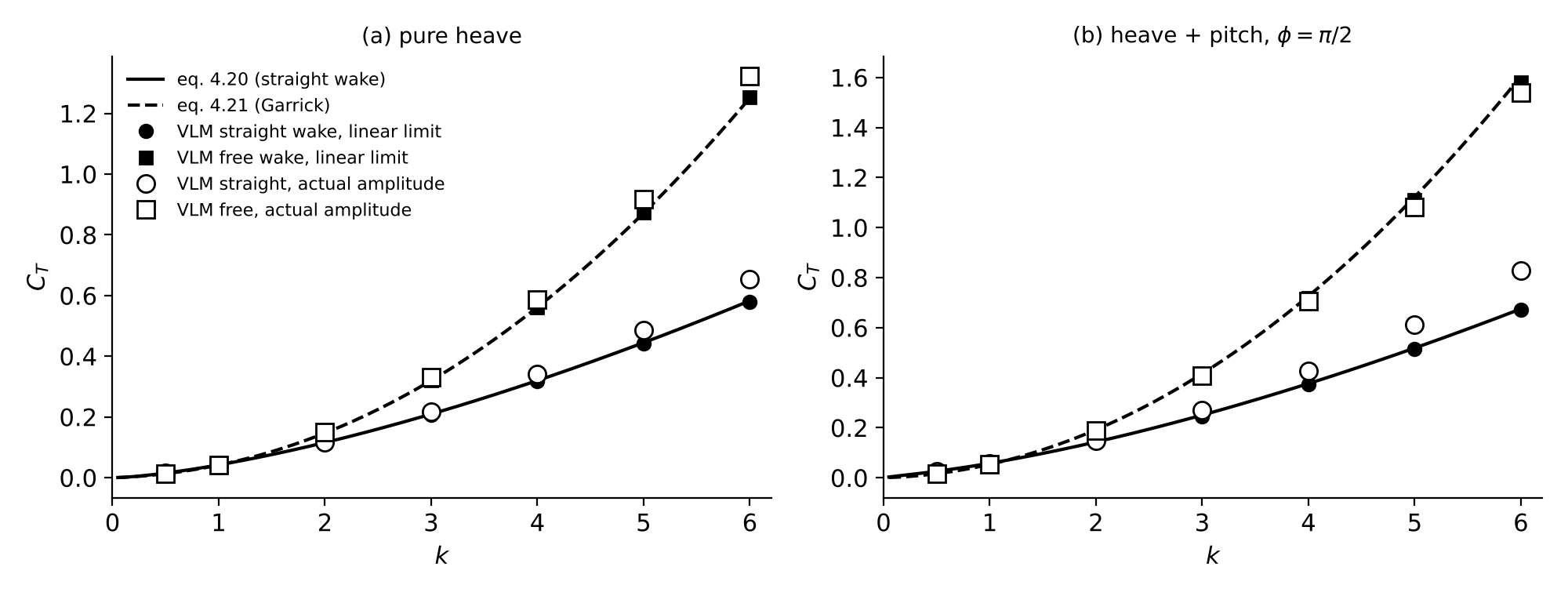}\\
\includegraphics[width=0.8\textwidth]{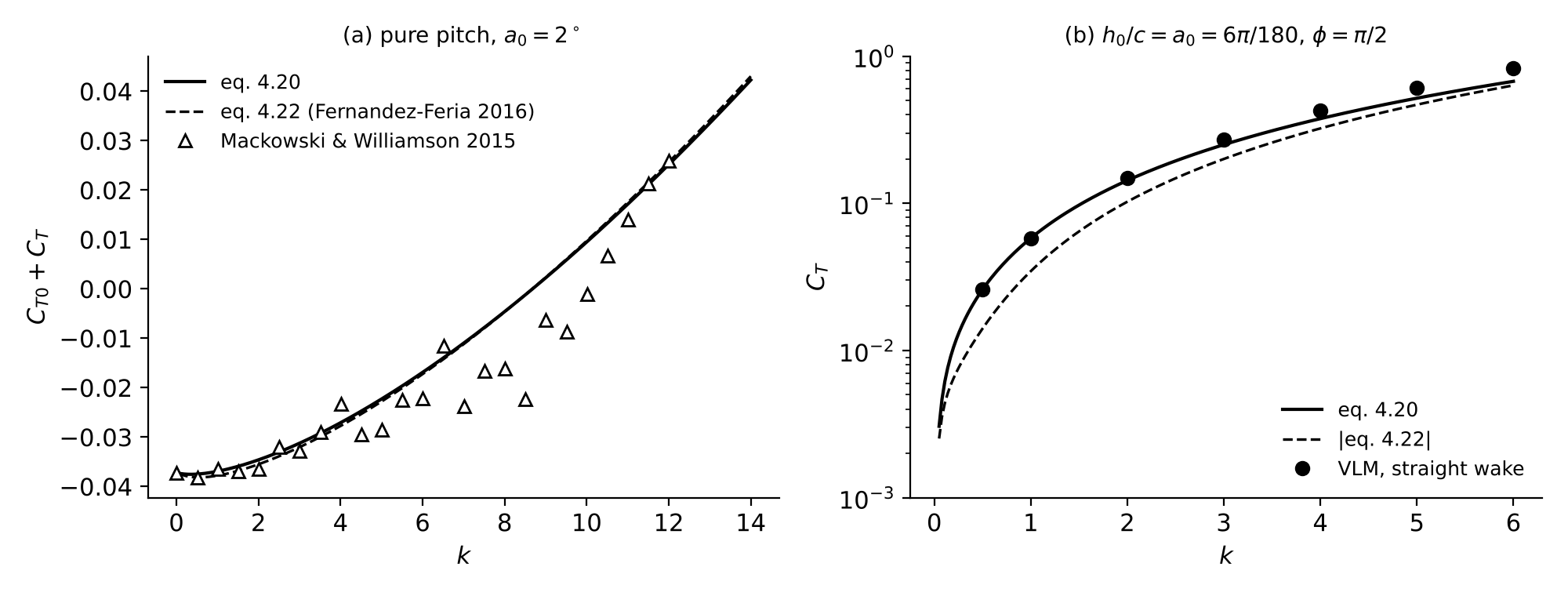}
\caption{Verification of level 0. Top: Wagner problem. Middle: fig.~8 of Gordillo~\cite{gordillo2025}, (a) pure heave $h_0/c=6\pi/180$,
(b) heave and pitch $h_0/c=a_0=6\pi/180$, $\phi=\pi/2$, pitch axis at the quarter chord; filled symbols, linear limit of the code;
open symbols, the code at the actual amplitude. Bottom: fig.~9 of Gordillo~\cite{gordillo2025}, with the measurements of
Mackowski and Williamson~\cite{mackowski2015} in (a).}\label{fig:verify}
\end{figure}

Table~\ref{tab:verify} and Fig.~\ref{fig:verify} compare the two evaluations of Garrick's formula and the vortex-lattice code
with the classical results, where each result is computed as in the original work. In particular, for fig.~8 of
Gordillo~\cite{gordillo2025}, the code agrees with the linear theory in the linear limit (amplitudes reduced fivefold and
thrust scaled by 25). At the actual amplitude, the code departs from the linear theory once $k^2h_0/c\gtrsim1$, which is
consistent with Gordillo's criterion.

\begin{table}[!htbp]
\centering\small
\caption{Verification of level 0.}\label{tab:verify}
\begin{tabular}{p{0.5\textwidth}p{0.42\textwidth}}
\toprule
Check & Result\\\midrule
Garrick: original construction vs closed form (2000 random motions) & max.\ difference \VOneErr\\
Theodorsen function vs tables ($k=0.1$--1) & agreement to 4 decimals\\
Steady lift slope, flat plate / NACA 2412 / 4412 & \VThreeSlope{} (theory $2\pi=6.283$)\\
Zero-lift angle, NACA 2412 / 4412 & \VThreeAlz{} (thin airfoil \VThreeAlzT)\\
Wagner problem \citep{wagner1925,jones1938}: lift / thrust & max.\ error \VFourLift\,\% / \VFourThrust\,\%\\
\cite{gordillo2025} fig.~2: thrust history, free wake & periodic state equals Garrick; mean within \VFiveErr\,\%\\
\cite{gordillo2025} fig.~4: vertical velocity of the wake & amplitude $\VSixA V$, $\VSixB V$, $\VSixC V$ at $k=0.5,2,8$\\
\cite{gordillo2025} fig.~8, linear limit, $k=0.5$--6 & straight wake vs eq.~4.20 within \VEightS\,\%; free wake vs Garrick within \VEightF\,\%\\
\cite{gordillo2025} fig.~9(a) with \cite{mackowski2015} & eq.~4.20 r.m.s.\ error \VNineRms{} in $C_T$\\\bottomrule
\end{tabular}
\end{table}

\subsection{Levels 1 to 3}\label{sec:l123}
\paragraph{Level 1: viscous losses} A real foil loses thrust to the skin friction and form drag, which are present even when the
foil is at rest ($C_{D0}$), and to the drag of a plate inclined to the stream, which for a pitching foil averages to
$2\sinsq$~\cite{floryan2017}. Moreover, viscosity also weakens the leading-edge suction that produces Garrick's thrust.
Therefore, level~1 is written as $C_T=\CTG F-C_{D0}-2\sinsq$, and the factor $F$ is chosen by the selection. Our earlier
selection, made with the uncorrected suction term, chose $F=g(\alpha_e,Re)$ (law M1-L), in which $\cos\alpha_e$ projects the
force onto the stream and $\sqrt{\alpha_e}$ attenuates the suction at low Reynolds number. The simplest alternative is a
constant, $F=s$ (law $S_0$), which we call the \emph{thrust-efficiency factor}. It is the fraction of Garrick's inviscid thrust
that a real foil delivers once the drag terms are accounted for separately, and it combines the loss of leading-edge
suction to viscosity, separation, finite span and facility effects. We note that $s$ is not the propulsive efficiency $\eta$ of
the flapping-foil literature, which is the ratio of the thrust power to the input power.

\paragraph{Level 2: dynamic stall} Above an effective angle of about $30^\circ$, a leading-edge vortex forms and is shed
(Fig.~\ref{fig:wakes}d). Its effect depends on the time available for its growth relative to the period, which is measured by
$k$. Level~2 (M1-k) multiplies $F$ by $[1+\gamma H(\alpha_e)\ln(k/k^*)]_+$, where $H$ switches the term on above
$\alpha_e=0.52$\,rad and $k^*=1.8$ is the frequency at which the term changes sign.

\paragraph{Level 3: Strouhal term} At high Strouhal number, the measured thrust rises faster than predicted by the lower levels.
Therefore, level~3 (M2) adds the term $\delta\,St^2\cos^2\alpha_e$. In Section~\ref{sec:inviscid}, we examine whether this term
has an inviscid origin.

\section{Discovery methodology}\label{sec:method}
In this work, the terms of each level of the hierarchy are not postulated but selected from the data, and this selection is the
core of the present work. In this section, we first explain why the free-form symbolic regression is not sufficient and how it
is combined with two quantum-inspired optimizers (Section~\ref{sec:overview}). Next, we state the selection problem precisely
(Section~\ref{sec:problem}) and describe the five steps of the workflow, namely the symbolic regression, the ingredients and
library, the term selection by QIEA, the exact constants by QUBO, and the validation (Sections~\ref{sec:s1}--\ref{sec:s5}). Each
optimizer is illustrated on a toy problem, which is small enough to be checked by hand. The role of the vortex-lattice code in
the workflow is described in Section~\ref{sec:vlmrole}, and finally the whole workflow is demonstrated on a problem with a known
answer in Section~\ref{sec:toy}.

\subsection{Limitations of symbolic regression}\label{sec:overview}
\begin{figure}[!htbp]
\centering\includegraphics[width=0.93\textwidth]{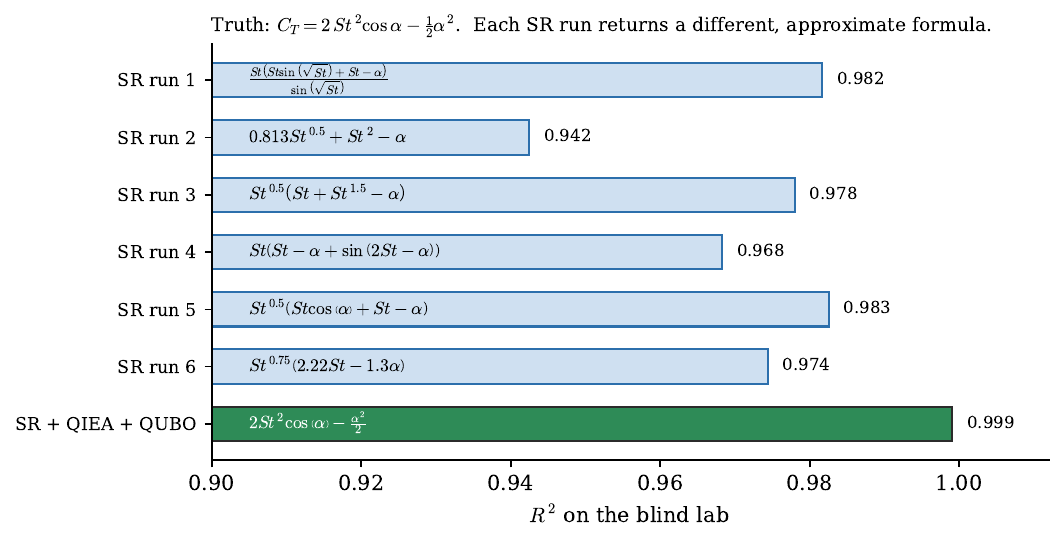}
\caption{Symbolic regression alone, on the worked example of Section~\ref{sec:toy}: \ToyRuns{} runs with different seeds give \ToyRuns{}
different approximate formulas (blind $R^2$ \ToySRWorst--\ToySRBest). The workflow recovers the true law (green).}\label{fig:whysr}
\end{figure}

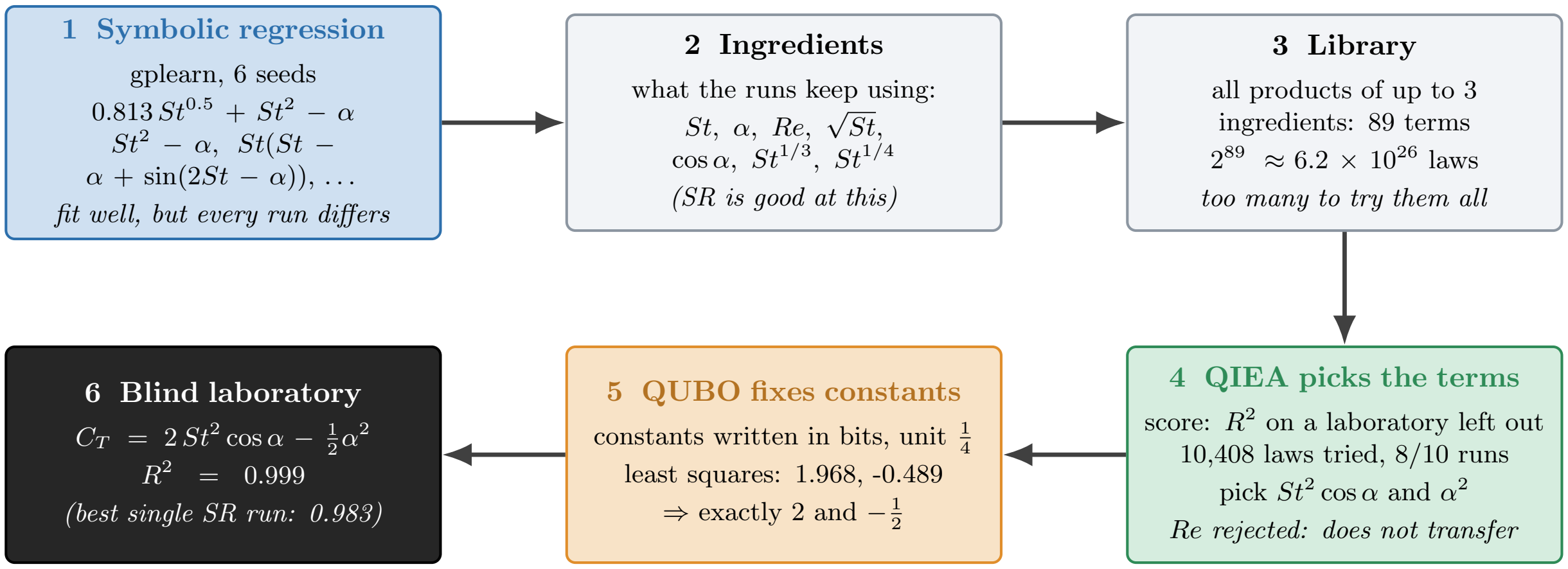
\begin{figure}[!htbp]
\centering\resizebox{\textwidth}{!}{
\definecolor{wfSR}{HTML}{CFE0F1}\definecolor{wfSRd}{HTML}{2C6FAC}
\definecolor{wfQI}{HTML}{D6EDDF}\definecolor{wfQId}{HTML}{2E8B57}
\definecolor{wfQU}{HTML}{F8E3C7}\definecolor{wfQUd}{HTML}{E08E2B}
\definecolor{wfGr}{HTML}{F2F4F7}\definecolor{wfGrd}{HTML}{8C96A1}
\begin{tikzpicture}[font=\footnotesize,
  box/.style={draw, line width=0.9pt, rounded corners=3pt, minimum width=5.2cm, minimum height=2.6cm, align=center,
              inner sep=4pt, text width=4.95cm, execute at begin node={\hyphenpenalty=10000}},
  hd/.style={font=\small\bfseries},
  ar/.style={-{Latex[length=3.6mm,width=2.8mm]}, line width=1.5pt, color=black!75}]
\node[box, fill=wfSR, draw=wfSRd] (b1) at (0,0) {{\color{wfSRd}\small\bfseries 1\; Symbolic regression}\\[4pt]
  gplearn, \ToyRuns{} seeds\\[2pt] $0.813\,St^{0.5}+St^2-\alpha$\\ $St^2-\alpha$,\ \ $St(St-\alpha+\sin(2St-\alpha))$, \dots\\[2pt]
  \textit{fit well, but every run differs}};
\node[box, fill=wfGr, draw=wfGrd] (b2) at (6.75,0) {{\small\bfseries 2\; Ingredients}\\[4pt]
  what the runs keep using:\\[2pt] $St,\ \alpha,\ Re,\ \sqrt{St}$,\\ $\cos\alpha,\ St^{1/3},\ St^{1/4}$\\[2pt] \textit{(SR is good at this)}};
\node[box, fill=wfGr, draw=wfGrd] (b3) at (13.5,0) {{\small\bfseries 3\; Library}\\[4pt]
  all products of up to 3\\ ingredients: \ToyLib{} terms\\[2pt] $2^{\ToyLib}\approx$ \ToyLaws{} laws\\[2pt] \textit{too many to try them all}};
\node[box, fill=wfQI, draw=wfQId] (b4) at (13.5,-4.0) {{\color{wfQId}\small\bfseries 4\; QIEA picks the terms}\\[4pt]
  score: $R^2$ on a laboratory left out\\ \ToyEvals{} laws tried, \ToyHits/10 runs\\[2pt] pick $St^2\cos\alpha$ and $\alpha^2$\\[2pt]
  \textit{$Re$ rejected: does not transfer}};
\node[box, fill=wfQU, draw=wfQUd] (b5) at (6.75,-4.0) {{\color{wfQUd!80!black}\small\bfseries 5\; QUBO fixes constants}\\[4pt]
  constants written in bits, unit $\tfrac14$\\[2pt] least squares: \ToyLSa, \ToyLSb\\[2pt] $\Rightarrow$ exactly $2$ and $-\tfrac12$};
\node[box, fill=black!85, draw=black, text=white] (b6) at (0,-4.0) {{\small\bfseries 6\; Blind laboratory}\\[4pt]
  $C_T=2\,St^2\cos\alpha-\tfrac12\alpha^2$\\[2pt] $R^2=\ToyBlind$\\[2pt] \textit{(best single SR run: \ToySRBest)}};
\draw[ar] (b1) -- (b2); \draw[ar] (b2) -- (b3); \draw[ar] (b3) -- (b4); \draw[ar] (b4) -- (b5); \draw[ar] (b5) -- (b6);
\end{tikzpicture}}
\caption{The discovery workflow, with the numbers of the worked example of Section~\ref{sec:toy}.}\label{fig:workflow}
\end{figure}

Symbolic regression (SR) evolves expression trees, built from the variables and a few operations, by mutation and crossover,
and keeps the trees that fit the data~\cite{schmidt2009,cranmer2023}. Since it assumes no functional form, it is good at
revealing the \emph{ingredients} of a law, i.e., the variables that matter and the functions through which they enter. However,
for the present problem SR alone has five weaknesses (Fig.~\ref{fig:whysr}). First, every run returns a different formula.
Second, the constants are approximate, and therefore forms such as $\pi/4$ or $\tfrac12$ are not recognized. Third, SR
minimizes the pooled error, which rewards fitting the differences between laboratories when several laboratories are present.
Fourth, physical constraints cannot be imposed. Fifth, special functions such as Theodorsen's $C(k)$ cannot be generated from
elementary operations. In our workflow (Fig.~\ref{fig:workflow}), we keep SR for what it does well and assign the remaining
tasks to two combinatorial optimizers, which work on \emph{choices} rather than on formulas. QIEA decides which terms to keep
under any score and constraint, whereas QUBO decides their exact constants.

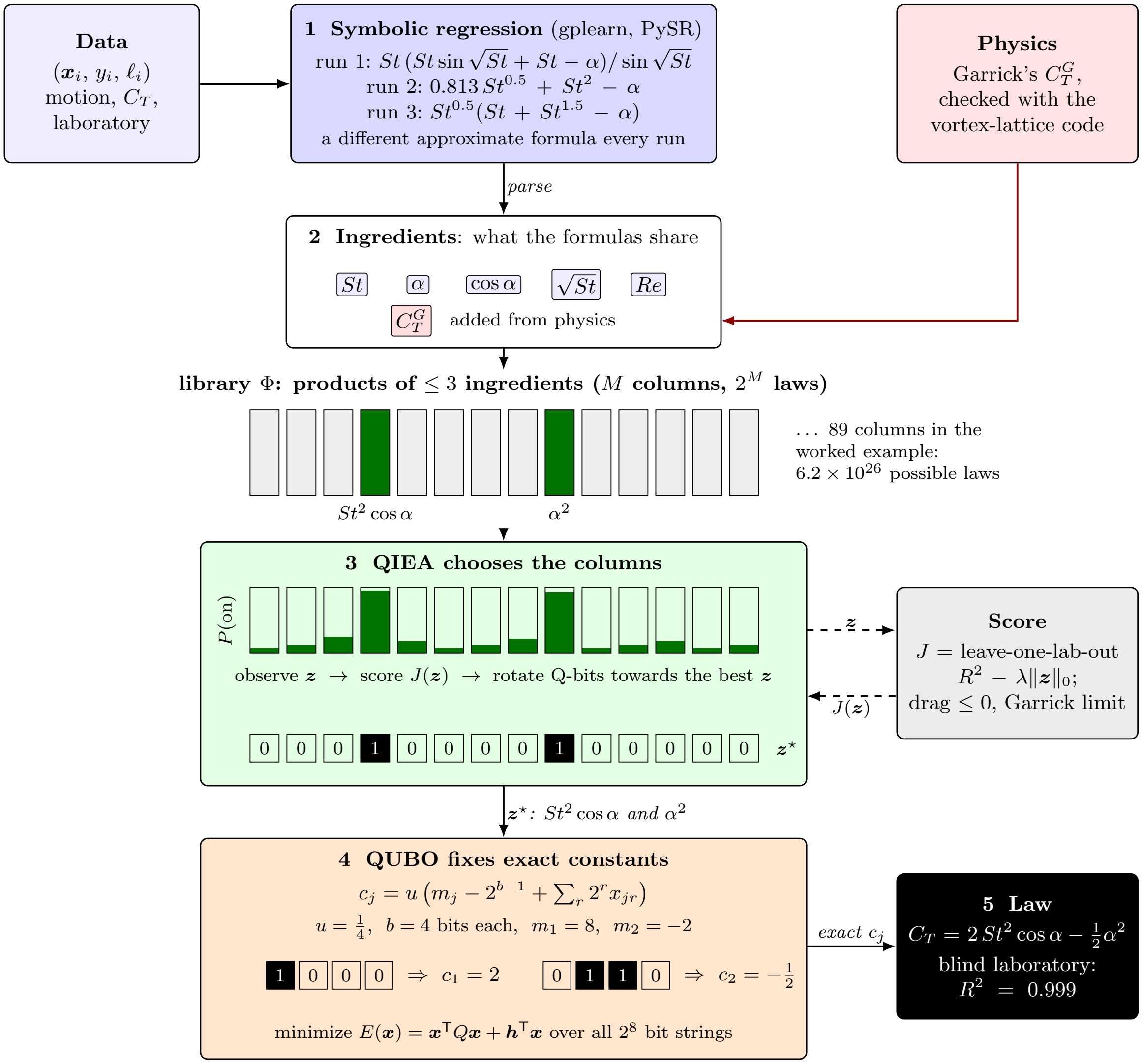
\begin{figure}[!htbp]
\centering
\resizebox{0.92\textwidth}{!}{%
\begin{tikzpicture}[font=\footnotesize, >={Latex[length=2mm]},
  bx/.style={draw, rounded corners=3pt, align=center, line width=0.6pt},
  ar/.style={->, thick}, lbl/.style={font=\scriptsize\itshape, inner sep=1pt},
  chip/.style={draw, rounded corners=1pt, inner sep=1.8pt, fill=blue!7}]
\node[bx, text width=2.7cm, fill=blue!7, minimum height=2.4cm] (data) at (1.5,0) {\textbf{Data}\\[2pt] $(\boldsymbol x_i,\,y_i,\,\ell_i)$\\ motion, $C_T$,\\ laboratory};
\node[bx, text width=6.2cm, fill=blue!15, minimum height=2.4cm] (sr) at (7.6,0) {\textbf{1\; Symbolic regression} (gplearn, PySR)\\[3pt]
 run 1:\ \ToySRa\\ run 2:\ \ToySRb\\ run 3:\ \ToySRc\\ \scriptsize a different approximate formula every run};
\node[bx, text width=3.4cm, fill=red!11, minimum height=2.4cm] (phys) at (15.4,0) {\textbf{Physics}\\[2pt] Garrick's $C_T^G$,\\ checked with the\\ vortex-lattice code};
\draw[ar] (data) -- (sr);
\node[bx, minimum width=6.6cm, minimum height=2.0cm, anchor=north] (ing) at (7.6,-2.0) {};
\node[font=\footnotesize, anchor=north] at (7.6,-2.07) {\textbf{2\; Ingredients}: what the formulas share};
\foreach \t/\x in {$St$/5.3,$\alpha$/6.3,$\cos\alpha$/7.45,$\sqrt{St}$/8.7,$Re$/9.8}{\node[chip] at (\x,-3.05) {\t};}
\node[chip, fill=red!13] at (6.2,-3.6) {$C_T^G$}; \node[font=\scriptsize, anchor=west] at (6.65,-3.6) {added from physics};
\draw[ar] (sr) -- node[lbl, right]{parse} (ing);
\draw[ar, red!55!black] (phys.south) |- (10.9,-3.6);
\node[font=\footnotesize\bfseries] at (7.6,-4.55) {library $\Phi$: products of $\le3$ ingredients ($M$ columns, $2^M$ laws)};
\foreach \j in {1,...,14}{\pgfmathsetmacro{\xx}{3.75+(\j-1)*0.56}
  \ifnum\j=4 \fill[green!45!black] (\xx,-6.25) rectangle ++(0.44,1.3);\else\ifnum\j=9 \fill[green!45!black] (\xx,-6.25) rectangle ++(0.44,1.3);\else\fill[gray!14] (\xx,-6.25) rectangle ++(0.44,1.3);\fi\fi
  \draw (\xx,-6.25) rectangle ++(0.44,1.3);}
\node[font=\scriptsize] at (5.65,-6.5) {$St^2\cos\alpha$}; \node[font=\scriptsize] at (8.45,-6.5) {$\alpha^2$};
\draw[ar] (ing.south) -- (7.6,-4.35);
\node[font=\scriptsize, align=left, anchor=west] at (11.9,-5.6) {$\dots$ \ToyLib{} columns in the\\ worked example:\\ \ToyLaws{} possible laws};
\node[bx, fill=green!11, minimum width=9.2cm, minimum height=3.7cm, anchor=north] (qiea) at (7.6,-6.95) {};
\node[font=\footnotesize\bfseries, anchor=north] at (7.6,-7.02) {3\; QIEA chooses the columns};
\foreach \p [count=\j] in {0.08,0.12,0.25,0.95,0.18,0.08,0.12,0.22,0.92,0.08,0.12,0.18,0.08,0.12}{\pgfmathsetmacro{\xx}{3.75+(\j-1)*0.56}
  \fill[green!45!black] (\xx,-8.65) rectangle ++(0.44,\p); \draw (\xx,-8.65) rectangle ++(0.44,1.0);}
\node[font=\scriptsize, rotate=90] at (3.4,-8.15) {$P(\text{on})$};
\node[font=\scriptsize] at (7.6,-9.0) {observe $\boldsymbol z$ $\;\rightarrow\;$ score $J(\boldsymbol z)$ $\;\rightarrow\;$ rotate Q-bits towards the best $\boldsymbol z$};
\foreach \b [count=\j] in {0,0,0,1,0,0,0,0,1,0,0,0,0,0}{\pgfmathsetmacro{\xx}{3.75+(\j-1)*0.56}
  \ifnum\b=1 \filldraw[fill=black] (\xx,-10.3) rectangle ++(0.44,0.42); \node[text=white, font=\scriptsize] at (\xx+0.22,-10.09) {1};
  \else \draw (\xx,-10.3) rectangle ++(0.44,0.42); \node[font=\scriptsize] at (\xx+0.22,-10.09) {0};\fi}
\node[font=\scriptsize, anchor=west] at (11.6,-10.09) {$\boldsymbol z^\star$};
\draw[ar] (7.6,-6.75) -- (7.6,-6.95);
\node[bx, text width=3.4cm, fill=gray!15, minimum height=2.3cm] (score) at (15.4,-8.8) {\textbf{Score}\\[2pt] $J=$ leave-one-lab-out\\ $R^2-\lambda\|\boldsymbol z\|_0$;\\ drag $\le0$, Garrick limit};
\draw[ar, dashed] (12.2,-8.3) -- node[lbl, above]{$\boldsymbol z$} (13.55,-8.3);
\draw[ar, dashed] (13.55,-9.3) -- node[lbl, below]{$J(\boldsymbol z)$} (12.2,-9.3);
\node[bx, fill=orange!20, minimum width=9.2cm, minimum height=3.35cm, anchor=north] (qubo) at (7.6,-11.45) {};
\draw[ar] (7.6,-10.65) -- node[lbl, right]{$\boldsymbol z^\star$: $St^2\cos\alpha$ and $\alpha^2$} (7.6,-11.45);
\node[font=\footnotesize\bfseries, anchor=north] at (7.6,-11.52) {4\; QUBO fixes exact constants};
\node at (7.6,-12.3) {$c_j=u\,\big(m_j-2^{b-1}+\textstyle\sum_r 2^r x_{jr}\big)$};
\node[font=\scriptsize] at (7.6,-12.8) {$u=\tfrac14$,\ \ $b=4$ bits each,\ \ $m_1=\ToyMa$,\ \ $m_2=\ToyMb$};
\foreach \b [count=\j] in {1,0,0,0}{\pgfmathsetmacro{\xx}{4.0+(\j-1)*0.5}
  \ifnum\b=1 \filldraw[fill=black] (\xx,-13.75) rectangle ++(0.42,0.42); \node[text=white, font=\scriptsize] at (\xx+0.21,-13.54) {1};
  \else \draw (\xx,-13.75) rectangle ++(0.42,0.42); \node[font=\scriptsize] at (\xx+0.21,-13.54) {0};\fi}
\node[anchor=west] at (6.0,-13.54) {$\Rightarrow\ c_1=2$};
\foreach \b [count=\j] in {0,1,1,0}{\pgfmathsetmacro{\xx}{8.2+(\j-1)*0.5}
  \ifnum\b=1 \filldraw[fill=black] (\xx,-13.75) rectangle ++(0.42,0.42); \node[text=white, font=\scriptsize] at (\xx+0.21,-13.54) {1};
  \else \draw (\xx,-13.75) rectangle ++(0.42,0.42); \node[font=\scriptsize] at (\xx+0.21,-13.54) {0};\fi}
\node[anchor=west] at (10.2,-13.54) {$\Rightarrow\ c_2=-\tfrac12$};
\node[font=\scriptsize] at (7.6,-14.4) {minimize $E(\boldsymbol x)=\boldsymbol x^{\mathsf T}Q\boldsymbol x+\boldsymbol h^{\mathsf T}\boldsymbol x$ over all $2^8$ bit strings};
\node[bx, text width=3.4cm, fill=black, text=white, minimum height=2.2cm] (law) at (15.4,-13.1) {\textbf{5\; Law}\\[2pt] $C_T=$ \ToyLaw\\[2pt] blind laboratory:\ $R^2=\ToyBlind$};
\draw[ar] (12.2,-13.1) -- node[lbl, above]{exact $c_j$} (law.west);
\end{tikzpicture}}
\caption{Integration of SR, QIEA and QUBO, drawn for the worked example of Section~\ref{sec:toy}. (1) SR runs return different
approximate formulas. (2) The ingredients they share, plus the physics ingredient $\CTG$, are multiplied into the columns of the
library $\Phi$. (3) QIEA keeps one Q-bit per column; it observes candidate laws, sends them to the cross-laboratory score and
rotates the Q-bits towards the best, ending with the columns $\bz^\star$ (green). (4) QUBO writes each constant with four bits
and finds the exact values $2$ and $-\tfrac12$. (5) The law is checked on a blind laboratory.}\label{fig:integration}
\end{figure}

Fig.~\ref{fig:integration} shows how the three methods are coupled. The interface between them is kept simple. SR passes on
the \emph{ingredients} and not the formulas. The products of the ingredients form a library $\Phi$, whose $M$ columns are the
candidate terms, and therefore a law is simply a binary vector $\bz\in\{0,1\}^M$ indicating the columns that are used. QIEA
searches over $\bz$ with any score, including the cross-laboratory score and the physical constraints. Once $\bz^\star$ is
fixed, the problem is linear in the constants, and by writing each constant with a few bits, the search for the exact
constants becomes a second binary problem, which is a QUBO. The physics, i.e., Garrick's $\CTG$ verified with the
vortex-lattice code, enters as an ingredient that cannot be produced by SR.

\subsection{Problem statement}\label{sec:problem}
The data are given as triples $(\boldsymbol x_i,y_i,\ell_i)$, $i=1,\dots,n$, where $\boldsymbol x_i$ represents the motion and
flow parameters, $y_i=C_{T,i}$ is the measured thrust, and $\ell_i\in\{1,\dots,L\}$ is the laboratory. A \emph{library} is a
list of candidate terms $T_1(\boldsymbol x),\dots,T_M(\boldsymbol x)$, and a \emph{law} is a choice of terms, which is encoded
by a binary vector $\bz\in\{0,1\}^M$ as
\begin{equation}
\hat y(\boldsymbol x;\bz,\boldsymbol c)=\sum_{j:\,z_j=1}c_j\,T_j(\boldsymbol x).
\end{equation}
For a given $\bz$, the coefficients are computed by minimizing the squared error with every laboratory weighted equally,
\begin{equation}
\boldsymbol c(\bz;\mathcal L)=\arg\min_{\boldsymbol c}\sum_{l\in\mathcal L}\omega_l\sum_{i:\,\ell_i=l}\big(y_i-\hat y(\boldsymbol x_i;\bz,\boldsymbol c)\big)^2,
\qquad \omega_l=\frac{1}{n_l\,\mathrm{Var}(y_l)},
\label{eq:fit}
\end{equation}
where $\mathcal L$ is a set of laboratories and $n_l$ is the number of values of laboratory $l$. A law is scored by its
leave-one-laboratory-out (LOLO) coefficient of determination, which is given by
\begin{equation}
\mathrm{LOLO}(\bz)=\frac1L\sum_{h=1}^{L}R^2_h\Big(\boldsymbol c\big(\bz;\{1..L\}\setminus\{h\}\big)\Big),
\label{eq:lolo}
\end{equation}
where $R^2_h$ is the $R^2$ on laboratory $h$ of the law fitted without it. Therefore, a law is rewarded only for what transfers
between the laboratories. The selection problem is then given by
\begin{equation}
\max_{\bz}\;J(\bz)=\mathrm{LOLO}(\bz)-\lambda\,\|\bz\|_0
\quad\text{subject to}\quad \bz\in\mathcal C,\ \ \|\bz\|_0\le K,
\label{eq:problem}
\end{equation}
with $\lambda=0.01$ per term and $K$ the maximum number of terms. The constraint set $\mathcal C$ is either (U), where every
drag coefficient is non-positive, or (P), where in addition the inviscid limit is imposed. In the inviscid limit, i.e., for a
thin foil at small amplitude and $Re\to\infty$, the thrust factor multiplying $\CTG$ must lie within 10\,\% of one, so that the
law returns Garrick's thrust. We note that problem \eqref{eq:problem} is combinatorial with $2^M$ laws. The workflow solves it
in five steps, which are described next.

\subsection{Step 1: symbolic regression}\label{sec:s1}
SR is run several times with different random seeds, using gplearn (genetic programming) and PySR~\cite{cranmer2023}, with the
settings given in Table~\ref{tab:settings}. The resulting formulas are not used as laws; instead, they are used only to extract the
ingredients in step 2.

\subsection{Step 2: ingredients and library}
Every SR formula is parsed symbolically. Its \emph{ingredients} are the variables and the simple functions of one variable that
occur anywhere in the formula (e.g., $\cos\alpha$, $\sqrt{St}$, $\log Re$), pooled over all the runs. The physics ingredients
that cannot be produced by SR are then added, which for the thrust problem is Garrick's $\CTG$. The library consists of all the
products of up to three ingredients. For the thrust problem, the library was fixed in advance from the ingredients of the
earlier phases and is listed in Table~\ref{tab:library}. It consists of seventeen factors multiplying $\CTG$, two additive
Strouhal terms and six drag terms ($M=25$).

\begin{table}[!htbp]
\centering\small
\caption{Library of the thrust problem ($M=25$). $I_c=1$ for combined heave and pitch, 0 otherwise.}\label{tab:library}
\footnotesize\begin{tabular}{lp{0.74\textwidth}}
\toprule
Type & Terms\\\midrule
thrust, $\CTG\times$ & $1,\ \sqrt{\alpha_e},\ \cos\alpha_e,\ \cos^2\alpha_e,\ \alpha_e,\ (1+(\alpha_e/0.5)^2)^{-1},\ g(\alpha_e,Re),\ 1-e^{-Re/10^4},\ 1-e^{-Re/10^5},\ \log_{10}Re/5,$
$H(\alpha_e)\ln(k/k^*),\ I_c\cos\phi,\ I_c\sin\phi,\ I_c\cos2\phi,\ I_c\sin2\phi,\ 0.12-t/c,\ k^2h_0/(1+k^2h_0)$\\
additive thrust & $St^2,\ St^2\cos^2\alpha_e$\\
drag (coefficient $\le0$) & $C_{D0},\ \sinsq,\ Re^{-1/2},\ t/c,\ \alpha_e^2,\ 1$\\\bottomrule
\end{tabular}
\end{table}

\subsection{Step 3: term selection by QIEA}
\begin{figure}[!htbp]
\centering\includegraphics[width=0.97\textwidth]{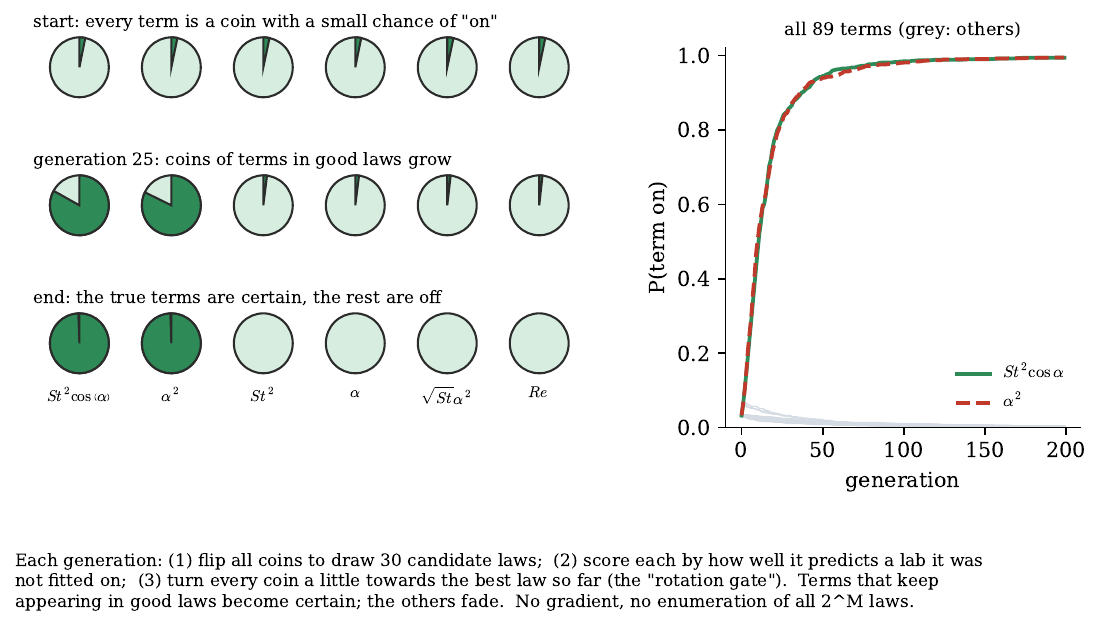}
\caption{QIEA as weighted coins (green sector: probability that the term is in the law), for six of the 89 library terms of the
worked example at the start, after 25 generations and at the end; right: all 89 probabilities during the run (green: $St^2\cos\alpha$; red dashed: $\alpha^2$; gray: the other terms).}\label{fig:qieasimple}
\end{figure}

QIEA~\cite{han2002} keeps one \emph{Q-bit} per library term, which is an angle $\theta_j\in(0,\pi/2)$ whose state
$\cos\theta_j|0\rangle+\sin\theta_j|1\rangle$ gives ``term on'' with probability $\sin^2\theta_j$. A population of $P$ Q-bit
strings is \emph{observed}, i.e., sampled, to give the candidate laws. Each feasible candidate is scored by $J$, and every angle is
\emph{rotated} by $\Delta\theta$ towards the best law found so far (Algorithm~\ref{alg:qiea}). In other words, each term can be
viewed as a weighted coin, and the coins of the terms that keep appearing in good laws are turned towards ``on''
(Fig.~\ref{fig:qieasimple}). The main advantage of QIEA is that it needs only the value of $J$, and therefore the
cross-laboratory score and the constraints enter directly. Moreover, it needs no gradient and evaluates only a small fraction of
the $2^M$ laws. A final local search tries single additions, removals and swaps of terms.

\begin{algorithm}[H]
\caption{QIEA for term selection}\label{alg:qiea}
\begin{algorithmic}[1]
\Require library of $M$ terms, score $J$, constraints $\mathcal C$, $K$; population $P$, generations $G$, step $\Delta\theta$
\State $\theta_j\gets\arcsin\sqrt{p_0}$ for all $j$ and all $P$ members \Comment{small initial probability $p_0=\min(\tfrac12,3/M)$}
\State $\bz^\star\gets$ none, $J^\star\gets-\infty$
\For{$g=1,\dots,G$}
  \For{each member $m$} \State draw $z_{mj}\sim\mathrm{Bernoulli}(\sin^2\theta_{mj})$ \Comment{observe}
     \If{$\bz_m\in\mathcal C$, $1\le\|\bz_m\|_0\le K$ and $J(\bz_m)>J^\star$} \State $\bz^\star\gets\bz_m$, $J^\star\gets J(\bz_m)$ \EndIf
  \EndFor
  \State $\theta_{mj}\gets\mathrm{clip}\big(\theta_{mj}+\Delta\theta\,(z^\star_j-z_{mj}),\ \epsilon,\ \tfrac\pi2-\epsilon\big)$ \Comment{rotation gate}
\EndFor
\State local search from $\bz^\star$: single add / remove / swap while $J$ improves
\State \Return $\bz^\star$
\end{algorithmic}
\end{algorithm}

\begin{figure}[!htbp]
\centering\includegraphics[width=0.85\textwidth]{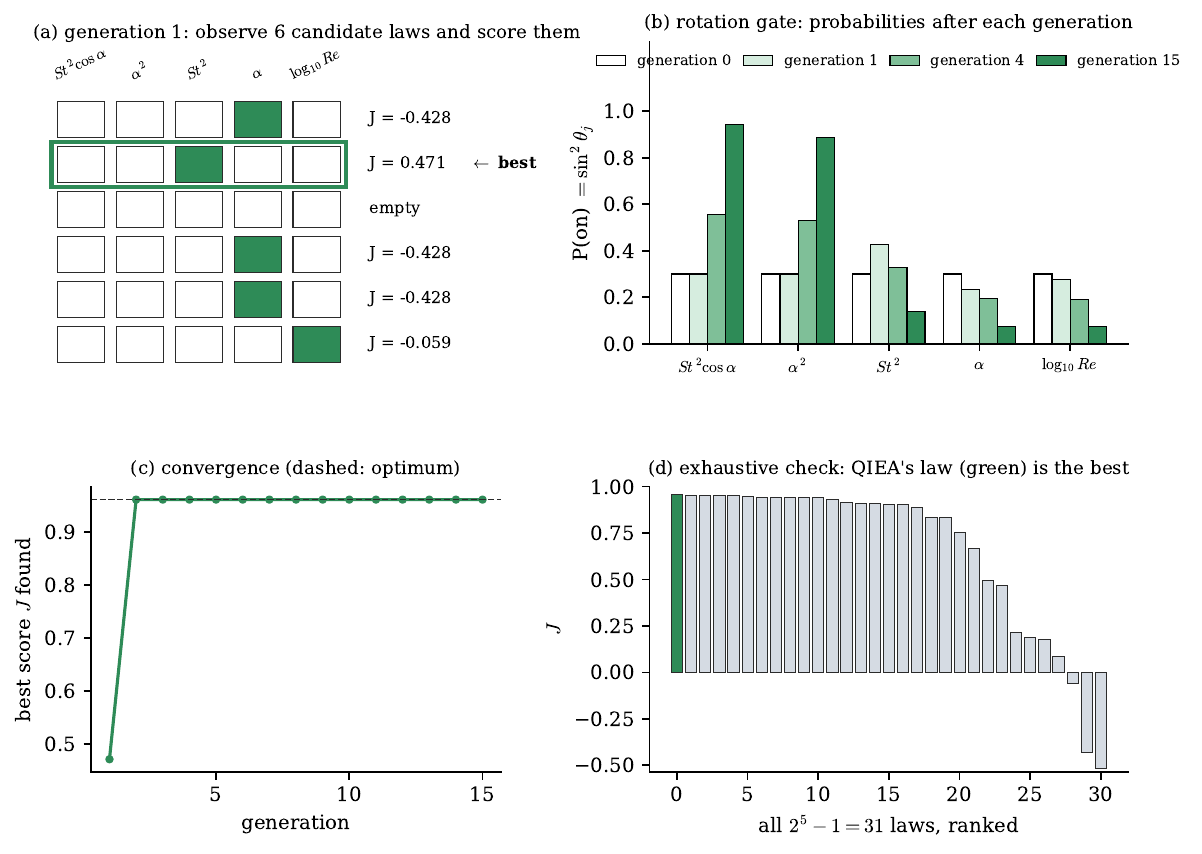}
\caption{QIEA on a five-term toy library. (a) Generation 1: six observed laws (green: term on) and their scores $J$.
(b) Probability that each term is on after generations 0, 1, 4 and 15: the rotation gate turns the Q-bits of the true terms towards
``on''. (c) Best score found per generation (dashed: global optimum). (d) All 31 laws ranked by $J$; the law found by QIEA (green)
is the best.}\label{fig:qieatoy}
\end{figure}

\paragraph{QIEA on a toy problem} Fig.~\ref{fig:qieatoy} shows the results of Algorithm~\ref{alg:qiea} on a library of five
terms, $St^2\cos\alpha$, $\alpha^2$, $St^2$, $\alpha$ and $\log_{10}Re$, for the data of Section~\ref{sec:toy}, whose true law
uses the first two terms. All the Q-bits start at $P(\text{on})=0.3$. In the first generation, six laws are observed and scored
(Fig.~\ref{fig:qieatoy}a). The best of them, $\{St^2\}$, is only a partial answer, but it is enough to start updating the probabilities.
Within a few generations, the probability of $St^2\cos\alpha$ and $\alpha^2$ rises towards one, while that of $\alpha$ and
$\log_{10}Re$ falls (Fig.~\ref{fig:qieatoy}b), and the best score reaches its final value in the second generation
(Fig.~\ref{fig:qieatoy}c). Since the toy library has only $2^5-1=31$ non-empty laws, the result can be checked against all of
them (Fig.~\ref{fig:qieatoy}d), which shows that the law returned by QIEA is the global optimum. For the thrust library
($M=25$), the same check requires enumerating \NSubsets{} laws, which we perform once as a reference (Section~\ref{sec:s5}).
On the other hand, for the worked example ($M=89$, \ToyLaws{} laws) no such check is possible, and QIEA is the only practical
search.

\subsection{Step 4: QUBO}
A QUBO seeks the binary vector $\bz$ that minimizes a quadratic energy $E(\bz)=\bz^{\mathsf T}Q\bz+\boldsymbol h^{\mathsf T}\bz$.
It is the native problem of the quantum annealers, and it can be solved classically by simulated annealing or, when small, by
enumeration. In this work, we use QUBO in two ways.

\paragraph{Term selection with fixed weights} If the weight $w_j$ of each term is fixed beforehand (here, by fitting each term
alone on top of the best one-term law, with the drag weights clipped at zero), the weighted squared error of a law is exactly
quadratic in $\bz$, which is given by
\begin{gather}
E(\bz)=\sum_l\omega_l\Big\|\boldsymbol y_l-\sum_jz_jw_j\boldsymbol T_{lj}\Big\|^2+\lambda'\sum_jz_j
=\bz^{\mathsf T}Q\bz+\boldsymbol h^{\mathsf T}\bz+\text{const},\label{eq:qubo}\\
Q_{ij}=w_iw_j\sum_l\omega_l\,\boldsymbol T_{li}\!\cdot\!\boldsymbol T_{lj},\qquad
h_j=-2w_j\sum_l\omega_l\,\boldsymbol T_{lj}\!\cdot\!\boldsymbol y_l+\lambda',\nonumber
\end{gather}
where $\boldsymbol T_{lj}$ represents the values of term $j$ on laboratory $l$. Structural rules such as ``exactly one factor of a
group $X$'' are imposed as quadratic penalties $P\,(\sum_{j\in X}z_j-1)^2$. We note that fixing the weights is what makes the
selection a QUBO. However, it is also its limitation, since the fixed weights cannot account for the interaction between the terms.

\begin{figure}[!htbp]
\centering\includegraphics[width=0.97\textwidth]{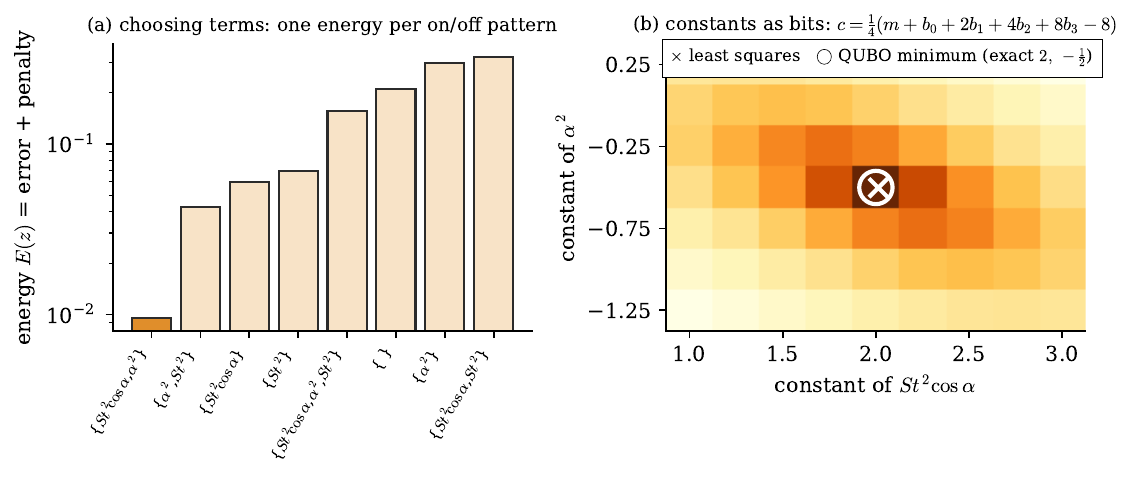}
\caption{QUBO. (a) Term selection: the energy of each on/off pattern of three candidate terms; the lowest is the true pair.
(b) Exact constants: squared error on the grid of quarter-integers (dark: low); the QUBO minimum is the exact pair
$(2,-\tfrac12)$, next to the least-squares point.}\label{fig:qubosimple}
\end{figure}

\paragraph{Exact constants} For the selected terms, each coefficient is written with $b$ bits around its rounded least-squares
value $m_j$ in units of $u$ as
\begin{equation}
c_j=u\Big(m_j-2^{b-1}+\sum_{r=0}^{b-1}2^r x_{jr}\Big),\qquad x_{jr}\in\{0,1\}.
\label{eq:bits}
\end{equation}
The squared error is quadratic in the bits $x_{jr}$, and therefore its minimizer is the best combination of exact multiples of
$u$, e.g., $u=\tfrac14$ or $u=\pi/4$ (Fig.~\ref{fig:qubosimple}b). With few bits the QUBO is solved exactly by enumeration;
otherwise it is solved by simulated annealing.

The two uses of QUBO are stated precisely in Algorithms~\ref{alg:quboterms} and~\ref{alg:quboconst}. Both algorithms build a
matrix $Q$ and a vector $\boldsymbol h$ and then minimize the same type of energy, and therefore they share a solver. The solver
uses exact enumeration of all $2^B$ states when the number of bits $B$ is at most 20, and simulated annealing with restarts
otherwise.

\begin{algorithm}[H]
\caption{QUBO for term selection with fixed weights}\label{alg:quboterms}
\begin{algorithmic}[1]
\Require library $T_1..T_M$; data $(\boldsymbol y_l,\boldsymbol T_{l\cdot})$ and weights $\omega_l$ per laboratory; cost $\lambda'$ per term; groups $X$ with penalty $P$
\State $j_0\gets$ best one-term law; for each $j$: $w_j\gets$ coefficient of $T_j$ fitted alone on top of $T_{j_0}$ \Comment{weights fixed in advance}
\State clip drag weights: $w_j\gets\min(w_j,0)$ for drag terms
\State $Q_{ij}\gets w_iw_j\sum_l\omega_l\boldsymbol T_{li}\cdot\boldsymbol T_{lj}$,\quad $h_j\gets-2w_j\sum_l\omega_l\boldsymbol T_{lj}\cdot\boldsymbol y_l+\lambda'$ \Comment{eq.~\eqref{eq:qubo}}
\State for each group $X$: add $P(\sum_{j\in X}z_j-1)^2$ to $Q,\boldsymbol h$ \Comment{structural rules}
\State $\bz^\star\gets\textsc{MinimizeQUBO}(Q,\boldsymbol h)$
\State \Return $\bz^\star$ (the constants are then refitted by least squares or by algorithm~\ref{alg:quboconst})
\Statex
\Function{MinimizeQUBO}{$Q,\boldsymbol h$} \Comment{$B$ = number of bits}
  \If{$B\le20$} \Return $\arg\min$ of $E$ over all $2^B$ states \Comment{exact}
  \EndIf
  \For{$R$ restarts} \State random $\bz$; \For{temperature $\tau$ from $1$ down to $10^{-5}$ (geometric)}
     \State flip a random bit; accept if $\Delta E<0$ or with probability $e^{-\Delta E/\tau}$ \EndFor \EndFor
  \State \Return the lowest-energy state found
\EndFunction
\end{algorithmic}
\end{algorithm}

\begin{algorithm}[H]
\caption{QUBO for exact constants}\label{alg:quboconst}
\begin{algorithmic}[1]
\Require selected terms $T_j$, $j\in S$ (from QIEA); unit $u$ (e.g.\ $\tfrac14$ or $\pi/4$); bits per constant $b$
\State $\boldsymbol c^{\rm LS}\gets$ weighted least squares \eqref{eq:fit}; $m_j\gets\mathrm{round}(c^{\rm LS}_j/u)$
\State write $\boldsymbol c=u(\boldsymbol m-2^{b-1}\boldsymbol1+D\boldsymbol x)$, $D=\mathrm{blockdiag}(1,2,\dots,2^{b-1})$ \Comment{eq.~\eqref{eq:bits}: grid $[m_j-2^{b-1},\,m_j+2^{b-1}-1]\,u$}
\State with $\Phi_S$ the columns of the selected terms and $W=\mathrm{diag}(\omega_{\ell_i})$:
$\boldsymbol r_0\gets\boldsymbol y-u\Phi_S(\boldsymbol m-2^{b-1}\boldsymbol1)$, $G\gets u\Phi_SD$
\State $Q\gets G^{\mathsf T}WG$ (off-diagonal), $h_k\gets(G^{\mathsf T}WG)_{kk}-2(G^{\mathsf T}W\boldsymbol r_0)_k$ \Comment{$x_k^2=x_k$}
\State $\boldsymbol x^\star\gets\textsc{MinimizeQUBO}(Q,\boldsymbol h)$ \Comment{$B=|S|\,b$ bits}
\State \Return $\boldsymbol c=u(\boldsymbol m-2^{b-1}\boldsymbol1+D\boldsymbol x^\star)$
\end{algorithmic}
\end{algorithm}

\begin{figure}[!htbp]
\centering\includegraphics[width=0.85\textwidth]{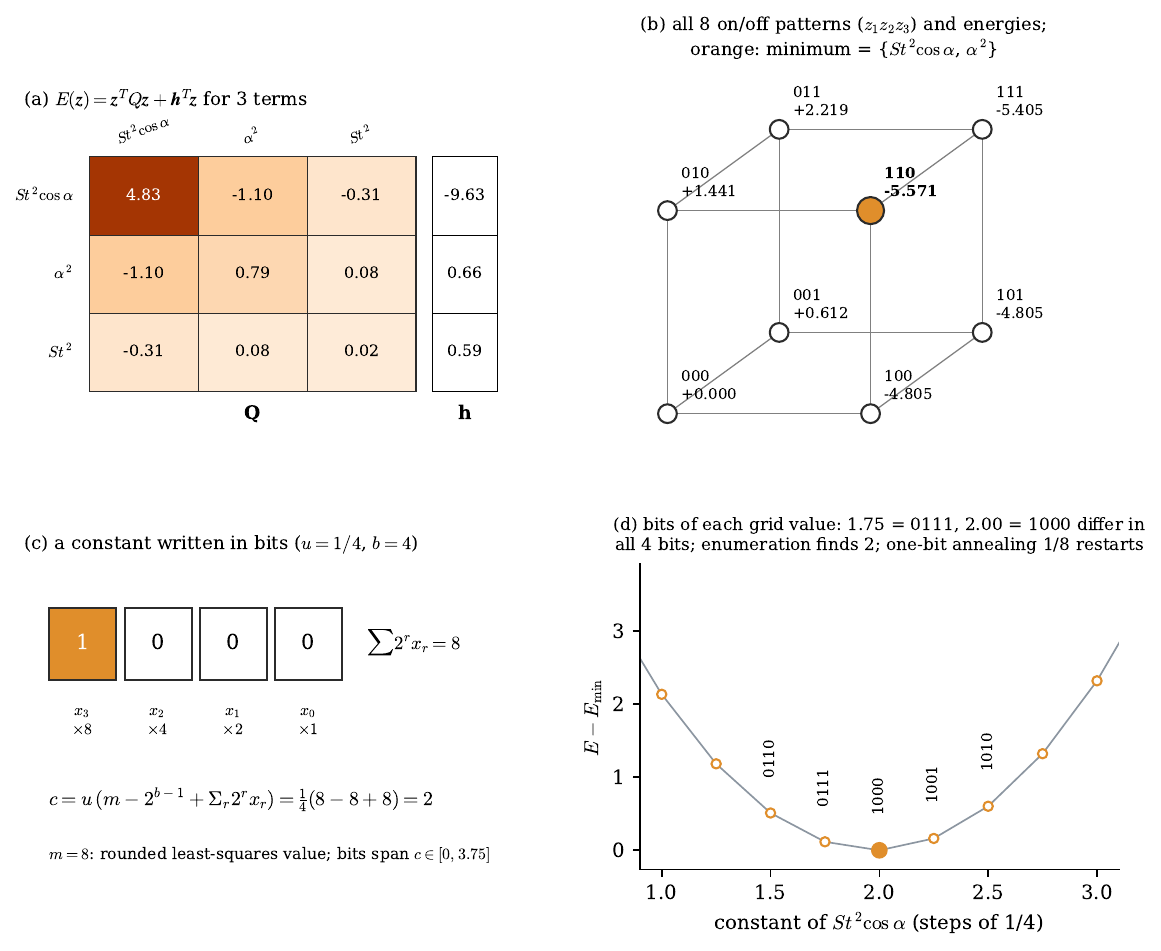}
\caption{QUBO on a toy problem. (a) $Q$ and $\boldsymbol h$ of algorithm~\ref{alg:quboterms} for three candidate terms.
(b) Energy of all eight on/off patterns; the minimum (orange) is the true pair. (c) A constant written with four bits,
$u=\tfrac14$. (d) Squared error along the first constant (second at its optimum), with the bit codes of the grid values near the
minimum: $1.75=0111$ and $2.00=1000$ differ in every bit, a barrier for single-bit-flip annealing that enumeration does not
have.}\label{fig:qubotoy}
\end{figure}

\paragraph{QUBO on a toy problem} Fig.~\ref{fig:qubotoy} works through both uses by hand for the same data. For three
candidate terms, the matrix $Q$ and the vector $\boldsymbol h$ of Algorithm~\ref{alg:quboterms} are small enough to be printed
(Fig.~\ref{fig:qubotoy}a), and the energies of all $2^3=8$ on/off patterns can be drawn on the corners of a cube
(Fig.~\ref{fig:qubotoy}b). The lowest corner, $110$, is the true pair $\{St^2\cos\alpha,\alpha^2\}$. For the constants, each of
the two constants is written with $b=4$ bits around its rounded least-squares value (Fig.~\ref{fig:qubotoy}c), which gives 8
bits and 256 states, and the enumeration returns exactly $(2,-\tfrac12)$. Fig.~\ref{fig:qubotoy}d shows why we use the
enumeration whenever it is affordable. On the quarter grid, the neighbors $1.75$ and $2.00$ have binary codes $0111$ and $1000$,
which differ in all four bits. Therefore, a single-bit-flip annealer that has settled on $1.75$ must pass through much worse
states to reach $2.00$. In our test, only \QuboToyHits{} of \QuboToyRestarts{} annealing restarts reached the exact minimum.
The remedies are many restarts, enumeration or, in principle, quantum annealing, which can cross such barriers by tunneling.
Since we use at most 20 bits, we simply enumerate.

\subsection{Step 5: validation}\label{sec:s5}
The validation procedure was fixed before the results of Section~\ref{sec:results} were computed, and it consists of four rules.
First, the selection uses only the eight training laboratories and the score given by Eq.~\eqref{eq:lolo}. Second, for the
thrust library, all \NSubsets{} laws with up to $K=6$ terms are also enumerated, and this exact optimum is used as the
reference against which QIEA and QUBO are measured. Third, among the laws whose LOLO scores differ by less than one standard
error of the laboratory-wise $R^2$, the simplest one is preferred~\cite{hastie2009}. Fourth, the three blind data sets are used
only once, to score the final laws.

\begin{table}[!htbp]
\centering\small
\caption{Settings. SA: simulated annealing.}\label{tab:settings}
\begin{tabular}{lp{0.68\textwidth}}
\toprule
Step & Setting\\\midrule
SR, gplearn & population 2000; 20--25 generations; parsimony $10^{-3}$--$2\times10^{-3}$; operations $+,-,\times,\div,\sqrt{\ },\sin/\log,\cos$; 6 seeds (example), 2 per held-out laboratory (thrust)\\
SR, PySR & 40--60 iterations; maximum size 20; binary $+,-,\times,\div$; unary $\sin,\cos,\sqrt{\ }$, square (example) or $\log,\exp$ (thrust)\\
Library & products of up to 3 ingredients (example); table~\ref{tab:library} (thrust)\\
QIEA & $P=30$; $G=150$ (thrust), 200 (example); $\Delta\theta=0.025\pi$; $\epsilon=0.02$; $K=6$ (thrust), 4 (example); 20 / 10 restarts; local search\\
QUBO, selection & weights from solo fits; $\lambda'=0.01L$; SA with 10 restarts of $4\times10^4$ steps, temperature $1\to10^{-5}$\\
QUBO, constants & $b=4$ bits, $u=\tfrac14$ (example); $b=3$, $u=\pi/4$ (rediscovery); enumeration\\
Score & $\lambda=0.01$ per term; laboratories weighted by $\omega_l$, eq.~\eqref{eq:fit}\\\bottomrule
\end{tabular}
\end{table}

\subsection{Role of the vortex-lattice code in the workflow}\label{sec:vlmrole}
\begin{figure}[!htbp]
\centering\includegraphics[width=0.85\textwidth]{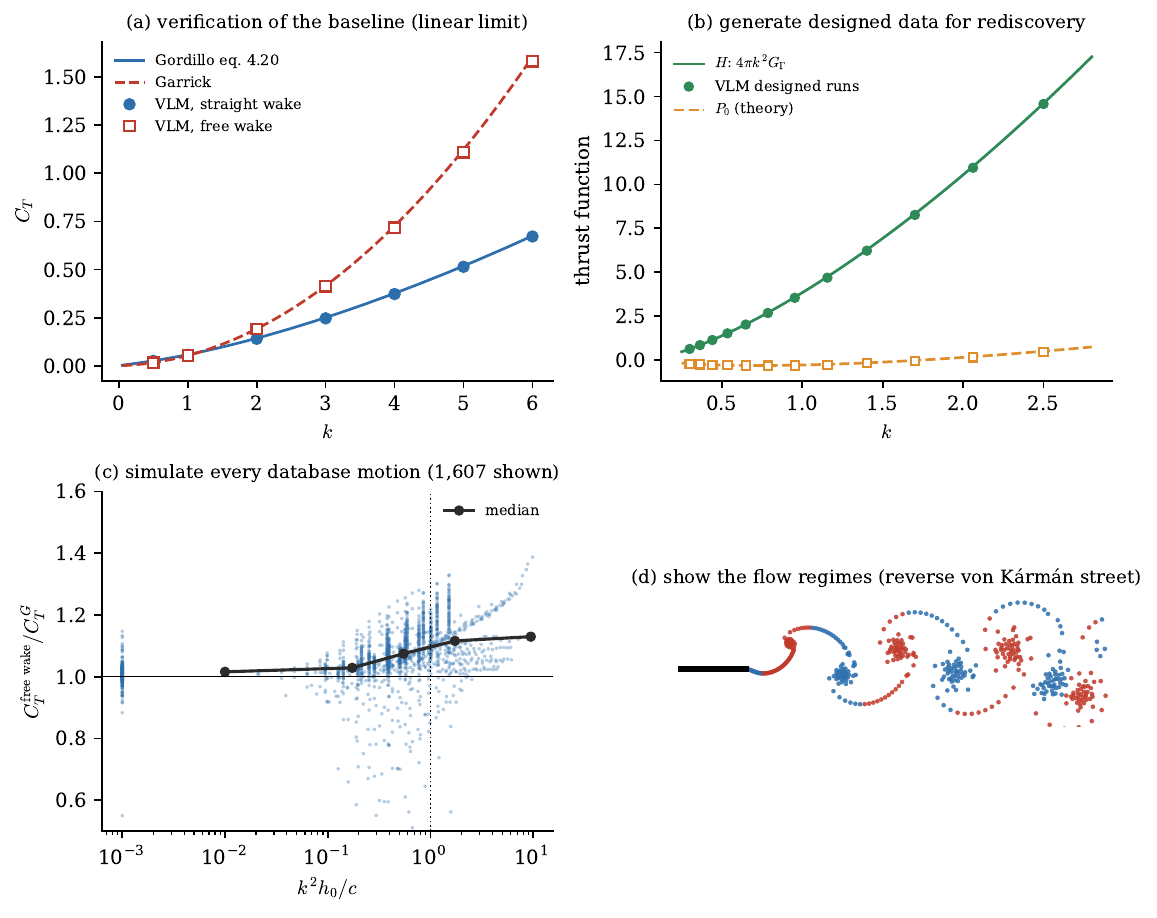}
\caption{The four roles of the vortex-lattice code. (a) Verification of the baseline in the linear limit, heave and pitch
$h_0/c=a_0=6\pi/180$, $\phi=90^\circ$. (b) Designed data: two of the ten thrust functions of $k$ computed by the code (symbols)
against theory (lines). (c) Free-wake thrust over Garrick's thrust for every database motion; pure pitching motions
($k^2h_0/c=0$) are drawn at $10^{-3}$. (d) Free wake of a heaving plate, $k=2$, $h_0/c=0.12$ (red: positive circulation,
blue: negative).}\label{fig:vlmrole}
\end{figure}

The data-driven steps can only select among the terms that are offered to them, and they can only be trusted on problems whose
answer is known. The vortex-lattice code of Section~\ref{sec:vlm} provides both, and it enters the workflow at four points, as
shown in Fig.~\ref{fig:vlmrole}.
\begin{itemize}
\item \textbf{Verification of the baseline.} The physics ingredient $\CTG$ is only as good as its derivation. The code computes
the same inviscid problem without the formula, and in the linear limit it reproduces Garrick's thrust with a free wake and
Gordillo's eq.~4.20 with a straight wake (Fig.~\ref{fig:vlmrole}a and Table~\ref{tab:verify}). This check found an error in our
first implementation of Garrick's suction term (Section~\ref{sec:l0}).
\item \textbf{Designed data for controlled rediscovery.} The code generates the thrust for motions chosen to isolate each
function of $k$ in the theory, namely pure heave, pure pitch about three axes, and combined motions at two phases. On these
data, the workflow must recover the known formula term by term (Fig.~\ref{fig:vlmrole}b and Section~\ref{sec:redisc}). This
separates the limits of the method from those of the literature data.
\item \textbf{An inviscid version of every measurement.} Every motion of the database was simulated with both wake models
(\VlmN{} motions with $|\CTG|>0.05$). The ratio of the free-wake thrust to Garrick's thrust measures the nonlinear inviscid
effects, which a law might otherwise attribute to viscosity (Fig.~\ref{fig:vlmrole}c and Table~\ref{tab:vlmbins}). This ratio
grows with $k^2h_0/c$, as predicted by Gordillo's criterion, and the simulated values are used as alternative baselines in
Section~\ref{sec:inviscid} to examine whether the Strouhal term of level~3 has an inviscid origin.
\item \textbf{Visualization of the flow.} The free-wake runs show the wake regimes of the data, from a thin wake to the reverse
von K\'arm\'an street (Fig.~\ref{fig:vlmrole}d and Fig.~\ref{fig:wakes}).
\end{itemize}

\begin{table}[!htbp]
\centering\small
\caption{Free-wake vortex-lattice thrust relative to Garrick's for the database motions, by Gordillo's parameter $k^2h_0/c$.}\label{tab:vlmbins}
\begin{tabular}{lccc}
\toprule
$k^2h_0/c$ & motions & median $C_T^{\rm free}/\CTG$ & departing by more than 10\,\%\\\midrule
$<0.3$ & \VlmBinAn & \VlmBinAmed & \VlmBinAfrac\,\%\\
$0.3$--$1$ & \VlmBinBn & \VlmBinBmed & \VlmBinBfrac\,\%\\
$1$--$3$ & \VlmBinCn & \VlmBinCmed & \VlmBinCfrac\,\%\\
$>3$ & \VlmBinDn & \VlmBinDmed & \VlmBinDfrac\,\%\\\bottomrule
\end{tabular}
\end{table}

\subsection{A worked example with a known law}\label{sec:toy}
To demonstrate the workflow on a case whose answer is known, we generated data from $C_T=2\,St^2\cos\alpha-\tfrac12\alpha^2$
in four training ``laboratories'' and one blind laboratory. Each laboratory covers a different range of Reynolds number and has
its own calibration bias ($\times0.88$ to $\times1.12$, which by coincidence increases with $Re$ across the training
laboratories) and 3\,\% noise, whereas $Re$ plays no role in the true law. This reproduces on a small scale the main difficulty of the
multi-laboratory data. In step~1, \ToyRuns{} gplearn runs gave \ToyRuns{} different approximate formulas (Fig.~\ref{fig:whysr}).
In step~2, their \ToyIngr{} ingredients ($St$, $\alpha$, $Re$, $\sqrt{St}$, $\cos\alpha$ and fractional powers of $St$) gave a
library of \ToyLib{} products, i.e., \ToyLaws{} laws. In step~3, QIEA found the true pair $St^2\cos\alpha$ and $\alpha^2$ in
\ToyHits{} of 10 runs after evaluating \ToyEvals{} laws in total, and rejected $Re$, which does not transfer between the
laboratories. In step~4, the QUBO turned the least-squares constants \ToyLSa{} and \ToyLSb{} into exactly $2$ and $-\tfrac12$.
In step~5, the law scores $R^2=\ToyBlind$ on the blind laboratory, against at most \ToySRBest{} for any single SR formula. We
note that the ingredients must be pooled over enough SR runs. With only two runs, $\cos\alpha$ never appeared and the workflow
returned a close but wrong law ($2St^2-\sqrt{St}\,\alpha^2$, blind $R^2=0.987$).

\section{Results}\label{sec:results}
In this section, we present the results following the hierarchy of the laws. We first report how well each level transfers
between the laboratories when its terms are fixed (Section~\ref{sec:reshier}). Next, we let the workflow select the terms from
scratch on the corrected baseline and compare QIEA and QUBO with the exhaustive optimum (Section~\ref{sec:ridge}). We then
examine what the selected law leaves unexplained (Section~\ref{sec:eff}), and use the vortex-lattice simulations to test whether
any part of it is inviscid (Section~\ref{sec:inviscid}). Finally, we show that the same workflow recovers the formulas of Garrick
and Gordillo exactly from designed data (Section~\ref{sec:redisc}).

\subsection{Performance of the hierarchy}\label{sec:reshier}
\begin{figure}[!htbp]
\centering\includegraphics[width=0.85\textwidth]{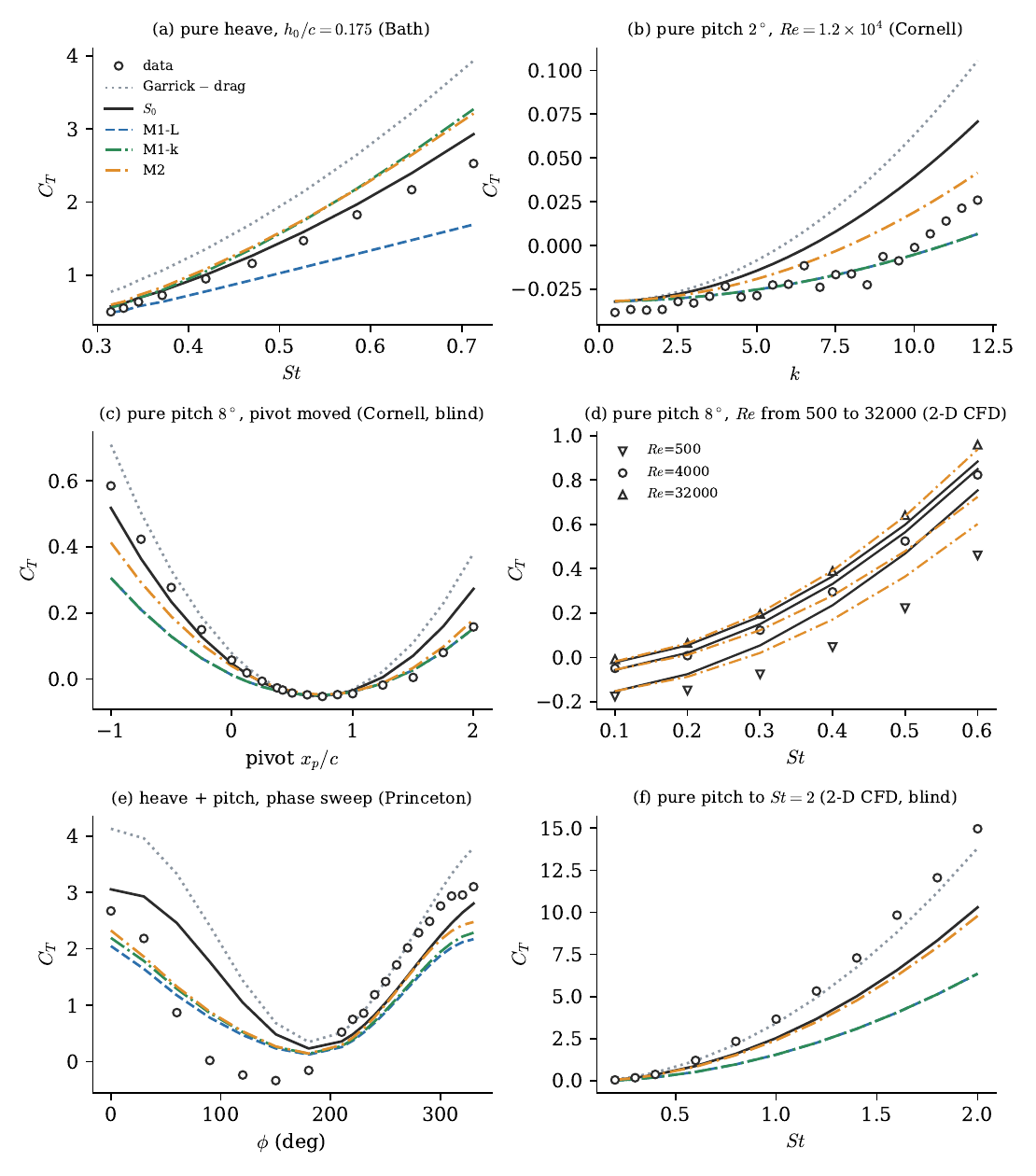}
\caption{The hierarchy against data in six flow conditions: (a) pure heave \citep{heathcote2007}; (b) small-amplitude pure pitch
\citep{mackowski2015}; (c) pure pitch with the pitch axis moved (\citealp{mackowski2014}, blind; Fig.~\ref{fig:params}b); (d)
pure pitch at three Reynolds numbers (\citealp{senturk2019}; solid: $S_0$, dash-dot: M2); (e) heave and pitch, phase sweep
\citep{vanburen2019}; (f) pure pitch to $St=2$ (\citealp{sanmiguel2022}, blind). Dotted: Garrick minus drag.}\label{fig:conditions}
\end{figure}

Table~\ref{tab:laws} gives the score of each level, where the constants are refitted for every held-out laboratory, and
Fig.~\ref{fig:conditions} compares the levels with the data in six flow conditions. Climbing the hierarchy raises the LOLO
score from \LoloMOneL{} (M1-L) to \LoloMOneK{} (M1-k) and \LoloMTwo{} (M2). The one-constant law $S_0$ scores \SZeroLolo{}
and, unlike the higher levels, holds on all the three blind sets. We note that this robustness is a property of the pooled
literature data, in which the differences between the laboratories mask the dynamic-stall and Strouhal effects. On the
controlled simulations of Section~\ref{sec:nektar}, where these effects are separated, each term added along the hierarchy improves the prediction. In
particular, the Strouhal term of M2 follows the steep rise
of thrust with $St$ in pure heave (Fig.~\ref{fig:conditions}a) and in the 2-D computation at high $St$
(Fig.~\ref{fig:conditions}f), where M1-L falls short. On the other hand, M1-L is closest to the data at the smallest amplitudes
(Fig.~\ref{fig:conditions}b). We also note that no level reproduces the deep thrust minimum near $\phi=90^\circ$ in the phase
sweep (Fig.~\ref{fig:conditions}e).

\begin{table}[!htbp]
\centering\small
\caption{Leave-one-laboratory-out $R^2$ on the eight training laboratories and $R^2$ on the blind sets (used once).}\label{tab:laws}
\begin{tabular}{lccccc}
\toprule
Law & constants & LOLO $R^2$ & Cornell MW & Cornell pivot & Malaga CFD \\
\midrule
S0 & 1 & 0.860 & 0.81 & 0.94 & 0.79 \\
M1-L & 0 & 0.746 & 0.86 & 0.72 & 0.30 \\
M1-k & 1 & 0.803 & 0.85 & 0.72 & 0.30 \\
M2 & 2 & 0.880 & 0.76 & 0.89 & 0.74 \\
best searched (sign constraints) & 4 & 0.889 & 0.18 & 0.92 & 0.76 \\
best searched (+ inviscid limit) & 4 & 0.875 & 0.19 & 0.91 & 0.71 \\
\bottomrule
\end{tabular}
\end{table}

\subsection{Term selection from scratch}\label{sec:ridge}
\begin{figure}[!htbp]
\centering\includegraphics[width=\textwidth]{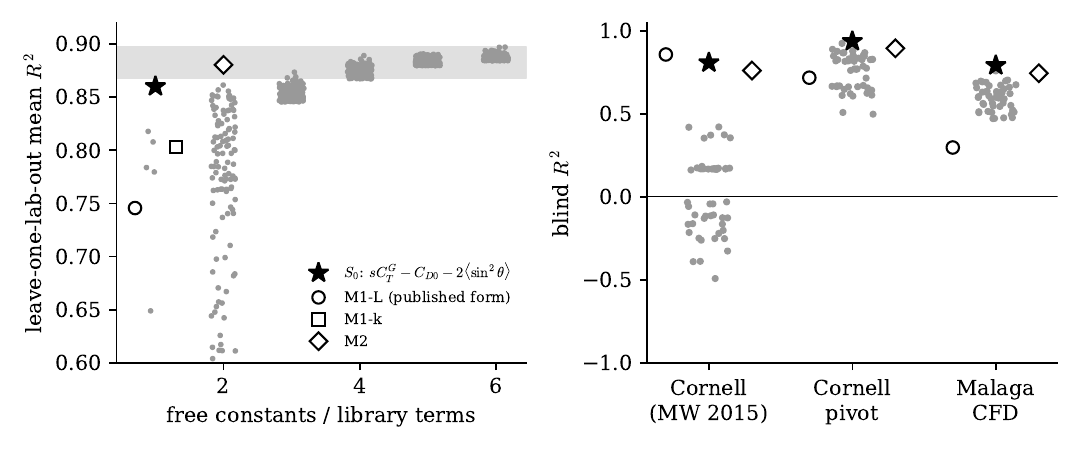}
\caption{(a) LOLO score of the laws with up to six library terms (gray; 200 best per size shown); band: one standard error below the
best. Symbols: $S_0$ and the levels M1-L, M1-k, M2. (b) Blind $R^2$ of the 50 best laws (gray) and of $S_0$ ($\star$), M1-L
($\circ$) and M2 ($\diamond$).}\label{fig:discovery}
\end{figure}

Fig.~\ref{fig:discovery} shows the results of the workflow run from scratch on the corrected baseline with the library of
Table~\ref{tab:library}. The best LOLO score rises from \FrontOne{} for one term to \FrontSix{} for six terms. However,
\NWithinSE{} four-term laws lie within one standard error (\OneSE) of the best law, which shows that many laws have nearly the
same score. The best-scoring laws use Reynolds-number and thickness terms, which vary mostly between the laboratories and can
therefore absorb the laboratory offsets. On the blind data of Mackowski and Williamson~\cite{mackowski2015}, the median $R^2$ of
the 50 best laws is \BlindMedA, against \SZeroBlindA{} for $S_0$. By the one-standard-error rule, the selection returns the
simplest of these laws.

\begin{figure}[!htbp]
\centering\includegraphics[width=\textwidth]{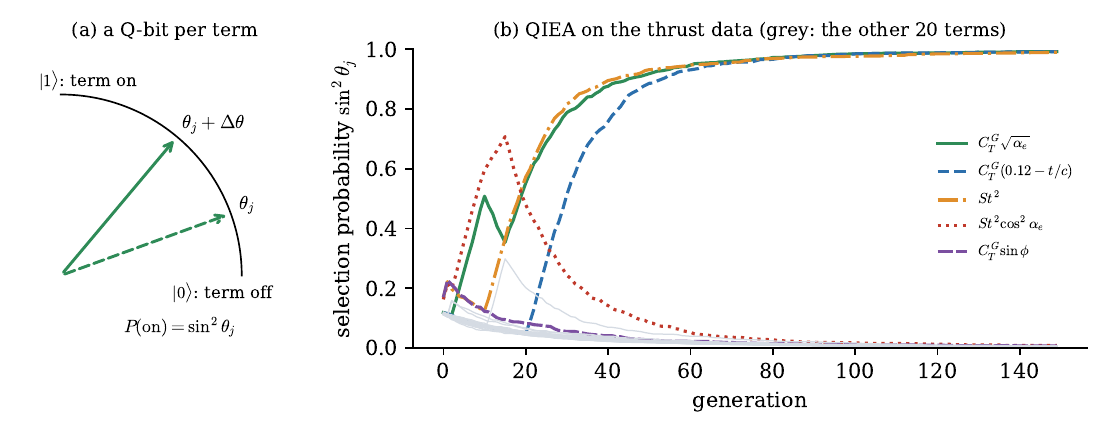}
\caption{QIEA on the thrust data: (a) a Q-bit and the rotation gate; (b) selection probabilities of the 25 library terms during a
run.}\label{fig:qiea}
\end{figure}

\begin{figure}[!htbp]
\centering\includegraphics[width=\textwidth]{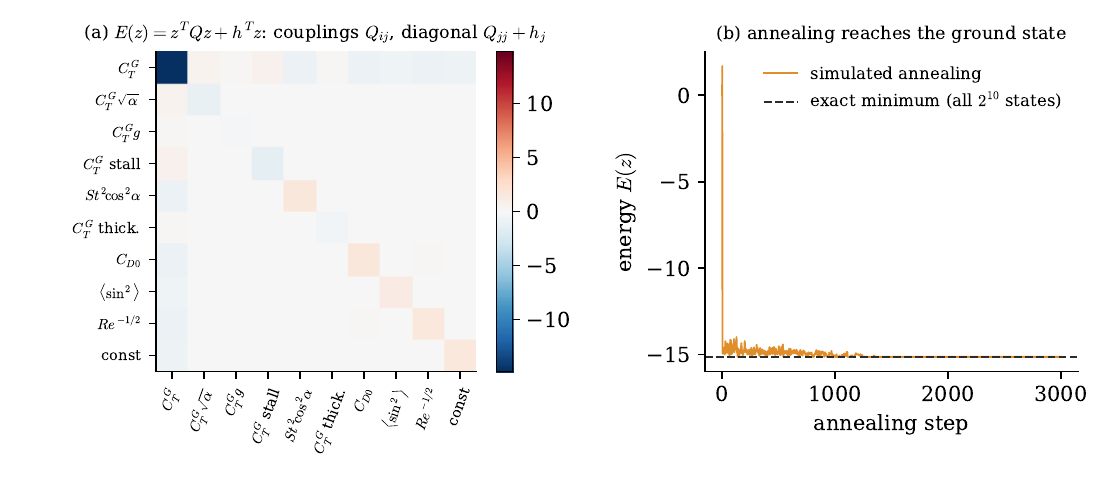}
\caption{QUBO on the thrust data: (a) the matrix of eq.~\eqref{eq:qubo} for ten library terms (large off-diagonal entries: terms
competing for the same part of the data); (b) simulated annealing reaching the exact ground state of all $2^{10}$
states.}\label{fig:qubo}
\end{figure}

QIEA reaches a law within one standard error of the exhaustive optimum in \QieaWithinU{} of 20 runs (median rank \QieaRankU{} of
\NFeasU{} feasible laws), after evaluating a median of \QieaEvalsU{} laws, which is \QieaPctU\,\% of the enumerated laws. Under
the physics constraints, these numbers are \QieaWithinP/20, rank \QieaRankP{} of \NFeasP{}, and \QieaPctP\,\%, respectively
(Fig.~\ref{fig:qiea}). QIEA rarely returns the exact optimum (\QieaHitsU/20 and \QieaHitsP/20 runs), which is not important since many
laws have nearly the same score. The QUBO with fixed weights is less accurate on these data (Fig.~\ref{fig:qubo}), since the weights
fitted one term at a time cannot account for the interaction between the Reynolds-number and drag terms. Therefore, the role of QUBO in
this work is to fix the exact constants, as shown in Section~\ref{sec:redisc}.

\subsection{The thrust-efficiency factor}\label{sec:eff}
\begin{figure}[!htbp]
\centering
\begin{minipage}{0.48\textwidth}\includegraphics[width=\textwidth]{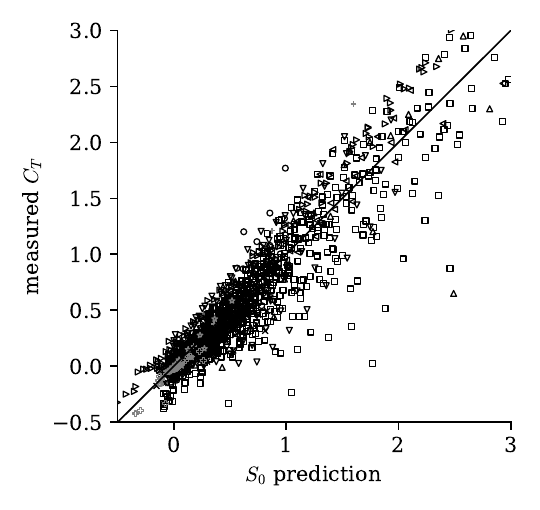}\end{minipage}\hfill
\begin{minipage}{0.48\textwidth}\includegraphics[width=\textwidth]{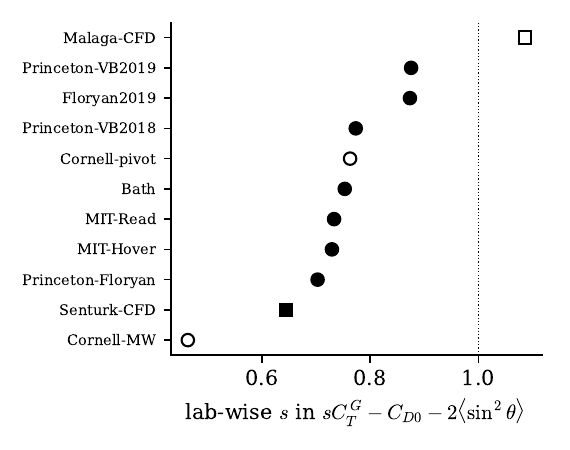}\end{minipage}
\caption{Left: measured thrust against $S_0$ (black: training; gray: blind). Right: $s$ fitted laboratory by laboratory (circles:
experiments; squares: 2-D computations; open: blind).}\label{fig:parity}
\end{figure}

Free-form SR (gplearn and PySR) on the residual of $S_0$, scored leave-one-laboratory-out, returns constants or isolated phase
terms, and lowers the LOLO score from \SZeroLolo{} to \SRLolo. When $s$ is fitted laboratory by laboratory, it ranges from
\SMin{} to \SMax, and with its own $s$ each laboratory is described with $R^2$ between \RLabMin{} and \RLabMax{}
(Fig.~\ref{fig:parity}). We note that the spread does not separate the 2-D computations from the finite-span experiments.
Therefore, we attribute it to the differences of facility, span, measurement and reference drag, which are not recorded
uniformly in the published data.

\subsection{Inviscid nonlinear effects}\label{sec:inviscid}
At large amplitude, the wake rolls up and deflects (Fig.~\ref{fig:wakes}), which is ignored by the linear theory. Therefore, a
natural question is whether the Strouhal term of level~3 represents this inviscid nonlinearity. To answer this question, we ran
the vortex-lattice code with a free wake for every one of the 1700 distinct motions of the database (thin plate, exact
kinematics, $N$ and $2N$ panels with Richardson extrapolation). At the median, the nonlinear wake changes the thrust only by
+1.3\,\% relative to Garrick's thrust. Moreover, its extra thrust is \emph{anti}-correlated with $St^2\cos^2\alpha_e$, with a
correlation of -0.29, and a fit through the origin gives a coefficient of -1.57, against $+$0.88 for the Strouhal term fitted to
the measurements. Therefore, the Strouhal term does not represent the inviscid wake physics; it represents the viscous effects.
We also note that replacing Garrick's thrust by the simulated thrust, or by Gordillo's straight-wake formula, makes every law
worse (Table~\ref{tab:backbones}). For the one-constant law, the leave-one-laboratory-out $R^2$ is 0.860 with Garrick's thrust,
0.637 with Gordillo's eq.~4.20, and 0.567 and 0.500 with the free- and straight-wake simulations, respectively. These results
show that the attached inviscid flow at large amplitude is a poorer description of real foils than the linear theory with a
thrust-efficiency factor.

\begin{table}
\centering\small
\caption{Leave-one-laboratory-out $R^2$ with different inviscid baselines, and the fitted constants $s$ (of $S_0$) and
$\delta$ (Strouhal coefficient of M2).}\label{tab:backbones}
\begin{tabular}{lccccc}
\toprule
Baseline & $S_0$ & M1-k & M2 & $s$ & $\delta$\\\midrule
Garrick (linear) & 0.860 & 0.803 & 0.880 & 0.75 & 0.88\\
Gordillo eq. 4.20 (linear, straight wake) & 0.637 & 0.652 & 0.870 & 0.87 & 1.41\\
Free wake (nonlinear, simulated) & 0.567 & 0.557 & 0.653 & 0.68 & 1.08\\
Straight wake (simulated) & 0.500 & 0.483 & 0.781 & 0.88 & 1.72\\
\bottomrule
\end{tabular}
\end{table}

\subsection{Rediscovery of the formulas of Garrick \cite{garrick1936} and Gordillo \cite{gordillo2025}}\label{sec:redisc}
\begin{figure}[!htbp]
\centering
\definecolor{rdA}{HTML}{2E7D4F}\definecolor{rdB}{HTML}{8FC9A3}\definecolor{rdC}{HTML}{C0392B}\definecolor{rdD}{HTML}{1F6FB4}
\begin{tikzpicture}
\pgfplotsset{rd/.style={ybar, bar width=12pt, ymin=0, axis lines*=left, enlarge x limits=0.18,
  ymajorgrids, grid style={densely dashed,gray!35}, tick label style={font=\footnotesize}, label style={font=\small},
  xticklabel style={align=center,font=\footnotesize}, nodes near coords, every node near coord/.append style={font=\footnotesize},
  height=5.2cm}}
\begin{axis}[rd, width=8.6cm, ymax=11.5, ytick={0,2,...,10}, ylabel={functions recovered exactly},
  symbolic x coords={a,b,c,d}, xtick={a,b,c,d}, xticklabels={Garrick\\exact data,Gordillo\\exact data,Garrick\\1\,\% noise,vortex lattice\\straight wake},
  nodes near coords={\pgfmathprintnumber{\pgfplotspointmeta}/10}, title={\small (a) terms and constants recovered}]
  \addplot[draw=rdA, fill=rdA!80, bar shift=0pt] coordinates {(a,10) (b,10)};
  \addplot[draw=rdA, fill=rdB, bar shift=0pt] coordinates {(c,\RedNoise) (d,\RedSim)};
\end{axis}
\begin{axis}[rd, xshift=9.9cm, width=5.6cm, ymax=21, ylabel={terms needed},
  symbolic x coords={T,G}, xtick={T,G}, xticklabels={Theodorsen's\\functions,Gordillo's\\straight-wake\\functions},
  title={\small (b) straight-wake simulation data}]
  \addplot[draw=rdC, fill=rdC!25, bar shift=0pt] coordinates {(T,\FamGar)};
  \addplot[draw=rdD, fill=rdD!55, bar shift=0pt] coordinates {(G,\FamGor)};
\end{axis}
\end{tikzpicture}
\caption{Controlled rediscovery. (a) Number of the ten thrust functions recovered exactly (terms and constants). (b) Terms
needed to describe straight-wake simulation data with Theodorsen's or Gordillo's wake functions.}\label{fig:redisc}
\end{figure}
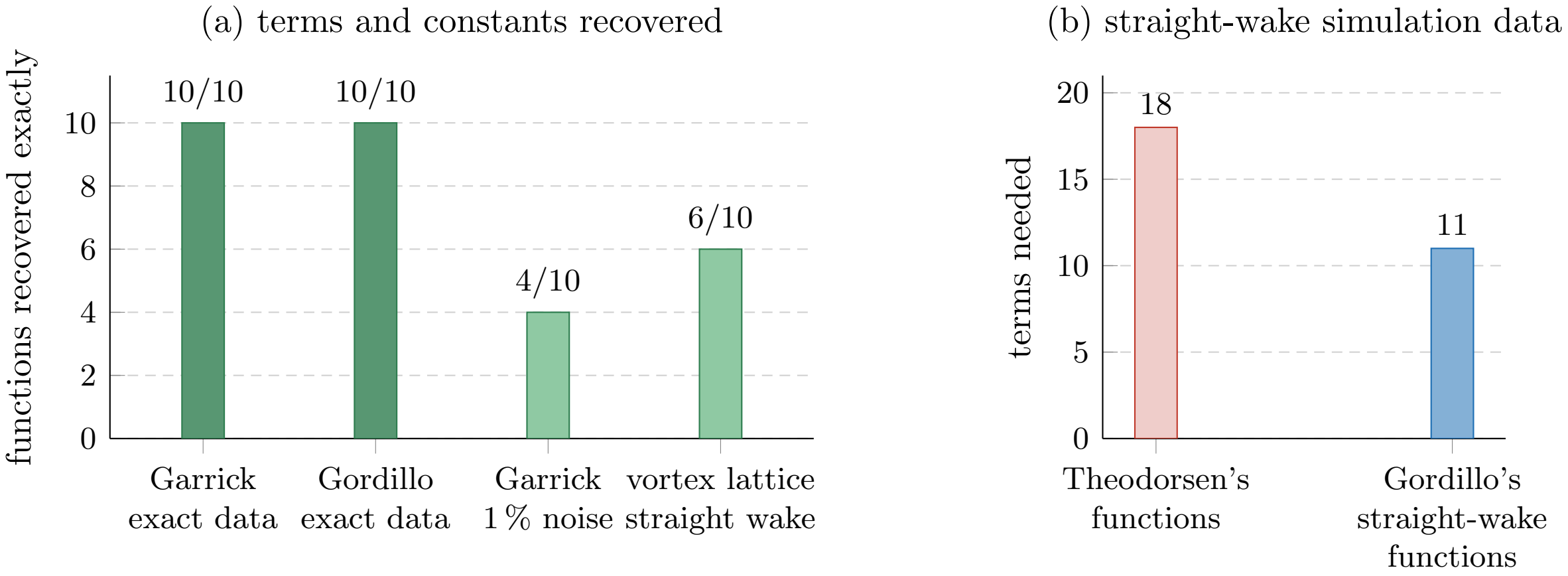

To separate the limits of the method from those of the data, we applied the workflow to data generated from the theories and
from the vortex-lattice code. The data are obtained from designed experiments, namely pure heave, pure pitch about three axes,
and heave and pitch at $\phi=0$ and $90^\circ$, which split the thrust into ten functions of $k$. Here, the ingredients are the
wake functions of Theodorsen and Gordillo, and the library is $\{1,k,k^2\}\times\{1,F,G,|C|^2,G_\Gamma,F_\Gamma\}$ (18 terms
per function). QIEA selected the terms of each function, and a QUBO with $u=\pi/4$ fixed the constants. From the exact values,
both Garrick's formula (20 terms) and Gordillo's formula (11 terms) are recovered exactly, i.e., every term and every constant
(Fig.~\ref{fig:redisc}). With 1\,\% noise, \RedNoise/10 functions are recovered, and from the straight-wake simulation data,
\RedSim/10 functions are recovered. Moreover, a family test on the simulation data prefers Gordillo's functions (\FamGor{}
terms against \FamGar). These results show that the workflow works when the data separate the variables, which is not the case
for the literature data assembled from different laboratories.

\section{Validation with Navier--Stokes simulations}\label{sec:nektar}
The laws of Section~\ref{sec:results} are selected and tested on data from published experiments and computations, in which
the Strouhal number, the reduced frequency, the Reynolds number and the facility change together from one laboratory to the
next. To test the selected law on data generated under controlled conditions, where one parameter is changed at a time, we
perform two-dimensional direct numerical simulations of a heaving and pitching foil with the spectral/hp element code
Nektar++~\cite{cantwell2015,moxey2020}. In this section, we first describe the computational setup
(Section~\ref{sec:nek_setup}) and the simulated cases (Section~\ref{sec:nek_cases}). Next, we explain how the thrust term of the
law is separated from its drag term (Section~\ref{sec:nek_dct}), and finally we present the comparison with the law
(Section~\ref{sec:nek_results}).

\subsection{Computational setup}\label{sec:nek_setup}
\begin{figure}[!htbp]
\centering
\definecolor{nkIn}{HTML}{1F6FB4}\definecolor{nkOut}{HTML}{C0392B}\definecolor{nkFoil}{HTML}{DCE9F5}
\definecolor{nkWake}{HTML}{EEF2F6}\definecolor{nkAcc}{HTML}{6A3D9A}\definecolor{nkGrey}{HTML}{7F8C8D}
\newcommand{\nacaPath}{plot[domain=1:0,samples=45,smooth,variable=\t]({\t*\t},{0.6*(0.2969*\t-0.1260*\t*\t-0.3516*\t^4+0.2843*\t^6-0.1036*\t^8)})
  -- plot[domain=0:1,samples=45,smooth,variable=\t]({\t*\t},{-0.6*(0.2969*\t-0.1260*\t*\t-0.3516*\t^4+0.2843*\t^6-0.1036*\t^8)}) -- cycle}
\begin{tikzpicture}[>={Latex[length=2.2mm]},font=\small,
  lab/.style={font=\footnotesize,align=center},
  bc/.style={font=\footnotesize,align=left,inner sep=1pt}]
\begin{scope}[shift={(0,0)}]
  \def\R{2.55}
  \node[font=\normalsize\bfseries,anchor=west] at (-\R-1.5,\R+1.05) {(a)};
  \fill[nkWake] (-0.35,-0.42) rectangle (\R*0.93,0.42);
  \draw[nkGrey,densely dotted] (-0.35,-0.42) rectangle (\R*0.93,0.42);
  \draw[line width=2.2pt,nkIn]  (0,\R) arc[start angle=90,end angle=270,radius=\R];
  \draw[line width=2.2pt,nkOut] (0,-\R) arc[start angle=-90,end angle=90,radius=\R];
  \begin{scope}[shift={(-0.45,0)},scale=0.9]
    \fill[nkFoil] \nacaPath; \draw[thick] \nacaPath;
    \draw[nkGrey,very thin] plot[domain=0:360,samples=40,smooth,variable=\a]({0.5+0.58*cos(\a)},{0.14*sin(\a)});
  \end{scope}
  \foreach \y in {-1.2,-0.4,0.4,1.2} \draw[->,thick,nkIn] (-\R-0.85,\y) -- (-\R-0.15,\y);
  \node[lab,nkIn,anchor=east] at (-\R-0.9,0) {$U$};
  \draw[<->,nkGrey] (0,0) -- ++(-135:\R) node[midway,above left,inner sep=1pt,font=\footnotesize] {$R=25c$};
  \node[bc,nkIn,anchor=south east] at (-0.55*\R,0.86*\R) {inflow:\\ $\boldsymbol u\to U\boldsymbol e_x$ seen\\ from the moving frame};
  \node[bc,nkOut,anchor=south west] at (0.5*\R,0.88*\R) {outflow:\\ $\partial_n\boldsymbol u=0,\ p=0$};
  \node[lab,nkGrey] at (1.25,0.62) {wake refinement};
  \draw[nkGrey,->] (0.25,-1.05) node[below,lab] {foil: no slip,\\ quadrilaterals in the\\ boundary layer} -- (0.0,-0.13);
  \node[lab,nkGrey] at (1.2,1.55) {triangles};
  \node[lab,nkGrey,anchor=north] at (0,-\R-0.12) {(not to scale)};
\end{scope}
\begin{scope}[shift={(6.55,-0.55)}]
  \def\S{2.8}     
  \def\xp{0.25}   
  \def\hh{0.30}   
  \def\th{13}     
  \node[font=\normalsize\bfseries,anchor=west] at (-2.1,3.6+0.55) {(b)};
  \begin{scope}[scale=\S]
    \draw[nkGrey,dashed] \nacaPath;
    \draw[nkGrey,dotted] (-0.2,0) -- (1.25,0);
    \node[lab,nkGrey,anchor=west] at (1.02,0.07) {mean position};
    \begin{scope}[shift={(0,-\hh)}]
      \begin{scope}[rotate around={-\th:(\xp,0)}]
        \fill[nkFoil] \nacaPath; \draw[thick] \nacaPath;
        \draw[densely dashed] (-0.12,0) -- (1.12,0);                      
        \draw[->,thick] (1.0,0) -- (1.22,0) node[right,inner sep=1pt] {$x'$};
        \draw[->,thick] (\xp,0) -- (\xp,0.36) node[above,inner sep=1pt] {$y'$};
      \end{scope}
      \draw[nkGrey,dotted] (\xp,0) -- (\xp+1.05,0);
      \draw[->,nkAcc,thick] (\xp+0.98,0) arc[start angle=0,end angle=-\th,radius=0.98] node[pos=0.6,right,inner sep=2pt,font=\small] {$\theta(t)$};
      \fill[nkAcc] (\xp,0) circle (0.022);
      \node[lab,nkAcc,anchor=north east,font=\small] at (\xp-0.02,-0.03) {pivot $x_p$};
      \draw[->,nkAcc,thick] ($(\xp,0)+(150:0.17)$) arc[start angle=150,end angle=30,radius=0.17];
      \node[nkAcc,font=\small] at (\xp-0.2,0.17) {$\Omega$};
    \end{scope}
    \draw[<->,nkAcc,thick] (\xp-0.33,0) -- (\xp-0.33,-\hh) node[midway,left,lab,xshift=-1pt,font=\small] {$h(t)$\\[-1pt]\footnotesize down $+$};
    \foreach \y in {0.30,0.05,-0.20,-0.45} \draw[->,nkIn,thick] (-0.78,\y) -- (-0.52,\y);
    \node[lab,nkIn,anchor=east] at (-0.78,-0.075) {$U$};
    \draw[|<->|,nkGrey] (0,0.27) -- (1,0.27) node[midway,above,lab] {$c$};
  \end{scope}
  \node[bc,anchor=north west] at (-2.1,-1.75) {$h=r(t)\,h_0\cos\omega t,\quad \theta=r(t)\,\theta_0\cos(\omega t+\phi)$\\[1pt]
    frame velocity $V_F=-\dot h$,\quad rotation rate $\Omega=-\dot\theta$};
\end{scope}
\begin{scope}[shift={(-3.2,-6.45)}]
  \node[font=\normalsize\bfseries,anchor=west] at (-1.45,2.75) {(c)};
  \begin{axis}[width=12.9cm,height=4.0cm,scale only axis=false,xmin=0,xmax=10,ymin=-1.15,ymax=1.15,
      xtick={0,1,...,10},ytick={-1,-0.5,0,0.5,1},minor y tick num=0,
      xlabel={$t/T$},ylabel={$h/h_0$},label style={font=\small},tick label style={font=\footnotesize},
      xlabel style={yshift=3pt},ylabel style={yshift=-4pt},axis lines=left,clip=false,
      every axis plot/.append style={line join=round}]
    \fill[nkWake] (axis cs:6,-1.15) rectangle (axis cs:10,1.15);
    \draw[nkGrey!70,very thin] (axis cs:0,0) -- (axis cs:10,0);
    \addplot[nkGrey,dashed,thick,domain=0:10,samples=120] {1-exp(-(x/0.5)^2)};
    \addplot[nkGrey,dashed,thick,domain=0:10,samples=120] {-(1-exp(-(x/0.5)^2))};
    \addplot[nkIn,thick,domain=0:10,samples=600] {(1-exp(-(x/0.5)^2))*cos(deg(2*pi*x))};
    \node[lab,anchor=south,fill=nkWake,inner sep=1.5pt] at (axis cs:8,1.17) {$\overline{C_T}$: mean over the last four periods};
    \draw[decorate,decoration={brace,mirror,amplitude=4pt}] (axis cs:6,-1.95) -- (axis cs:10,-1.95)
       node[midway,below=4pt,font=\footnotesize] {spread of the four period means $\to$ uncertainty};
  \end{axis}
\end{scope}
\end{tikzpicture}
\caption{Setup of the Navier--Stokes simulations. (a) Computational domain of radius $R=25c$ (not to scale): the free stream is
imposed on the upstream half of the boundary (blue) and a zero-gradient outflow on the downstream half (red); the mesh has
quadrilaterals in the boundary layer of the foil, a refined region in the wake and triangles elsewhere. (b) Kinematics in the
frame attached to the foil: heave $h(t)$, positive downward, and pitch $\theta(t)$, positive nose-up, about the pivot $x_p$; the
frame moves with the velocity $V_F=-\dot h$ and rotates with the rate $\Omega=-\dot\theta$ (axes $x'$, $y'$); dashed: mean
position. (c) The heave $h(t)/h_0$ of Eq.~\eqref{eq:nek_motion} over a run of ten periods, started with the ramp $r(t)$ (dashed: $\pm r$, with $\tau=T/2$;
$\theta/\theta_0$ follows the same curve shifted by $\phi$); the mean thrust is taken over the last four periods (shaded), and
the spread of the four period means gives its uncertainty.}\label{fig:nek_setup}
\end{figure}
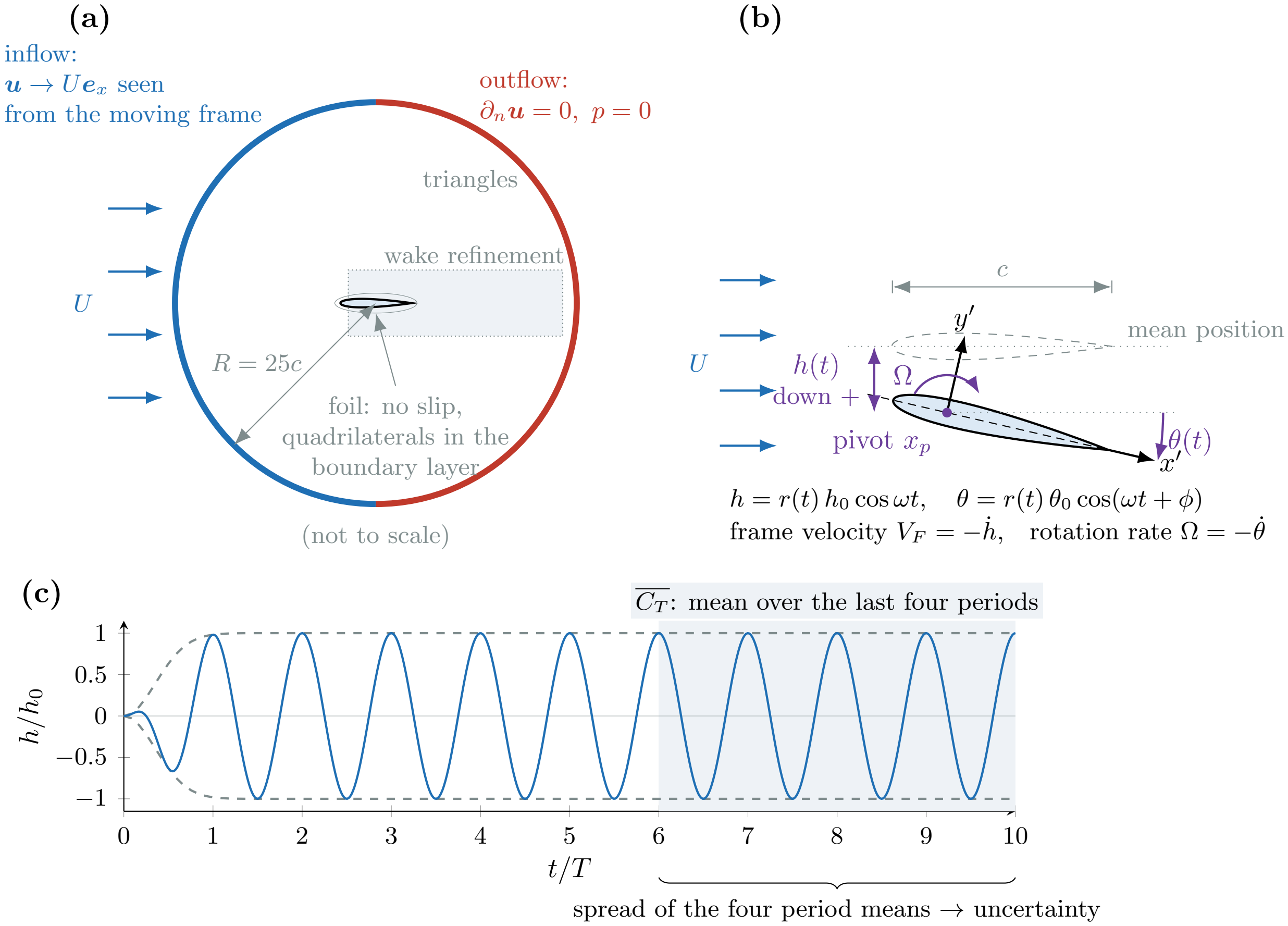

The setup is shown in Fig.~\ref{fig:nek_setup}. We consider a NACA~0012 foil with a closed trailing edge, which is placed in a
uniform stream of speed $U$. The lengths are scaled with the chord $c$, the velocities with $U$ and the time with $c/U$, so that
the Reynolds number is $Re=Uc/\nu$. Instead of moving the mesh with the foil, we solve the incompressible Navier--Stokes
equations in a frame of reference attached to the foil, which heaves and pitches with it~\cite{nektarguide}. In this frame, the
equations are given by
\begin{equation}
\frac{\partial\boldsymbol u}{\partial t}+(\boldsymbol u\cdot\nabla)\boldsymbol u=-\nabla p+\frac{1}{Re}\nabla^2\boldsymbol u
+\boldsymbol f_F,\qquad \nabla\cdot\boldsymbol u=0,
\label{eq:ns_frame}
\end{equation}
where $\boldsymbol u$ and $p$ are the velocity and pressure, and $\boldsymbol f_F$ represents the fictitious forces due to the
translation and the rotation of the frame. The main advantage of this approach is that one mesh serves every motion, and
therefore all the cases of this section are computed on the same mesh. The motion of the frame follows the kinematics of
Section~\ref{sec:kin},
\begin{equation}
h(t)=r(t)\,h_0\cos\omega t,\qquad \theta(t)=r(t)\,\theta_0\cos(\omega t+\phi),\qquad r(t)=1-e^{-(t/\tau)^2},
\label{eq:nek_motion}
\end{equation}
where $\omega=2k$ in the units above, and the ramp $r(t)$ with $\tau=T/2$ and $T=\pi/k$ starts the foil smoothly from rest
(Fig.~\ref{fig:nek_setup}c). The frame moves with the vertical velocity $V_F=-\dot h$ and rotates about the pivot $x_p$ with the
rate $\Omega=-\dot\theta$ (Fig.~\ref{fig:nek_setup}b), both of which are computed exactly from Eq.~\eqref{eq:nek_motion}.

The computational domain is a circle of radius $25c$ centered at the mid-chord (Fig.~\ref{fig:nek_setup}a). On the upstream
half of the circle, the velocity of the free stream $U\boldsymbol e_x$ is imposed as seen from the moving frame. On the downstream
half, a zero normal gradient of the velocity and zero pressure are imposed. On the surface of the foil, the no-slip condition is
imposed in the moving frame. The mesh is generated with Gmsh~\cite{geuzaine2009} and consists of 8408 elements, namely 820
quadrilaterals in the boundary layer of the foil (first layer $0.004c$, growth ratio 1.4) and 7588 triangles elsewhere, with a refined
region that extends $8c$ into the wake. In each element, the solution is expanded in polynomials of order $P=6$. The equations
are integrated in time with the second-order velocity-correction scheme~\cite{karniadakis1991}, in which the advection term is
treated explicitly and the viscous term implicitly. Spectral vanishing viscosity~\cite{kirby2006} is used to stabilize the
solution at the sharp trailing edge, where the fast pitching motions produce large local velocities. The time step is chosen for
each case from its peak body speed, between $2.5\times10^{-5}$ and $8\times10^{-4}$.

The force on the foil is obtained by integrating the pressure and the viscous stress over its surface, and it is expressed in
the fixed (inertial) frame. The mean thrust coefficient is computed as
\begin{equation}
\overline{C_T}=\frac{-\overline{F_x}}{\tfrac12\rho U^2c},
\label{eq:nek_ct}
\end{equation}
where the mean is taken over the last four whole periods of a run of ten periods (Fig.~\ref{fig:nek_setup}c). For the foil at
rest, it is taken over the second half of a run of 40 time units. The standard deviation of the four period means is used as the
uncertainty of $\overline{C_T}$.

\subsection{Simulated cases}\label{sec:nek_cases}
The simulated cases are listed in Table~\ref{tab:nek_cases}. They are designed such that each series changes one parameter
while the others are kept fixed, which is not possible with the literature data. The S series repeats the pure-pitch
computations of Senturk and Smits~\cite{senturk2019} at $Re=4000$ for Strouhal numbers from 0.1 to 0.6, and the R series
changes the Reynolds number from 500 to 32,000 for the same motion. The F series combines heave and pitch with the feathering
phase $\phi=-90^\circ$, and the P series moves the pivot from one chord ahead of the leading edge to one chord behind the
trailing edge, as in the blind experiment of Mackowski and Williamson~\cite{mackowski2014}. The H series is pure heave at large
amplitude, where the thrust is several times larger than the drag. Moreover, the D series computes the foil at rest at every
Reynolds number of the other series, which is needed to separate the thrust term of the law from its drag term
(Section~\ref{sec:nek_dct}). Finally, the C series repeats one case with $P=5$ and $P=7$ and with half the time step to
measure the numerical error.
The 3D series repeats the R case at $Re=32{,}000$ in three dimensions, with spans of one and four chords (Section~\ref{sec:nek3d}).

\begin{table}[!htbp]
\centering\small
\caption{Simulated cases. All cases use the NACA~0012 foil; $\theta_0$ in degrees, $x_p$ in chords behind the leading edge.}\label{tab:nek_cases}
\resizebox{\textwidth}{!}{\begin{tabular}{llccccccc}
\toprule
Series & Purpose & cases & $k$ & $h_0/c$ & $\theta_0$ & $\phi$ & $x_p/c$ & $Re$\\\midrule
V & checks: rest, small heave, small pitch & 3 & 0, 1 & 0, 0.025 & 0, 1 & 0 & 0.25 & 4000, 16,000\\
D & foil at rest at every $Re$ & 7 & 0 & 0 & 0 & -- & -- & 500--32,000\\
S & Strouhal number, $St=0.1$--0.6 & 6 & 1.5--9.0 & 0 & 8 & 0 & 0.25 & 4000\\
R & Reynolds number & 6 & 4.5 & 0 & 8 & 0 & 0.25 & 500--32,000\\
F & heave and pitch, feathering & 5 & 0.5--2 & 0.25 & 15 & $-90^\circ$ & 0.25 & 8000\\
P & pivot location & 8 & 2 & 0 & 8 & 0 & $-1$--2 & 16,600\\
H & large-amplitude heave, $St=0.16$--0.64 & 4 & 1--4 & 0.25 & 0 & 0 & -- & 8000\\
C & resolution: $P=5,7$; half time step & 3 & 4.5 & 0 & 8 & 0 & 0.25 & 4000\\
3D & three-dimensional flow, spans $c$ and $4c$ & 2 & 4.5 & 0 & 8 & 0 & 0.25 & 32,000\\\bottomrule
\end{tabular}}
\end{table}

\subsection{Separation of the thrust term from the drag term}\label{sec:nek_dct}
The law $S_0$ consists of a thrust term $s\,\CTG$, which is the discovered part of the law, and two drag terms, $C_{D0}$ and
$2\sinsq$. The drag of the foil at rest, $C_{D0}$, is a flat-plate estimate and is not part of the discovery. Therefore, a
comparison of the net thrust alone cannot distinguish an error in the thrust term from an error in the drag estimate. To
test the thrust term on its own, we subtract the thrust coefficient of the foil at rest at the same Reynolds number,
$\overline{C_T}^{(0)}(Re)=-C_D(Re)$, from that of the flapping foil,
\begin{equation}
\Delta C_T=\overline{C_T}-\overline{C_T}^{(0)}(Re).
\label{eq:dct}
\end{equation}
Since both runs use the same mesh and the same solver, the drag of the foil and most of the numerical error cancel in
$\Delta C_T$. If the law holds, $\Delta C_T+2\sinsq=s\,\CTG$, and therefore $s$ can be fitted to the simulations by least squares
through the origin, together with its 95\,\% confidence interval. The comparison is organized in five checks:
\begin{itemize}
\item numerical accuracy: $\overline{C_T}$ with $P=6$ must differ from that with $P=7$ and with half the time step by less
than 2\,\%;
\item drag term: the drag of the foil at rest compared with $C_{D0}$, which is reported but not graded, since $C_{D0}$ is an
estimate;
\item thrust term: the value of $s$ fitted to the simulations compared with $s=\SAll$, and with the range of $s$ between the
laboratories (\SMin--\SMax);
\item full law: the $R^2$ of every level of the hierarchy ($S_0$, M1-L, M1-k and M2) against the net $\overline{C_T}$ of all
flapping cases, with the constants fitted to the literature data and not to the simulations;
\item Reynolds-number dependence: the value of $s$ in the R series at each $Re$.
\end{itemize}

\subsection{Results}\label{sec:nek_results}
Table~\ref{tab:nek_drag} compares the drag of the foil at rest with the estimate $C_{D0}$ of the law. The simulated drag is
11 to 30\,\% larger than $C_{D0}$, and the difference grows with the Reynolds number. This is expected, since $C_{D0}$ is
based on the friction of a flat plate with a thickness correction, whereas the simulated foil also carries pressure drag. We note that this difference affects the net thrust predicted by the law, but not its
thrust term, which is tested through $\Delta C_T$. The drag at $Re=4000$ differs by about 1\,\% from that obtained on a mesh with
eight times more elements, which indicates that the mesh used here resolves the boundary layer. The drag
also agrees with the XFOIL values reported by Di Ilio et al.~\cite{diilio2018} for the NACA~0012 at zero incidence
(their Table~1): 0.119 at $Re=1000$ and 0.084 at $Re=2000$, against 0.1195 and 0.0833 here, i.e., within 1\,\%. Their
values at $Re=5000$ and 10,000, 0.054 and 0.040, lie 3 and 5\,\% above our drag interpolated as a power of $Re$ between
the neighboring cases, 0.0524 and 0.0380, and their lattice Boltzmann simulations, 0.052 and 0.037, lie 1 and 2.5\,\%
below it.

\begin{table}[!htbp]
\centering\small
\caption{Drag coefficient of the NACA~0012 foil at rest: Navier--Stokes simulation against the estimate $C_{D0}$ of the law
(flat-plate friction with a thickness correction). The last column is their ratio; a value above one means that the law
underestimates the drag of the foil at rest.}\label{tab:nek_drag}
\begin{tabular}{rccc}
\toprule
$Re$ & $C_D$ (Nektar++ \cite{cantwell2015}) & $C_{D0}$ (law) & $C_D/C_{D0}$\\\midrule
500 & 0.1725 & 0.1488 & 1.16\\
1000 & 0.1195 & 0.1052 & 1.14\\
2000 & 0.0833 & 0.0744 & 1.12\\
4000 & 0.0585 & 0.0526 & 1.11\\
8000 & 0.0416 & 0.0372 & 1.12\\
16,000 & 0.0313 & 0.0263 & 1.19\\
16,600 & 0.0308 & 0.0258 & 1.19\\
32,000 & 0.0241 & 0.0186 & 1.30\\\bottomrule
\end{tabular}
\end{table}

The first test of the thrust term is the small-amplitude heave of case V1 ($h_0/c=0.025$, $k=1$, $Re=16{,}000$), which is the
regime where Garrick's theory is most accurate. Its net thrust coefficient is $\overline{C_T}=-0.02955$, i.e., the foil still
produces net drag, while the foil at rest at the same $Re$ gives $-0.03127$. Therefore, the heaving motion adds
$\Delta C_T=0.00172$, against $s\,\CTG=0.75\times0.00236=0.00177$ predicted by the law, which gives $s=0.73$ for this case. The
standard deviation of the period means is $2\times10^{-5}$, and hence this small difference is well resolved. The case V2, a pitch
of $1^\circ$, has a Garrick thrust of only $2\times10^{-5}$ and serves only as a check of the pitching motion of the frame.

We first check the numerical accuracy with the C series. For the pure pitch at $St=0.3$, the mean thrust computed with $P=6$
differs by 1.2\,\% from that with $P=7$ and by 1.2\,\% from that with half the time step, which is within the
2\,\% criterion. The coarser expansion with $P=5$ differs by 2.4\,\%.

Next, we test the thrust term of the law on all the flapping cases, where the drag of the foil at rest is removed as in
Eq.~\eqref{eq:dct}. A least-squares fit through the origin gives $s=0.72\pm0.03$ (95\,\% interval) from 30 cases, whose
interval contains the value $s=\SAll$ selected on the literature data. The fit for each series gives $s=0.79\pm0.05$ for the
Strouhal series, $0.70\pm0.20$ for the pivot series, $0.93\pm0.13$ for the feathering series and $0.70\pm0.08$ for the
large-amplitude heave, all of which lie within the range of $s$ between the laboratories (\SMin--\SMax). The Reynolds series
gives $0.67\pm0.16$, and its wide interval reflects the dependence of $s$ on the Reynolds number, which is discussed below.

\begin{figure}[!htbp]
\centering
\IfFileExists{figures/validation_figure.pdf}{\includegraphics[width=\textwidth]{figures/validation_figure.pdf}}%
{\IfFileExists{figures/validation_figure.png}{\includegraphics[width=\textwidth]{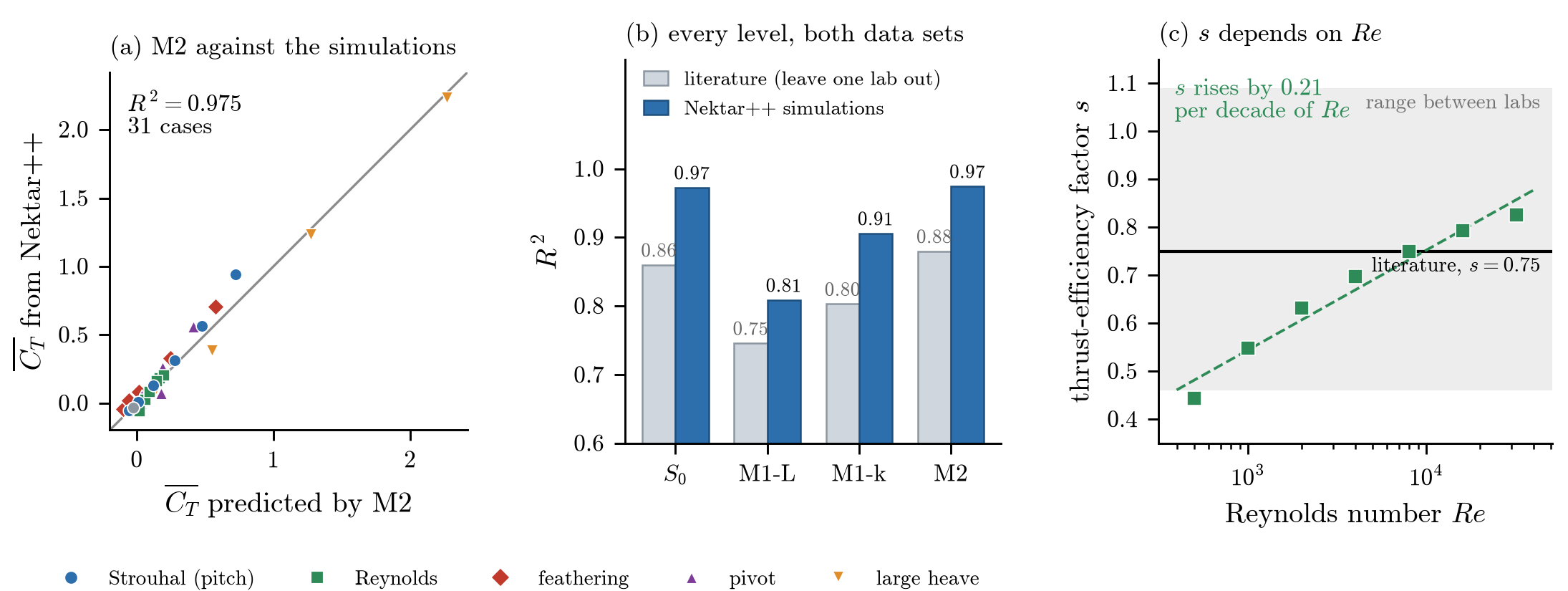}}%
{\fbox{\parbox[c][5cm][c]{0.9\textwidth}{\centering\textcolor{red}{[Figure produced by \texttt{collect.py}:
validation\_figure.pdf, to be added after the simulations]}}}}}
\caption{Comparison of the hierarchy with the Navier--Stokes simulations. (a) Net thrust of the 31 flapping cases against
the prediction of the full law M2; gray line: perfect agreement. (b) $R^2$ of every level of the hierarchy on the literature
data (leave one laboratory out) and on the simulations; the constants are fitted to the literature data only. (c)
Thrust-efficiency factor $s$ against the Reynolds number (R series, pure pitch with $\theta_0=8^\circ$, $k=4.5$); dashed line:
fit $s=0.75+0.21\log_{10}(Re/8000)$; black line: $s=\SAll$ selected on the literature data; shaded: range of $s$ between
the laboratories.}\label{fig:nek_results}
\end{figure}

Table~\ref{tab:nek_laws} compares every level of the hierarchy with the net thrust of the simulations. We note that the
constants of the laws are those fitted to the literature data, and therefore the simulations are an independent test of each
level. All the levels predict the simulations of 31 flapping cases well, and their ranking follows that of the
cross-laboratory scores: the full law M2 and the one-constant law $S_0$ are the most accurate ($R^2=0.975$ and $0.973$),
followed by M1-k and M1-L. Moreover, along the hierarchy M1-L, M1-k and M2, each term selected by the workflow improves the
prediction, from $R^2=0.81$ to $0.91$ and $0.975$, and reduces the r.m.s.\ error from 0.21 to 0.14 and 0.075. In particular,
the Strouhal term of M2, which is not reproduced by inviscid simulations, is needed to describe the viscous simulations, and
the dynamic-stall factor of M1-k improves on M1-L. The comparison of the net thrust of every case with the prediction of M2 is
shown in Fig.~\ref{fig:nek_results}a.

\begin{table}[!htbp]
\centering\small
\caption{The levels of the hierarchy against the Navier--Stokes simulations (constants fitted to the literature data), and
their cross-laboratory score on the literature data.}\label{tab:nek_laws}
\begin{tabular}{lcccc}
\toprule
Law & fitted constants & $R^2$ (Nektar++) & r.m.s.\ error (Nektar++) & LOLO $R^2$ (literature)\\\midrule
$S_0$ & 1 & 0.973 & 0.078 & \SZeroLolo\\
M1-L & 0 & 0.809 & 0.206 & \LoloMOneL\\
M1-k & 1 & 0.906 & 0.144 & \LoloMOneK\\
M2 & 2 & 0.975 & 0.075 & \LoloMTwo\\\bottomrule
\end{tabular}
\end{table}

Finally, the R series shows that the thrust-efficiency factor depends on the Reynolds number (Table~\ref{tab:nek_sRe}). The
value of $s$ increases from 0.44 at $Re=500$ to 0.83 at $Re=32{,}000$, i.e., by about 0.21 per decade of
$Re$ (Fig.~\ref{fig:nek_results}c), and it equals the value $s=\SAll$ selected on the literature data at $Re\approx8000$, which lies in the middle of
the database. This trend is physically expected, since viscosity removes a larger part of the leading-edge suction at low
Reynolds number, and it is the effect represented by the factor $g(\alpha_e,Re)$ of M1-L, which was discovered by the
workflow. We note that the Reynolds-number dependence cannot be identified from the literature data alone, since there the
Reynolds number changes mostly from one laboratory to the next. When $s(Re)=0.75+0.21\log_{10}(Re/8000)$ is taken from
the simulations, without any constant fitted to the experiments, the law scores a cross-laboratory $R^2$ of 0.835 and
blind $R^2$ of 0.78, 0.93 and 0.86, which is comparable to $S_0$ and better on the Malaga data. We note
that these simulations are two-dimensional and laminar, and therefore the values at the highest Reynolds numbers, where the
real flow becomes three-dimensional, should be treated with care. This is tested in Section~\ref{sec:nek3d}.

\begin{table}[!htbp]
\centering\small
\caption{Thrust-efficiency factor $s$ of the R series (pure pitch, $\theta_0=8^\circ$, $k=4.5$) against the Reynolds number.}\label{tab:nek_sRe}
\begin{tabular}{lccccccc}
\toprule
$Re$ & 500 & 1000 & 2000 & 4000 & 8000 & 16,000 & 32,000\\\midrule
$s$ & 0.44 & 0.55 & 0.63 & 0.70 & 0.75 & 0.79 & 0.83\\\bottomrule
\end{tabular}
\end{table}

\subsection{Effect of three-dimensional flow}\label{sec:nek3d}
\providecommand{\nkimg}[2]{\IfFileExists{#1}{\includegraphics[width=#2]{#1}}{\fbox{\parbox[c][0.45#2][c]{0.92#2}{\centering\footnotesize missing picture\\ \texttt{\detokenize{#1}}}}}}
In two dimensions, the wake vortices remain straight along the span, whereas in three dimensions they can bend
and break down, which changes the forces~\cite{zurman2020}. To quantify this effect, we repeat the R case at $Re=32{,}000$
($k=4.5$, $\theta_0=8^\circ$, pivot at $c/4$) in three dimensions, since it has the highest Reynolds number and the largest
thrust-efficiency factor, $s=0.83$ (Table~\ref{tab:nek_sRe}). For pitching foils, Zurman-Nasution et al.~\cite{zurman2020}
found the forces to be effectively two-dimensional for $St_A\approx0.3$--0.6 (NACA~0016, $Re=5300$, span $6c$); the R case
($St_A=0.30$) lies at the lower edge of this range, but at a six times higher Reynolds number.

The three-dimensional simulations combine spectral/hp elements in the $x$--$y$ plane with a Fourier expansion along
the periodic span~\cite{karniadakis1990,bolis2016}:
\begin{equation}
\boldsymbol u(x,y,z,t)=\sum_{m=-N_z/2}^{N_z/2-1}\hat{\boldsymbol u}_m(x,y,t)\,e^{\,i\beta_m z},\qquad \beta_m=\frac{2\pi m}{L_z}.
\label{eq:fourier}
\end{equation}
We use $L_z=c$ with $N_z=32$ Fourier planes and $L_z=4c$ with $N_z=128$, i.e., the same spacing $\Delta z=c/32$. A span of one
chord was used by Gupta et al.~\cite{gupta2023} for the wake of a NACA~0012 at $Re=5000$, and Zurman-Nasution
et al.~\cite{zurman2020} found that reducing the span from $6c$ to $0.75c$ changes neither the mean thrust nor its variance;
the span of $4c$ tests this for the present motion. The reported thrust, $\overline{C_T}=L_z^{-1}\int_0^{L_z}c_T\,dz$, is the
force carried by the mode $m=0$ and compares directly with the two-dimensional value, while the kinetic energy of the modes
$m\ge1$, $E_{3D}$, measures the spanwise variation of the flow and is zero in two dimensions. All parameters of the three-dimensional runs are
listed in Table~\ref{tab:nek_3dsetup}; all others are the same as in two dimensions.

\begin{figure}[!t]
\centering
\resizebox{\textwidth}{!}{\input{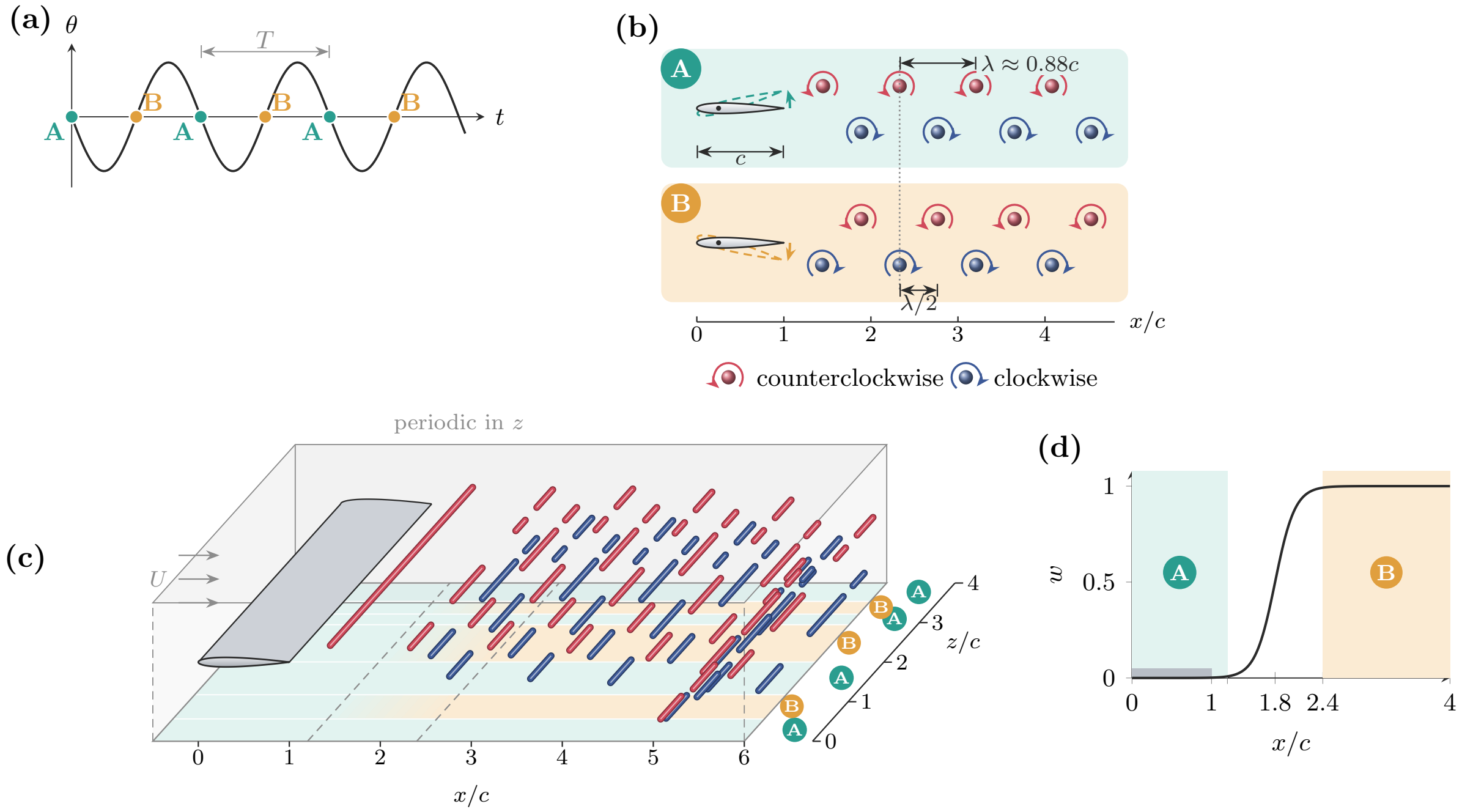}}
\caption{Schematic of the initialization of the three-dimensional flow (the simulated fields are
shown in Fig.~\ref{fig:nek_init3d_data}). (a) The snapshots are taken at $\theta=0$ with the foil turning counterclockwise (A)
and, half a period later, clockwise (B). (b) Snapshots A and B, to scale in $x$: the vortices are $\lambda\approx0.88c$ apart
and shifted by $\lambda/2$ between A and B, so that at the same $x$ their signs are opposite (the vertical offset of the rows
is exaggerated). (c) The three-dimensional domain ($L_z=4c$, periodic in $z$) with the spanwise blocks of A and B; only the part
$x\le5c$ is shown (the domain has radius $25c$, Fig.~\ref{fig:nek_setup}a); the foil and the near wake are A on every plane. (d) The weight $w(x)$ of the change from A to B.}\label{fig:nek_init3d}
\end{figure}

\begin{figure}[!t]
\centering
\includegraphics[width=\textwidth]{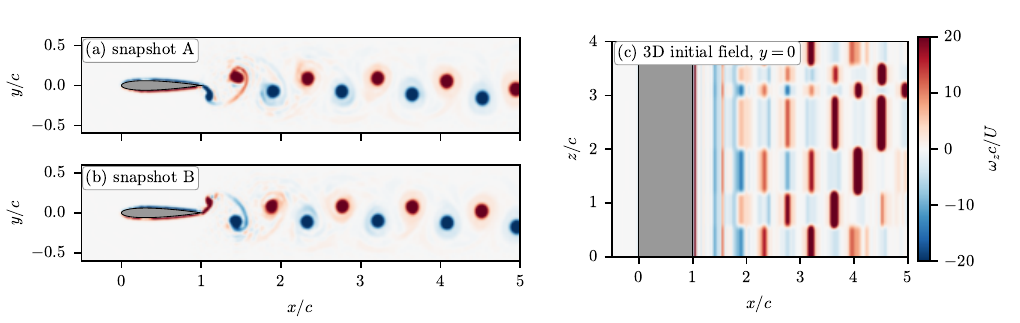}
\caption{Initial condition from the simulation (cf.\ Fig.~\ref{fig:nek_init3d}b, c): spanwise vorticity
of (a) snapshot A ($tU/c=6.44$), (b) snapshot B ($tU/c=6.79$) and (c) the three-dimensional initial field in the plane $y=0$,
interpolated on a grid of spacing $0.01c$ and smoothed for display (Gaussian of width $0.015c$).}\label{fig:nek_init3d_data}
\end{figure}

The three-dimensional breakdown of a wake is a nonlinear process: for a circular cylinder, a small spanwise
disturbance decays, whereas a large one grows into a three-dimensional flow~\cite{henderson1996,henderson1997}. Therefore, we
start the runs from a large disturbance built from the two-dimensional flow itself, by placing different two-dimensional
snapshots on different Fourier planes (Figs.~\ref{fig:nek_init3d} and~\ref{fig:nek_init3d_data}). To this end, we take snapshots at zero pitch angle in
periods 8 to 10, with the foil turning in one direction (A) and, half a period later, in the other (B). In B, the wake
vortices are shifted by half their spacing, so that A and B have vortices of opposite sign at the same position. The span is
divided into blocks of length $c/4$ to $c$ that carry A and B in turn, with the edges smoothed over $0.19c$, and therefore the
disturbance is as large as the unsteadiness of the wake itself. At the foil, however, the fluid must move with the wall,
which turns in opposite directions in A and B. Hence, we keep A at the foil on every plane and change to B only in the wake,
$\boldsymbol u_A+w(x)(\boldsymbol u_B-\boldsymbol u_A)$ with $w=\tfrac12[1+\tanh((x/c-1.8)/0.25)]$, which is below 0.01 at
the trailing edge and above 0.99 behind $x=2.4c$. The runs start at $tU/c=6.44$ and continue for 30 periods; the mean thrust
is taken over the last 8 periods, and its uncertainty is the standard deviation of the period means. The initial $E_{3D}$ is
$5.7\times10^{-4}$ for $L_z=c$ and $8.5\times10^{-4}$ for $L_z=4c$, which appears small only because the energy of the mean
mode, $E_0\approx0.5$, is dominated by the free stream.

\begin{table}[!t]
\centering\small
\caption{Set-up of the three-dimensional simulations of the pitching foil (R case). Lengths in units of $c$,
times in units of $c/U$.}\label{tab:nek_3dsetup}
\small\setlength{\tabcolsep}{6pt}\renewcommand{\arraystretch}{1.15}
\begin{tabular}{@{}>{\raggedright\arraybackslash}p{0.24\textwidth}>{\raggedright\arraybackslash}p{0.70\textwidth}@{}}
\toprule
Quantity & Value\\
\midrule
Motion & pitch about $x_p=0.25c$; $\theta_0=8^\circ$, $k=4.513$ ($T=0.696$), $St_A=0.30$, $Re=32{,}000$\\
Mesh in the $x$--$y$ plane & as in two dimensions: 8408 elements, polynomial order $P=6$ (Fig.~\ref{fig:nek_setup}a)\\
Span and Fourier planes & $L_z=1$ with $N_z=32$; $L_z=4$ with $N_z=128$ ($\Delta z=1/32$); periodic in $z$\\
Spanwise stabilization & spectral vanishing viscosity: cut-off ratio 0.75, coefficient 0.1 (default of Nektar++)\\
Time integration & $\Delta t=2\times10^{-4}$ (as in two dimensions); second-order velocity-correction scheme\\
\midrule
Snapshots & two-dimensional, at $\theta=0$, from $tU/c=5.05$ to $6.79$ (Fig.~\ref{fig:nek_init3d})\\
Spanwise blocks & length 0.25 to 1; edges smoothed over 0.19\\
Change from A to B & $w(x)$ centered at $x=1.8$, width 0.25 (Fig.~\ref{fig:nek_init3d}d)\\
\midrule
Run & $tU/c=6.44$ to $27.32$ (30 periods, $1.04\times10^5$ steps)\\
Averages & $\overline{C_T}$ over the last 8 periods ($21.75\le tU/c\le27.32$); uncertainty: standard deviation of the 8 period means\\
\bottomrule
\end{tabular}
\end{table}

\begin{table}[!t]
\centering\small
\caption{Two-dimensional against three-dimensional simulations of the pitching foil at $Re=32{,}000$ ($k=4.5$,
$\theta_0=8^\circ$, pivot at $c/4$): mean net thrust $\overline{C_T}$ over the last 8 of 30 periods (standard deviation of the
period means in parentheses), its difference from the two-dimensional value, the prediction of the law M2 (constants fitted to
the experiments only), and the energy of the spanwise modes, $E_{3D}$, at the start, at its largest and at the end of each
three-dimensional run.}\label{tab:nek_3d}
\footnotesize\setlength{\tabcolsep}{4pt}
\begin{tabular}{lcccccc}
\toprule
& $\overline{C_T}$ & difference from 2D & error of M2 & \multicolumn{3}{c}{$E_{3D}$}\\\cmidrule(lr){5-7}
& & & ($\overline{C_T}=0.1998$) & start & largest ($tU/c$) & end\\\midrule
2D & 0.20215 ($7\times10^{-5}$) & -- & $-1.2$\,\% & 0 & 0 & 0\\
3D, $L_z=c$ & 0.20145 ($4\times10^{-5}$) & $-0.35$\,\% & $-0.8$\,\% & $5.7\times10^{-4}$ & $7.2\times10^{-4}$ (6.81) & $2.3\times10^{-5}$\\
3D, $L_z=4c$ & 0.20148 ($3\times10^{-5}$) & $-0.33$\,\% & $-0.8$\,\% & $8.5\times10^{-4}$ & $9.5\times10^{-4}$ (6.96) & $1.4\times10^{-4}$\\\bottomrule
\end{tabular}
\end{table}

For $L_z=c$, the vortices at the start are straight within each block and twist at the block edges, where $|\omega_x|$
reaches $26\,U/c$. Within about two convective times, these mismatched vortices break down into small three-dimensional
structures, and $|\omega_x|$ grows to $129\,U/c$; the disturbance therefore breaks down nonlinearly rather than decaying.
However, the broken-down region is carried downstream, while the vortices shed by the foil after the start remain straight.
At the end of the run, $|\omega_x|$ is below $3.5\,U/c$, and $E_{3D}$, after reaching $7.2\times10^{-4}$ at $tU/c=6.81$, has
decreased by a factor of 31 (Fig.~\ref{fig:nek_3d}b).

\begin{figure}[p]
\centering
\begin{minipage}[c]{0.76\textwidth}\centering
\begin{subfigure}{\linewidth}\centering\includegraphics[width=\linewidth]{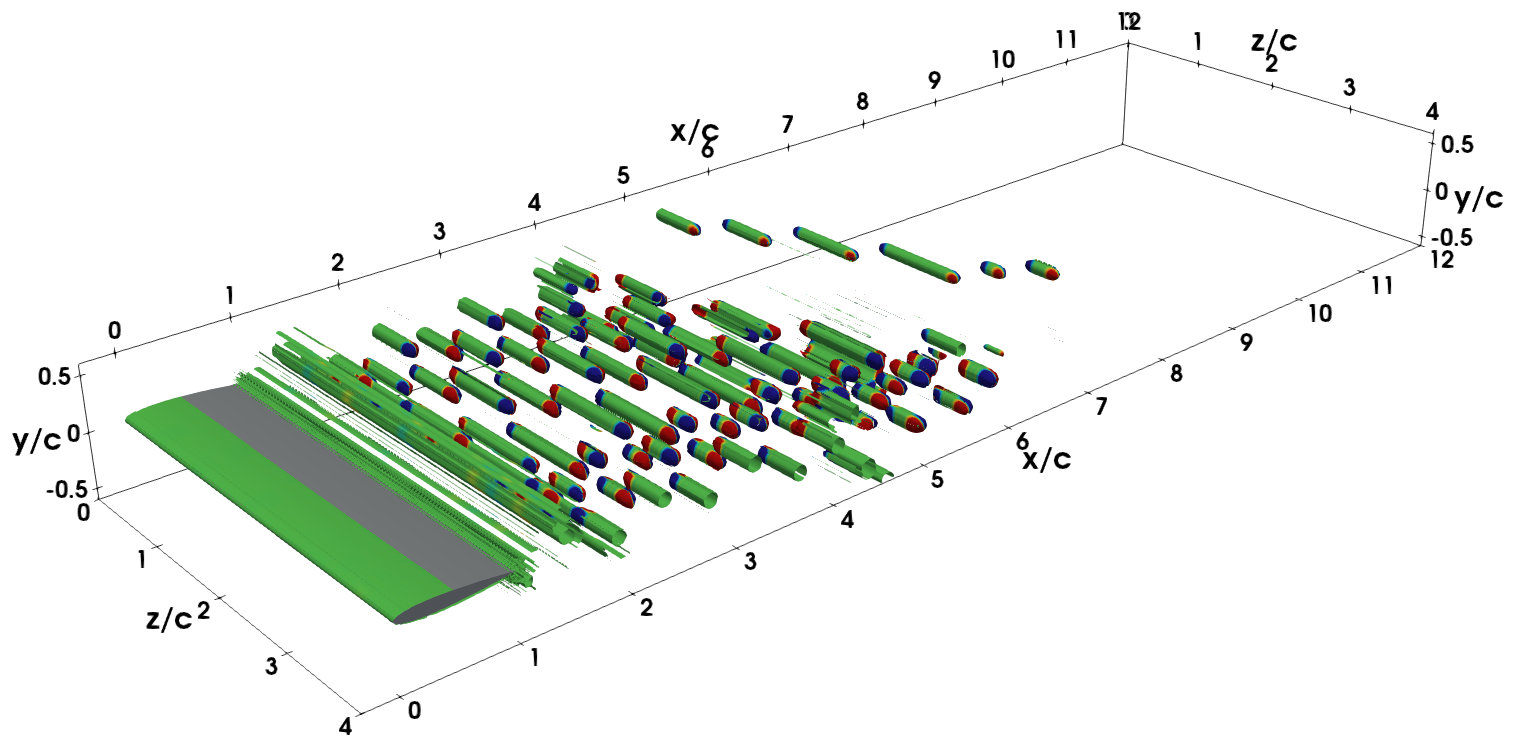}\caption{start, $tU/c=6.44$}\end{subfigure}\\[2pt]
\begin{subfigure}{\linewidth}\centering\includegraphics[width=\linewidth]{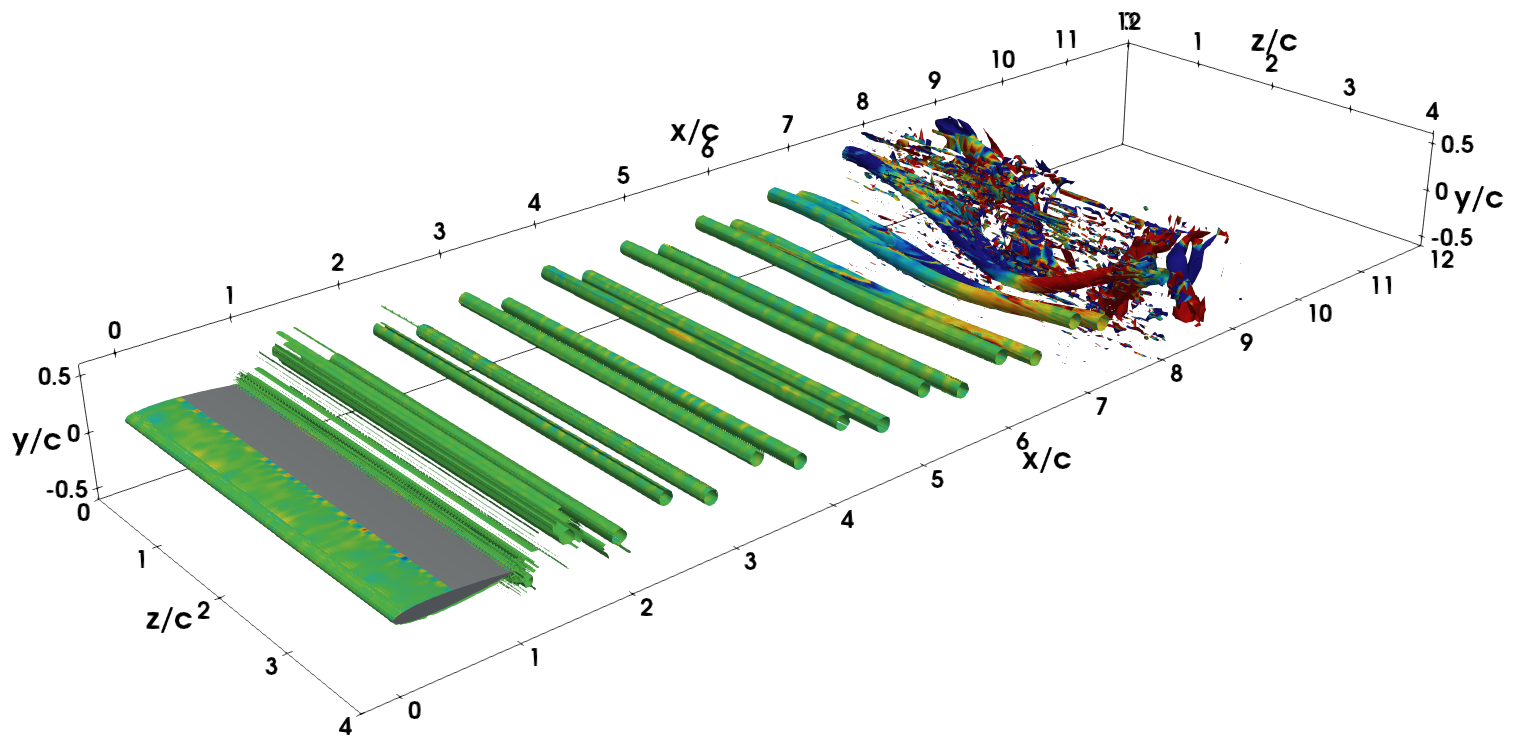}\caption{$tU/c=14.79$}\end{subfigure}\\[2pt]
\begin{subfigure}{\linewidth}\centering\includegraphics[width=\linewidth]{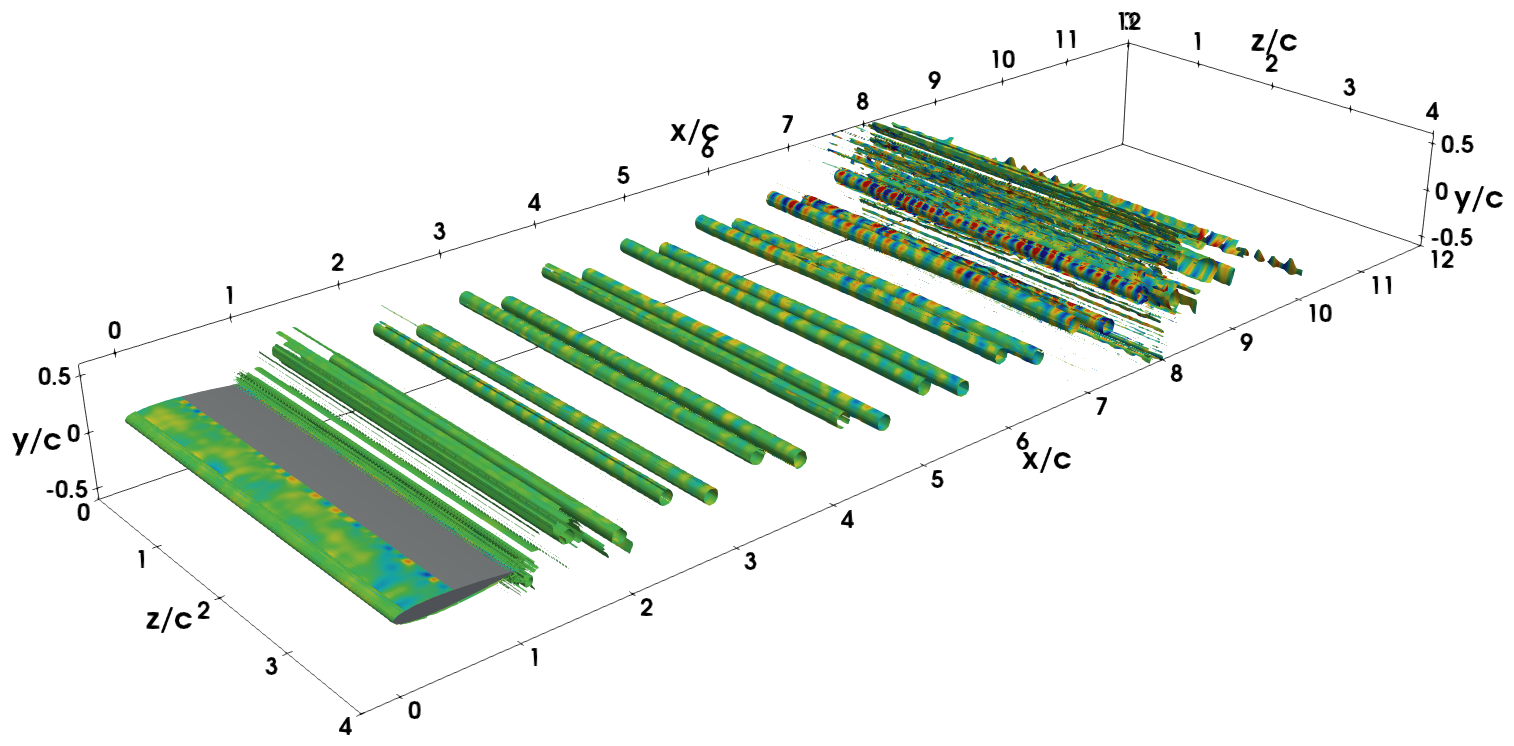}\caption{$tU/c=27.32$}\end{subfigure}
\end{minipage}\hspace{0.02\textwidth}
\begin{minipage}[c]{0.14\textwidth}\centering\includegraphics[height=0.3\textheight]{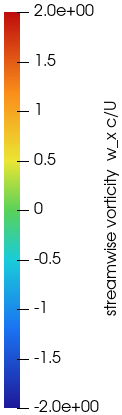}\end{minipage}
\caption{Vortices of the three-dimensional run with $L_z=4c$: iso-surfaces of $Q=20\,U^2/c^2$ colored by
the streamwise vorticity $\omega_x$ (green: $\omega_x=0$, vortices straight along the span). (a) Initial condition. (b) Near
the second maximum of $E_{3D}$: the three-dimensional flow lies in the older vortices downstream. (c) End of the run.}\label{fig:nek_3d_q4}
\end{figure}

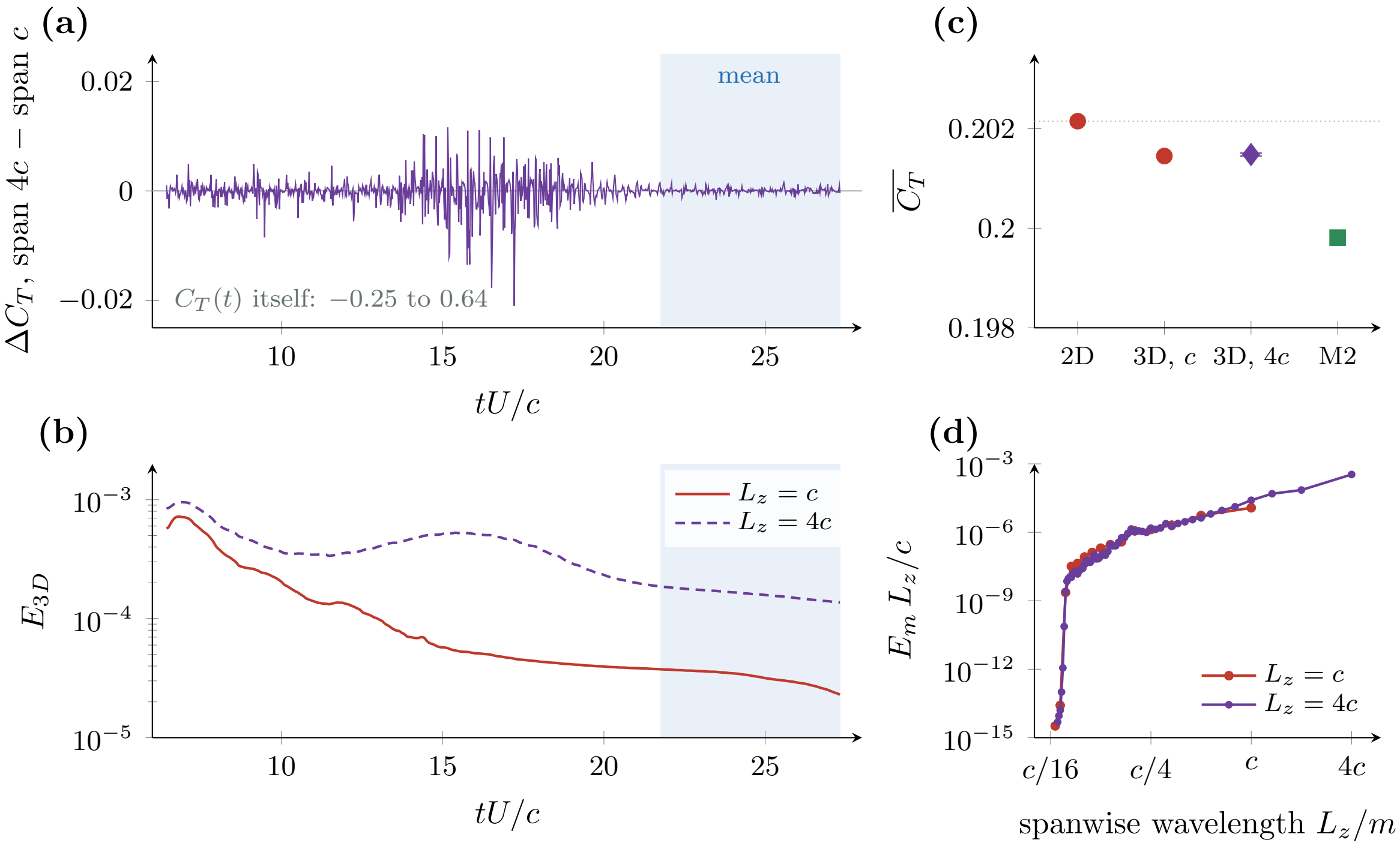
\begin{figure}[!htbp]
\centering
\definecolor{nkIn}{HTML}{1F6FB4}\definecolor{nkOut}{HTML}{C0392B}\definecolor{nkGrey}{HTML}{7F8C8D}
\definecolor{nkGreen}{HTML}{2E8B57}\definecolor{nkAcc}{HTML}{6A3D9A}
\pgfplotsset{r3d/.style={width=5.4cm,height=4.6cm,axis lines=left,label style={font=\small},tick label style={font=\footnotesize},
  legend style={font=\scriptsize,draw=none,fill=white,fill opacity=0.85,text opacity=1,row sep=-2pt},legend cell align=left,
  clip mode=individual,unbounded coords=discard}}
\pgfplotstableread{
t dCT
6.439 0.00100
6.459 -0.00146
6.479 -0.00062
6.499 -0.00104
6.519 -0.00320
6.539 -0.00015
6.559 0.00085
6.579 0.00047
6.599 0.00031
6.619 0.00048
6.639 -0.00002
6.659 0.00006
6.679 0.00044
6.699 0.00026
6.719 -0.00036
6.739 0.00036
6.759 0.00297
6.779 0.00090
6.799 -0.00111
6.819 -0.00045
6.839 -0.00122
6.859 -0.00062
6.879 -0.00046
6.899 0.00011
6.919 0.00082
6.939 -0.00030
6.959 0.00021
6.979 -0.00056
6.999 -0.00105
7.019 -0.00004
7.039 -0.00023
7.059 -0.00201
7.079 -0.00171
7.099 0.00017
7.119 0.00488
7.139 -0.00106
7.159 0.00193
7.179 -0.00279
7.199 0.00041
7.219 0.00159
7.239 0.00143
7.259 0.00009
7.279 -0.00086
7.299 0.00077
7.319 0.00053
7.339 -0.00055
7.359 0.00114
7.379 0.00026
7.399 0.00217
7.419 -0.00018
7.439 -0.00154
7.459 -0.00175
7.479 0.00010
7.499 -0.00091
7.519 0.00097
7.539 -0.00004
7.559 0.00099
7.579 0.00045
7.599 -0.00082
7.619 0.00027
7.639 -0.00045
7.659 -0.00015
7.679 0.00068
7.699 0.00038
7.719 0.00011
7.739 0.00027
7.759 0.00008
7.779 0.00081
7.799 -0.00006
7.819 0.00292
7.839 -0.00127
7.859 -0.00003
7.879 -0.00290
7.899 -0.00099
7.919 -0.00057
7.939 -0.00300
7.959 -0.00016
7.979 0.00216
7.999 -0.00090
8.019 -0.00002
8.039 -0.00298
8.059 0.00027
8.079 0.00030
8.099 0.00010
8.119 -0.00113
8.139 0.00070
8.159 -0.00105
8.179 -0.00016
8.199 0.00032
8.219 -0.00025
8.239 0.00164
8.259 -0.00256
8.279 -0.00018
8.299 -0.00024
8.319 -0.00267
8.339 0.00005
8.359 -0.00009
8.379 0.00062
8.399 0.00005
8.419 -0.00036
8.439 -0.00028
8.459 0.00014
8.479 -0.00152
8.499 -0.00010
8.519 -0.00138
8.539 0.00021
8.559 0.00260
8.579 0.00041
8.599 0.00110
8.619 -0.00017
8.639 -0.00040
8.659 0.00067
8.679 -0.00032
8.699 -0.00157
8.719 0.00017
8.739 0.00043
8.759 -0.00052
8.779 0.00028
8.799 -0.00096
8.819 -0.00182
8.839 -0.00099
8.859 -0.00200
8.879 0.00057
8.899 0.00151
8.919 -0.00133
8.939 0.00046
8.959 0.00093
8.979 -0.00006
8.999 0.00002
9.019 -0.00021
9.039 0.00023
9.059 0.00007
9.079 0.00063
9.099 0.00028
9.119 -0.00048
9.139 0.00492
9.159 0.00277
9.179 -0.00107
9.199 0.00037
9.219 0.00035
9.239 -0.00510
9.259 0.00346
9.279 0.00301
9.299 0.00009
9.319 -0.00263
9.339 0.00216
9.359 0.00059
9.379 0.00058
9.399 0.00040
9.419 -0.00069
9.439 0.00026
9.459 -0.00012
9.479 -0.00846
9.499 -0.00030
9.519 -0.00110
9.539 0.00025
9.559 -0.00111
9.579 -0.00082
9.599 0.00032
9.619 -0.00254
9.639 0.00073
9.659 0.00020
9.679 -0.00010
9.699 0.00022
9.719 -0.00005
9.739 0.00015
9.759 -0.00036
9.779 0.00031
9.799 -0.00124
9.819 -0.00312
9.839 0.00093
9.859 -0.00251
9.879 -0.00189
9.899 -0.00013
9.919 0.00224
9.939 -0.00337
9.959 -0.00031
9.979 0.00016
9.999 -0.00001
10.019 0.00007
10.039 -0.00026
10.059 -0.00012
10.079 -0.00023
10.099 -0.00014
10.119 0.00003
10.139 0.00026
10.159 0.00293
10.179 0.00038
10.199 0.00141
10.219 -0.00100
10.239 0.00037
10.259 0.00002
10.279 -0.00066
10.299 0.00021
10.319 -0.00040
10.339 0.00030
10.359 0.00022
10.379 -0.00071
10.399 0.00009
10.419 0.00032
10.439 0.00125
10.459 0.00003
10.479 0.00021
10.499 0.00021
10.519 -0.00493
10.539 0.00057
10.559 -0.00101
10.579 0.00013
10.599 0.00107
10.619 0.00115
10.639 -0.00212
10.659 0.00001
10.679 -0.00216
10.699 -0.00041
10.719 0.00193
10.739 0.00055
10.759 0.00153
10.779 -0.00016
10.799 -0.00064
10.819 -0.00050
10.839 -0.00013
10.859 0.00351
10.879 -0.00103
10.899 -0.00060
10.919 -0.00008
10.939 -0.00007
10.959 -0.00184
10.979 -0.00059
10.999 -0.00103
11.019 -0.00014
11.039 0.00141
11.059 0.00019
11.079 0.00010
11.099 -0.00025
11.119 0.00018
11.139 -0.00039
11.159 0.00047
11.179 0.00015
11.199 0.00020
11.219 -0.00063
11.239 -0.00078
11.259 -0.00140
11.279 -0.00098
11.299 -0.00147
11.319 0.00014
11.339 -0.00195
11.359 0.00033
11.379 -0.00021
11.399 0.00001
11.419 0.00060
11.439 0.00049
11.459 0.00040
11.479 0.00025
11.499 -0.00001
11.519 -0.00027
11.539 -0.00150
11.559 0.00460
11.579 -0.00177
11.599 -0.00266
11.619 0.00078
11.639 -0.00072
11.659 -0.00069
11.679 -0.00013
11.699 0.00038
11.719 -0.00075
11.739 0.00102
11.759 -0.00022
11.779 -0.00006
11.799 -0.00066
11.819 0.00010
11.839 -0.00001
11.859 0.00043
11.879 0.00012
11.899 -0.00069
11.919 0.00078
11.939 0.00097
11.959 0.00221
11.979 -0.00087
11.999 -0.00040
12.019 -0.00081
12.039 0.00261
12.059 0.00134
12.079 0.00080
12.099 -0.00069
12.119 -0.00039
12.139 -0.00023
12.159 -0.00057
12.179 -0.00127
12.199 -0.00002
12.219 0.00041
12.239 -0.00555
12.259 -0.00386
12.279 -0.00021
12.299 -0.00027
12.319 -0.00048
12.339 -0.00050
12.359 -0.00043
12.379 -0.00213
12.399 0.00075
12.419 0.00022
12.439 0.00008
12.459 0.00037
12.479 -0.00016
12.499 -0.00047
12.519 0.00098
12.539 0.00060
12.559 0.00018
12.579 -0.00049
12.599 0.00039
12.619 -0.00047
12.639 0.00113
12.659 -0.00062
12.679 -0.00027
12.699 -0.00026
12.719 -0.00089
12.739 0.00077
12.759 0.00126
12.779 0.00196
12.799 0.00007
12.819 0.00030
12.839 0.00003
12.859 -0.00024
12.879 0.00071
12.899 -0.00001
12.919 0.00027
12.939 -0.00309
12.959 0.00036
12.979 -0.00080
12.999 0.00062
13.019 0.00282
13.039 0.00287
13.059 -0.00084
13.079 -0.00258
13.099 -0.00156
13.119 0.00061
13.139 0.00094
13.159 0.00023
13.179 -0.00040
13.199 0.00003
13.219 -0.00024
13.239 -0.00049
13.259 0.00006
13.279 0.00082
13.299 -0.00269
13.319 -0.00049
13.339 0.00030
13.359 -0.00036
13.379 -0.00280
13.399 -0.00250
13.419 0.00032
13.439 -0.00153
13.459 0.00085
13.479 0.00064
13.499 0.00031
13.519 0.00022
13.539 0.00044
13.559 -0.00042
13.579 -0.00040
13.599 0.00000
13.619 -0.00100
13.639 -0.00346
13.659 0.00278
13.679 -0.00020
13.699 -0.00564
13.719 0.00152
13.739 -0.00400
13.759 -0.00397
13.779 0.00060
13.799 -0.00062
13.819 0.00122
13.839 -0.00440
13.859 0.00558
13.879 -0.00131
13.899 -0.00120
13.919 -0.00008
13.939 -0.00077
13.959 0.00066
13.979 -0.00006
13.999 -0.00240
14.019 -0.00112
14.039 0.00370
14.059 -0.00028
14.079 0.00369
14.099 -0.00267
14.119 0.00535
14.139 0.00257
14.159 0.00118
14.179 -0.00001
14.199 0.00046
14.219 0.00050
14.239 0.00077
14.259 0.00057
14.279 -0.00070
14.299 0.00002
14.319 0.00196
14.339 -0.00053
14.359 0.00249
14.379 -0.00606
14.399 0.01041
14.419 0.00077
14.439 0.01021
14.459 -0.00472
14.479 -0.00066
14.499 -0.00174
14.519 0.00390
14.539 0.00084
14.559 -0.00422
14.579 0.00022
14.599 0.00008
14.619 0.00199
14.639 0.00044
14.659 -0.00143
14.679 0.00350
14.699 0.00278
14.719 0.00202
14.739 -0.00338
14.759 -0.00173
14.779 0.00278
14.799 0.01000
14.819 -0.00175
14.839 -0.00474
14.859 -0.00630
14.879 0.00190
14.899 -0.00215
14.919 0.00032
14.939 -0.00023
14.959 0.00026
14.979 0.00153
14.999 0.00055
15.019 0.00409
15.039 -0.00187
15.059 -0.00522
15.079 0.00059
15.099 -0.00436
15.119 -0.00668
15.139 -0.00681
15.159 0.01157
15.179 0.00516
15.199 -0.01207
15.219 -0.01151
15.239 0.00607
15.259 0.00199
15.279 -0.00093
15.299 0.00074
15.319 0.00061
15.339 -0.00017
15.359 -0.00194
15.379 -0.00136
15.399 -0.00147
15.419 -0.00257
15.439 0.00677
15.459 0.00615
15.479 -0.00089
15.499 -0.00569
15.519 0.00092
15.539 -0.00325
15.559 0.00082
15.579 -0.00617
15.599 0.00165
15.619 0.00142
15.639 0.00154
15.659 0.00101
15.679 0.00118
15.699 0.00015
15.719 -0.00296
15.739 -0.00104
15.759 -0.01349
15.779 0.01099
15.799 -0.01047
15.819 -0.00728
15.839 -0.01342
15.859 0.00367
15.879 0.00393
15.899 0.00121
15.919 -0.00836
15.939 0.00029
15.959 0.00356
15.979 0.00176
15.999 0.00142
16.019 -0.00087
16.039 -0.00332
16.059 -0.00334
16.079 -0.00239
16.099 -0.00269
16.119 0.00075
16.139 0.01106
16.159 -0.00814
16.179 -0.00226
16.199 -0.00085
16.219 -0.00340
16.239 0.00067
16.259 -0.00409
16.279 0.00343
16.299 -0.00080
16.319 0.00170
16.339 0.00177
16.359 0.00148
16.379 0.00142
16.399 0.00059
16.419 -0.00173
16.439 -0.00288
16.459 -0.00457
16.479 0.00979
16.499 -0.00489
16.519 -0.01770
16.539 -0.00971
16.559 -0.00332
16.579 0.00466
16.599 0.00640
16.619 0.00011
16.639 -0.00429
16.659 0.00308
16.679 0.00231
16.699 0.00110
16.719 -0.00130
16.739 -0.00297
16.759 -0.00280
16.779 0.00320
16.799 0.00235
16.819 0.00484
16.839 -0.00227
16.859 0.00517
16.879 -0.00723
16.899 0.00980
16.919 -0.00675
16.939 -0.00116
16.959 0.00112
16.979 0.00130
16.999 -0.00029
17.019 0.00146
17.039 0.00158
17.059 0.00197
17.079 0.00165
17.099 0.00077
17.119 -0.00015
17.139 -0.00784
17.159 -0.00562
17.179 0.00347
17.199 0.00002
17.219 -0.02098
17.239 -0.00725
17.259 -0.00469
17.279 0.00269
17.299 0.00577
17.319 0.00386
17.339 -0.00420
17.359 0.00156
17.379 0.00174
17.399 0.00001
17.419 -0.00183
17.439 0.00249
17.459 -0.00085
17.479 -0.00018
17.499 0.00119
17.519 0.00449
17.539 -0.00330
17.559 0.00487
17.579 -0.00148
17.599 -0.00147
17.619 0.00075
17.639 -0.00491
17.659 0.00593
17.679 -0.00502
17.699 0.00032
17.719 0.00200
17.739 0.00141
17.759 0.00184
17.779 0.00144
17.799 0.00077
17.819 0.00216
17.839 -0.00667
17.859 -0.00594
17.879 0.00603
17.899 0.00566
17.919 -0.00429
17.939 -0.00581
17.959 -0.00631
17.979 -0.00046
17.999 0.00298
18.019 0.00396
18.039 -0.00233
18.059 0.00173
18.079 0.00094
18.099 0.00029
18.119 -0.00271
18.139 0.00525
18.159 0.00106
18.179 -0.00174
18.199 0.00169
18.219 0.00486
18.239 -0.00255
18.259 -0.00067
18.279 -0.00117
18.299 -0.00265
18.319 0.00389
18.339 -0.00387
18.359 0.00500
18.379 -0.00563
18.399 -0.00115
18.419 0.00059
18.439 0.00026
18.459 0.00114
18.479 0.00041
18.499 0.00060
18.519 0.00169
18.539 -0.00537
18.559 -0.00691
18.579 0.00600
18.599 0.00285
18.619 0.00469
18.639 -0.00274
18.659 -0.00223
18.679 -0.00187
18.699 0.00184
18.719 0.00327
18.739 -0.00002
18.759 0.00122
18.779 0.00045
18.799 0.00015
18.819 -0.00025
18.839 -0.00025
18.859 0.00030
18.879 -0.00176
18.899 -0.00077
18.919 0.00053
18.939 0.00227
18.959 -0.00349
18.979 0.00071
18.999 0.00125
19.019 0.00123
19.039 0.00056
19.059 0.00219
19.079 -0.00238
19.099 -0.00067
19.119 0.00013
19.139 0.00047
19.159 0.00052
19.179 0.00055
19.199 0.00127
19.219 -0.00041
19.239 -0.00216
19.259 -0.00363
19.279 0.00324
19.299 0.00274
19.319 0.00233
19.339 -0.00167
19.359 -0.00202
19.379 -0.00140
19.399 0.00132
19.419 0.00126
19.439 0.00018
19.459 0.00006
19.479 0.00004
19.499 0.00003
19.519 -0.00023
19.539 -0.00050
19.559 -0.00053
19.579 -0.00251
19.599 0.00111
19.619 0.00326
19.639 0.00527
19.659 0.00184
19.679 -0.00031
19.699 -0.00189
19.719 -0.00241
19.739 -0.00111
19.759 -0.00083
19.779 -0.00110
19.799 -0.00004
19.819 0.00019
19.839 0.00038
19.859 0.00046
19.879 0.00073
19.899 0.00134
19.919 -0.00037
19.939 -0.00143
19.959 -0.00145
19.979 0.00047
19.999 0.00052
20.019 -0.00015
20.039 -0.00252
20.059 -0.00124
20.079 0.00042
20.099 0.00153
20.119 0.00077
20.139 0.00070
20.159 0.00015
20.179 -0.00005
20.199 0.00017
20.219 -0.00002
20.239 0.00004
20.259 -0.00062
20.279 -0.00132
20.299 0.00067
20.319 0.00196
20.339 0.00290
20.359 0.00132
20.379 -0.00069
20.399 -0.00112
20.419 -0.00168
20.439 -0.00005
20.459 -0.00003
20.479 -0.00018
20.499 -0.00015
20.519 -0.00014
20.539 0.00004
20.559 0.00018
20.579 0.00087
20.599 0.00045
20.619 0.00061
20.639 -0.00047
20.659 -0.00077
20.679 -0.00175
20.699 -0.00072
20.719 -0.00082
20.739 0.00060
20.759 0.00093
20.779 0.00051
20.799 -0.00010
20.819 -0.00029
20.839 0.00005
20.859 -0.00008
20.879 -0.00010
20.899 -0.00024
20.919 -0.00042
20.939 -0.00036
20.959 -0.00107
20.979 -0.00120
20.999 0.00095
21.019 0.00140
21.039 0.00165
21.059 0.00010
21.079 -0.00027
21.099 -0.00098
21.119 -0.00076
21.139 0.00077
21.159 0.00092
21.179 0.00026
21.199 0.00015
21.219 0.00016
21.239 0.00009
21.259 0.00017
21.279 0.00012
21.299 0.00031
21.319 0.00011
21.339 0.00008
21.359 0.00006
21.379 0.00086
21.399 0.00115
21.419 -0.00062
21.439 -0.00087
21.459 -0.00040
21.479 0.00011
21.499 -0.00008
21.519 -0.00006
21.539 0.00012
21.559 0.00006
21.579 0.00000
21.599 -0.00004
21.619 -0.00008
21.639 -0.00016
21.659 -0.00061
21.679 -0.00001
21.699 0.00076
21.719 0.00134
21.739 0.00148
21.759 -0.00007
21.779 0.00021
21.799 -0.00043
21.819 -0.00056
21.839 -0.00008
21.859 -0.00082
21.879 -0.00051
21.899 -0.00017
21.919 0.00008
21.939 0.00014
21.959 0.00028
21.979 0.00010
21.999 0.00015
22.019 -0.00021
22.039 -0.00010
22.059 0.00051
22.079 0.00051
22.099 0.00129
22.119 -0.00051
22.139 0.00009
22.159 0.00012
22.179 0.00002
22.199 0.00000
22.219 0.00013
22.239 0.00021
22.259 0.00000
22.279 -0.00009
22.299 -0.00001
22.319 -0.00011
22.339 -0.00021
22.359 0.00011
22.379 0.00008
22.399 0.00024
22.419 -0.00124
22.439 -0.00072
22.459 -0.00053
22.479 0.00057
22.499 -0.00022
22.519 0.00034
22.539 0.00112
22.559 0.00017
22.579 -0.00001
22.599 0.00022
22.619 0.00018
22.639 0.00011
22.659 0.00007
22.679 0.00015
22.699 -0.00018
22.719 -0.00006
22.739 -0.00010
22.759 0.00018
22.779 -0.00004
22.799 0.00013
22.819 0.00056
22.839 0.00102
22.859 0.00023
22.879 -0.00034
22.899 -0.00062
22.919 -0.00006
22.939 0.00005
22.959 0.00007
22.979 0.00014
22.999 -0.00001
23.019 -0.00028
23.039 0.00001
23.059 -0.00078
23.079 -0.00043
23.099 -0.00020
23.119 -0.00020
23.139 -0.00055
23.159 0.00123
23.179 0.00088
23.199 -0.00003
23.219 -0.00038
23.239 0.00064
23.259 -0.00035
23.279 0.00003
23.299 0.00014
23.319 0.00008
23.339 0.00004
23.359 0.00025
23.379 0.00034
23.399 -0.00030
23.419 0.00021
23.439 -0.00017
23.459 -0.00005
23.479 -0.00159
23.499 -0.00033
23.519 -0.00023
23.539 0.00045
23.559 0.00041
23.579 0.00049
23.599 -0.00045
23.619 0.00028
23.639 0.00008
23.659 0.00008
23.679 -0.00003
23.699 -0.00022
23.719 -0.00065
23.739 -0.00042
23.759 0.00022
23.779 0.00042
23.799 0.00056
23.819 0.00096
23.839 0.00035
23.859 0.00084
23.879 -0.00104
23.899 0.00033
23.919 -0.00014
23.939 0.00066
23.959 -0.00001
23.979 -0.00008
23.999 0.00002
24.019 0.00007
24.039 0.00014
24.059 0.00022
24.079 0.00021
24.099 -0.00034
24.119 0.00020
24.139 0.00004
24.159 -0.00010
24.179 -0.00084
24.199 0.00002
24.219 -0.00014
24.239 -0.00001
24.259 0.00018
24.279 0.00081
24.299 0.00001
24.319 0.00018
24.339 0.00010
24.359 0.00002
24.379 -0.00010
24.399 -0.00010
24.419 -0.00016
24.439 -0.00029
24.459 -0.00033
24.479 0.00024
24.499 0.00018
24.519 0.00008
24.539 -0.00029
24.559 0.00029
24.579 -0.00012
24.599 -0.00004
24.619 0.00033
24.639 -0.00006
24.659 0.00006
24.679 0.00018
24.699 0.00012
24.719 0.00013
24.739 0.00015
24.759 0.00009
24.779 0.00007
24.799 -0.00062
24.819 0.00027
24.839 0.00021
24.859 -0.00050
24.879 -0.00083
24.899 0.00057
24.919 0.00044
24.939 -0.00069
24.959 -0.00020
24.979 0.00048
24.999 0.00034
25.019 0.00011
25.039 -0.00004
25.059 -0.00005
25.079 -0.00007
25.099 -0.00007
25.119 -0.00018
25.139 -0.00005
25.159 0.00047
25.179 -0.00011
25.199 -0.00017
25.219 0.00027
25.239 -0.00012
25.259 -0.00028
25.279 0.00010
25.299 0.00011
25.319 0.00024
25.339 -0.00073
25.359 -0.00004
25.379 0.00018
25.399 0.00009
25.419 0.00011
25.439 0.00015
25.459 -0.00008
25.479 0.00042
25.499 -0.00001
25.519 0.00018
25.539 0.00040
25.559 0.00112
25.579 0.00151
25.599 0.00088
25.619 -0.00004
25.639 -0.00054
25.659 -0.00016
25.679 0.00000
25.699 0.00002
25.719 -0.00003
25.739 -0.00008
25.759 -0.00001
25.779 -0.00024
25.799 0.00024
25.819 -0.00052
25.839 -0.00008
25.859 0.00046
25.879 0.00043
25.899 -0.00120
25.919 0.00029
25.939 -0.00084
25.959 -0.00009
25.979 -0.00024
25.999 -0.00038
26.019 0.00118
26.039 -0.00043
26.059 -0.00007
26.079 0.00006
26.099 0.00004
26.119 0.00008
26.139 0.00022
26.159 0.00022
26.179 0.00012
26.199 0.00021
26.219 -0.00040
26.239 0.00045
26.259 -0.00012
26.279 0.00013
26.299 0.00053
26.319 0.00061
26.339 0.00057
26.359 0.00051
26.379 0.00007
26.399 0.00047
26.419 0.00034
26.439 0.00014
26.459 -0.00003
26.479 -0.00039
26.499 -0.00043
26.519 -0.00034
26.539 -0.00047
26.559 -0.00031
26.579 -0.00038
26.599 0.00013
26.619 -0.00044
26.639 -0.00032
26.659 -0.00036
26.679 0.00055
26.699 -0.00025
26.719 0.00097
26.739 0.00045
26.759 0.00024
26.779 0.00018
26.799 0.00025
26.819 0.00018
26.839 0.00015
26.859 0.00044
26.879 -0.00066
26.899 -0.00021
26.919 0.00009
26.939 0.00124
26.959 -0.00087
26.979 -0.00048
26.999 -0.00037
27.019 0.00047
27.039 0.00034
27.059 0.00068
27.079 0.00004
27.099 0.00027
27.119 0.00011
27.139 0.00002
27.159 -0.00008
27.179 -0.00013
27.199 -0.00021
27.219 -0.00020
27.239 -0.00014
27.259 -0.00024
27.279 0.00010
27.299 0.00101
27.319 -0.00042
}\nkSpanDiff
\pgfplotstableread{
t E3D
6.439 5.7279e-04
6.489 5.8093e-04
6.539 6.1103e-04
6.589 6.4601e-04
6.639 6.7671e-04
6.689 6.9998e-04
6.739 7.1395e-04
6.789 7.1975e-04
6.809 7.2020e-04
6.839 7.1949e-04
6.889 7.1664e-04
6.939 7.1386e-04
6.989 7.1166e-04
7.039 7.0721e-04
7.089 6.9966e-04
7.139 6.8971e-04
7.189 6.7483e-04
7.239 6.5279e-04
7.289 6.2858e-04
7.339 6.1281e-04
7.389 5.9880e-04
7.439 5.8334e-04
7.489 5.6695e-04
7.539 5.5109e-04
7.589 5.3714e-04
7.639 5.2518e-04
7.689 5.1346e-04
7.739 4.9789e-04
7.789 4.7972e-04
7.839 4.6253e-04
7.889 4.4386e-04
7.939 4.2065e-04
7.989 4.0034e-04
8.039 3.8878e-04
8.089 3.7805e-04
8.139 3.6708e-04
8.189 3.5670e-04
8.239 3.4782e-04
8.289 3.4025e-04
8.339 3.3400e-04
8.389 3.2894e-04
8.439 3.2179e-04
8.489 3.1375e-04
8.539 3.0689e-04
8.589 2.9915e-04
8.639 2.8744e-04
8.689 2.7792e-04
8.739 2.7489e-04
8.789 2.7251e-04
8.839 2.6995e-04
8.889 2.6780e-04
8.939 2.6642e-04
8.989 2.6513e-04
9.039 2.6364e-04
9.089 2.6342e-04
9.139 2.6157e-04
9.189 2.5830e-04
9.239 2.5556e-04
9.289 2.5234e-04
9.339 2.4769e-04
9.389 2.4345e-04
9.439 2.4273e-04
9.489 2.4144e-04
9.539 2.3881e-04
9.589 2.3594e-04
9.639 2.3294e-04
9.689 2.2923e-04
9.739 2.2531e-04
9.789 2.2267e-04
9.839 2.1908e-04
9.889 2.1495e-04
9.939 2.1044e-04
9.989 2.0550e-04
10.039 1.9925e-04
10.089 1.9299e-04
10.139 1.8981e-04
10.189 1.8677e-04
10.239 1.8319e-04
10.289 1.7946e-04
10.339 1.7605e-04
10.389 1.7253e-04
10.439 1.6948e-04
10.489 1.6721e-04
10.539 1.6405e-04
10.589 1.6040e-04
10.639 1.5714e-04
10.689 1.5421e-04
10.739 1.5014e-04
10.789 1.4676e-04
10.839 1.4531e-04
10.889 1.4364e-04
10.939 1.4180e-04
10.989 1.4033e-04
11.039 1.3896e-04
11.089 1.3740e-04
11.139 1.3600e-04
11.189 1.3559e-04
11.239 1.3467e-04
11.289 1.3378e-04
11.339 1.3348e-04
11.389 1.3343e-04
11.439 1.3268e-04
11.489 1.3225e-04
11.539 1.3317e-04
11.589 1.3421e-04
11.639 1.3526e-04
11.689 1.3625e-04
11.739 1.3658e-04
11.789 1.3629e-04
11.839 1.3623e-04
11.889 1.3615e-04
11.939 1.3496e-04
11.989 1.3362e-04
12.039 1.3255e-04
12.089 1.3158e-04
12.139 1.2953e-04
12.189 1.2774e-04
12.239 1.2646e-04
12.289 1.2458e-04
12.339 1.2262e-04
12.389 1.2078e-04
12.439 1.1893e-04
12.489 1.1513e-04
12.539 1.1180e-04
12.589 1.1094e-04
12.639 1.0986e-04
12.689 1.0856e-04
12.739 1.0722e-04
12.789 1.0564e-04
12.839 1.0362e-04
12.889 1.0219e-04
12.939 1.0135e-04
12.989 9.9786e-05
13.039 9.8118e-05
13.089 9.6711e-05
13.139 9.4907e-05
13.189 9.1854e-05
13.239 8.9492e-05
13.289 8.8296e-05
13.339 8.6584e-05
13.389 8.4566e-05
13.439 8.2700e-05
13.489 8.1267e-05
13.539 7.9984e-05
13.589 7.9240e-05
13.639 7.8983e-05
13.689 7.7711e-05
13.739 7.5853e-05
13.789 7.4823e-05
13.839 7.3033e-05
13.889 7.1053e-05
13.939 7.0229e-05
13.989 7.0107e-05
14.039 6.9698e-05
14.089 6.9223e-05
14.139 6.8879e-05
14.189 6.8687e-05
14.239 6.8751e-05
14.289 6.9411e-05
14.339 7.0004e-05
14.389 6.9826e-05
14.439 6.8745e-05
14.489 6.6015e-05
14.539 6.3841e-05
14.589 6.2437e-05
14.639 6.1648e-05
14.689 6.1120e-05
14.739 6.0358e-05
14.789 5.9281e-05
14.839 5.8416e-05
14.889 5.7863e-05
14.939 5.7502e-05
14.989 5.7400e-05
15.039 5.7318e-05
15.089 5.7069e-05
15.139 5.6710e-05
15.189 5.6070e-05
15.239 5.5388e-05
15.289 5.4745e-05
15.339 5.4361e-05
15.389 5.4083e-05
15.439 5.3758e-05
15.489 5.3375e-05
15.539 5.3057e-05
15.589 5.2844e-05
15.639 5.2680e-05
15.689 5.2627e-05
15.739 5.2590e-05
15.789 5.2429e-05
15.839 5.2163e-05
15.889 5.1808e-05
15.939 5.1514e-05
15.989 5.1257e-05
16.039 5.1147e-05
16.089 5.1114e-05
16.139 5.1006e-05
16.189 5.0834e-05
16.239 5.0659e-05
16.289 5.0490e-05
16.339 5.0356e-05
16.389 5.0236e-05
16.439 5.0096e-05
16.489 4.9842e-05
16.539 4.9467e-05
16.589 4.9071e-05
16.639 4.8689e-05
16.689 4.8402e-05
16.739 4.8227e-05
16.789 4.8084e-05
16.839 4.7875e-05
16.889 4.7603e-05
16.939 4.7298e-05
16.989 4.7046e-05
17.039 4.6854e-05
17.089 4.6719e-05
17.139 4.6541e-05
17.189 4.6280e-05
17.239 4.5966e-05
17.289 4.5670e-05
17.339 4.5455e-05
17.389 4.5310e-05
17.439 4.5227e-05
17.489 4.5139e-05
17.539 4.5002e-05
17.589 4.4824e-05
17.639 4.4643e-05
17.689 4.4482e-05
17.739 4.4363e-05
17.789 4.4274e-05
17.839 4.4157e-05
17.889 4.3997e-05
17.939 4.3794e-05
17.989 4.3608e-05
18.039 4.3444e-05
18.089 4.3320e-05
18.139 4.3245e-05
18.189 4.3178e-05
18.239 4.3073e-05
18.289 4.2933e-05
18.339 4.2778e-05
18.389 4.2654e-05
18.439 4.2569e-05
18.489 4.2511e-05
18.539 4.2416e-05
18.589 4.2260e-05
18.639 4.2068e-05
18.689 4.1902e-05
18.739 4.1769e-05
18.789 4.1682e-05
18.839 4.1638e-05
18.889 4.1590e-05
18.939 4.1502e-05
18.989 4.1364e-05
19.039 4.1224e-05
19.089 4.1122e-05
19.139 4.1062e-05
19.189 4.1022e-05
19.239 4.0951e-05
19.289 4.0827e-05
19.339 4.0685e-05
19.389 4.0547e-05
19.439 4.0430e-05
19.489 4.0348e-05
19.539 4.0305e-05
19.589 4.0253e-05
19.639 4.0166e-05
19.689 4.0052e-05
19.739 3.9942e-05
19.789 3.9863e-05
19.839 3.9816e-05
19.889 3.9793e-05
19.939 3.9747e-05
19.989 3.9662e-05
20.039 3.9547e-05
20.089 3.9432e-05
20.139 3.9327e-05
20.189 3.9257e-05
20.239 3.9217e-05
20.289 3.9168e-05
20.339 3.9099e-05
20.389 3.9014e-05
20.439 3.8935e-05
20.489 3.8876e-05
20.539 3.8843e-05
20.589 3.8826e-05
20.639 3.8791e-05
20.689 3.8729e-05
20.739 3.8648e-05
20.789 3.8557e-05
20.839 3.8485e-05
20.889 3.8445e-05
20.939 3.8429e-05
20.989 3.8400e-05
21.039 3.8349e-05
21.089 3.8284e-05
21.139 3.8219e-05
21.189 3.8164e-05
21.239 3.8137e-05
21.289 3.8122e-05
21.339 3.8084e-05
21.389 3.8015e-05
21.439 3.7926e-05
21.489 3.7841e-05
21.539 3.7769e-05
21.589 3.7733e-05
21.639 3.7713e-05
21.689 3.7668e-05
21.739 3.7600e-05
21.789 3.7522e-05
21.839 3.7450e-05
21.889 3.7395e-05
21.939 3.7369e-05
21.989 3.7363e-05
22.039 3.7315e-05
22.089 3.7235e-05
22.139 3.7147e-05
22.189 3.7052e-05
22.239 3.6984e-05
22.289 3.6945e-05
22.339 3.6928e-05
22.389 3.6887e-05
22.439 3.6815e-05
22.489 3.6737e-05
22.539 3.6668e-05
22.589 3.6621e-05
22.639 3.6605e-05
22.689 3.6602e-05
22.739 3.6562e-05
22.789 3.6485e-05
22.839 3.6404e-05
22.889 3.6319e-05
22.939 3.6257e-05
22.989 3.6222e-05
23.039 3.6207e-05
23.089 3.6152e-05
23.139 3.6064e-05
23.189 3.5972e-05
23.239 3.5894e-05
23.289 3.5841e-05
23.339 3.5828e-05
23.389 3.5836e-05
23.439 3.5780e-05
23.489 3.5693e-05
23.539 3.5579e-05
23.589 3.5452e-05
23.639 3.5338e-05
23.689 3.5259e-05
23.739 3.5203e-05
23.789 3.5125e-05
23.839 3.5020e-05
23.889 3.4899e-05
23.939 3.4803e-05
23.989 3.4714e-05
24.039 3.4641e-05
24.089 3.4575e-05
24.139 3.4475e-05
24.189 3.4347e-05
24.239 3.4202e-05
24.289 3.4044e-05
24.339 3.3895e-05
24.389 3.3778e-05
24.439 3.3667e-05
24.489 3.3509e-05
24.539 3.3315e-05
24.589 3.3115e-05
24.639 3.2917e-05
24.689 3.2744e-05
24.739 3.2605e-05
24.789 3.2474e-05
24.839 3.2309e-05
24.889 3.2114e-05
24.939 3.1890e-05
24.989 3.1674e-05
25.039 3.1507e-05
25.089 3.1383e-05
25.139 3.1272e-05
25.189 3.1132e-05
25.239 3.0977e-05
25.289 3.0830e-05
25.339 3.0696e-05
25.389 3.0587e-05
25.439 3.0506e-05
25.489 3.0423e-05
25.539 3.0323e-05
25.589 3.0198e-05
25.639 3.0059e-05
25.689 2.9903e-05
25.739 2.9772e-05
25.789 2.9681e-05
25.839 2.9577e-05
25.889 2.9432e-05
25.939 2.9245e-05
25.989 2.9059e-05
26.039 2.8904e-05
26.089 2.8773e-05
26.139 2.8665e-05
26.189 2.8552e-05
26.239 2.8395e-05
26.289 2.8194e-05
26.339 2.7969e-05
26.389 2.7734e-05
26.439 2.7521e-05
26.489 2.7339e-05
26.539 2.7146e-05
26.589 2.6904e-05
26.639 2.6637e-05
26.689 2.6371e-05
26.739 2.6123e-05
26.789 2.5903e-05
26.839 2.5702e-05
26.889 2.5489e-05
26.939 2.5217e-05
26.989 2.4898e-05
27.039 2.4583e-05
27.089 2.4273e-05
27.139 2.3982e-05
27.189 2.3735e-05
27.239 2.3479e-05
27.289 2.3175e-05
27.319 2.2993e-05
}\nkEone
\pgfplotstableread{
t E3D
6.439 8.4567e-04
6.489 8.4868e-04
6.539 8.6355e-04
6.589 8.8309e-04
6.639 9.0379e-04
6.689 9.2212e-04
6.739 9.3568e-04
6.789 9.4447e-04
6.839 9.4901e-04
6.889 9.5079e-04
6.939 9.5136e-04
6.959 9.5142e-04
6.989 9.5122e-04
7.039 9.4848e-04
7.089 9.4266e-04
7.139 9.3487e-04
7.189 9.2340e-04
7.239 9.0571e-04
7.289 8.8377e-04
7.339 8.6728e-04
7.389 8.5284e-04
7.439 8.3719e-04
7.489 8.2043e-04
7.539 8.0328e-04
7.589 7.8686e-04
7.639 7.7245e-04
7.689 7.5873e-04
7.739 7.4036e-04
7.789 7.1928e-04
7.839 6.9946e-04
7.889 6.7832e-04
7.939 6.5116e-04
7.989 6.2608e-04
8.039 6.1239e-04
8.089 6.0123e-04
8.139 5.8989e-04
8.189 5.7902e-04
8.239 5.6955e-04
8.289 5.6200e-04
8.339 5.5658e-04
8.389 5.5259e-04
8.439 5.4527e-04
8.489 5.3634e-04
8.539 5.2831e-04
8.589 5.1847e-04
8.639 5.0402e-04
8.689 4.9072e-04
8.739 4.8561e-04
8.789 4.8133e-04
8.839 4.7608e-04
8.889 4.7067e-04
8.939 4.6553e-04
8.989 4.6078e-04
9.039 4.5623e-04
9.089 4.5276e-04
9.139 4.4694e-04
9.189 4.3983e-04
9.239 4.3332e-04
9.289 4.2627e-04
9.339 4.1639e-04
9.389 4.0757e-04
9.439 4.0434e-04
9.489 4.0176e-04
9.539 3.9828e-04
9.589 3.9438e-04
9.639 3.9060e-04
9.689 3.8697e-04
9.739 3.8382e-04
9.789 3.8214e-04
9.839 3.7889e-04
9.889 3.7459e-04
9.939 3.7046e-04
9.989 3.6626e-04
10.039 3.6014e-04
10.089 3.5479e-04
10.139 3.5361e-04
10.189 3.5286e-04
10.239 3.5166e-04
10.289 3.5077e-04
10.339 3.5064e-04
10.389 3.5058e-04
10.439 3.5093e-04
10.489 3.5247e-04
10.539 3.5290e-04
10.589 3.5258e-04
10.639 3.5217e-04
10.689 3.5105e-04
10.739 3.4750e-04
10.789 3.4416e-04
10.839 3.4433e-04
10.889 3.4492e-04
10.939 3.4489e-04
10.989 3.4477e-04
11.039 3.4485e-04
11.089 3.4496e-04
11.139 3.4560e-04
11.189 3.4683e-04
11.239 3.4677e-04
11.289 3.4623e-04
11.339 3.4585e-04
11.389 3.4447e-04
11.439 3.3974e-04
11.489 3.3673e-04
11.539 3.3838e-04
11.589 3.4037e-04
11.639 3.4199e-04
11.689 3.4371e-04
11.739 3.4552e-04
11.789 3.4742e-04
11.839 3.5013e-04
11.889 3.5332e-04
11.939 3.5545e-04
11.989 3.5738e-04
12.039 3.5919e-04
12.089 3.5946e-04
12.139 3.5644e-04
12.189 3.5564e-04
12.239 3.5820e-04
12.289 3.6093e-04
12.339 3.6352e-04
12.389 3.6627e-04
12.439 3.6918e-04
12.489 3.7246e-04
12.539 3.7659e-04
12.589 3.8086e-04
12.639 3.8406e-04
12.689 3.8712e-04
12.739 3.9031e-04
12.789 3.9202e-04
12.839 3.9133e-04
12.889 3.9282e-04
12.939 3.9748e-04
12.989 4.0196e-04
13.039 4.0586e-04
13.089 4.0931e-04
13.139 4.1276e-04
13.189 4.1655e-04
13.239 4.2121e-04
13.289 4.2572e-04
13.339 4.2860e-04
13.389 4.3104e-04
13.439 4.3362e-04
13.489 4.3462e-04
13.539 4.3349e-04
13.589 4.3561e-04
13.639 4.4025e-04
13.689 4.4406e-04
13.739 4.4679e-04
13.789 4.4911e-04
13.839 4.5239e-04
13.889 4.5632e-04
13.939 4.6065e-04
13.989 4.6514e-04
14.039 4.6866e-04
14.089 4.7209e-04
14.139 4.7539e-04
14.189 4.7799e-04
14.239 4.8061e-04
14.289 4.8515e-04
14.339 4.9049e-04
14.389 4.9508e-04
14.439 4.9820e-04
14.489 5.0072e-04
14.539 5.0217e-04
14.589 5.0296e-04
14.639 5.0511e-04
14.689 5.0813e-04
14.739 5.0841e-04
14.789 5.0734e-04
14.839 5.0797e-04
14.889 5.0917e-04
14.939 5.1108e-04
14.989 5.1536e-04
15.039 5.2021e-04
15.089 5.2370e-04
15.139 5.2434e-04
15.189 5.2401e-04
15.239 5.2244e-04
15.289 5.2183e-04
15.339 5.2429e-04
15.389 5.2711e-04
15.439 5.2650e-04
15.489 5.2380e-04
15.539 5.2278e-04
15.589 5.2161e-04
15.639 5.1945e-04
15.689 5.2053e-04
15.739 5.2245e-04
15.789 5.2320e-04
15.839 5.2168e-04
15.889 5.1965e-04
15.939 5.1638e-04
15.989 5.1380e-04
16.039 5.1410e-04
16.089 5.1551e-04
16.139 5.1138e-04
16.189 5.0733e-04
16.239 5.0579e-04
16.289 5.0516e-04
16.339 5.0344e-04
16.389 5.0325e-04
16.439 5.0377e-04
16.489 5.0270e-04
16.539 5.0001e-04
16.589 4.9649e-04
16.639 4.9100e-04
16.689 4.8635e-04
16.739 4.8472e-04
16.789 4.8366e-04
16.839 4.7729e-04
16.889 4.7207e-04
16.939 4.7007e-04
16.989 4.6789e-04
17.039 4.6667e-04
17.089 4.6634e-04
17.139 4.6493e-04
17.189 4.6149e-04
17.239 4.5742e-04
17.289 4.5170e-04
17.339 4.4353e-04
17.389 4.3631e-04
17.439 4.3290e-04
17.489 4.3036e-04
17.539 4.2389e-04
17.589 4.1814e-04
17.639 4.1445e-04
17.689 4.1122e-04
17.739 4.0955e-04
17.789 4.0880e-04
17.839 4.0632e-04
17.889 4.0254e-04
17.939 3.9822e-04
17.989 3.9114e-04
18.039 3.8190e-04
18.089 3.7458e-04
18.139 3.7057e-04
18.189 3.6681e-04
18.239 3.6091e-04
18.289 3.5518e-04
18.339 3.5052e-04
18.389 3.4661e-04
18.439 3.4420e-04
18.489 3.4265e-04
18.539 3.3949e-04
18.589 3.3547e-04
18.639 3.3088e-04
18.689 3.2388e-04
18.739 3.1652e-04
18.789 3.1113e-04
18.839 3.0753e-04
18.889 3.0367e-04
18.939 2.9882e-04
18.989 2.9376e-04
19.039 2.8920e-04
19.089 2.8547e-04
19.139 2.8317e-04
19.189 2.8133e-04
19.239 2.7829e-04
19.289 2.7479e-04
19.339 2.7103e-04
19.389 2.6619e-04
19.439 2.6180e-04
19.489 2.5876e-04
19.539 2.5652e-04
19.589 2.5397e-04
19.639 2.5077e-04
19.689 2.4725e-04
19.739 2.4403e-04
19.789 2.4138e-04
19.839 2.3978e-04
19.889 2.3832e-04
19.939 2.3617e-04
19.989 2.3376e-04
20.039 2.3109e-04
20.089 2.2810e-04
20.139 2.2562e-04
20.189 2.2381e-04
20.239 2.2238e-04
20.289 2.2081e-04
20.339 2.1892e-04
20.389 2.1675e-04
20.439 2.1479e-04
20.489 2.1316e-04
20.539 2.1212e-04
20.589 2.1112e-04
20.639 2.0978e-04
20.689 2.0823e-04
20.739 2.0654e-04
20.789 2.0471e-04
20.839 2.0331e-04
20.889 2.0232e-04
20.939 2.0148e-04
20.989 2.0047e-04
21.039 1.9922e-04
21.089 1.9786e-04
21.139 1.9659e-04
21.189 1.9558e-04
21.239 1.9491e-04
21.289 1.9426e-04
21.339 1.9338e-04
21.389 1.9237e-04
21.439 1.9127e-04
21.489 1.9015e-04
21.539 1.8930e-04
21.589 1.8870e-04
21.639 1.8819e-04
21.689 1.8756e-04
21.739 1.8677e-04
21.789 1.8592e-04
21.839 1.8515e-04
21.889 1.8454e-04
21.939 1.8413e-04
21.989 1.8374e-04
22.039 1.8325e-04
22.089 1.8260e-04
22.139 1.8188e-04
22.189 1.8118e-04
22.239 1.8064e-04
22.289 1.8028e-04
22.339 1.7997e-04
22.389 1.7955e-04
22.439 1.7903e-04
22.489 1.7845e-04
22.539 1.7794e-04
22.589 1.7753e-04
22.639 1.7728e-04
22.689 1.7705e-04
22.739 1.7673e-04
22.789 1.7627e-04
22.839 1.7573e-04
22.889 1.7517e-04
22.939 1.7471e-04
22.989 1.7440e-04
23.039 1.7415e-04
23.089 1.7379e-04
23.139 1.7333e-04
23.189 1.7281e-04
23.239 1.7239e-04
23.289 1.7206e-04
23.339 1.7189e-04
23.389 1.7171e-04
23.439 1.7145e-04
23.489 1.7101e-04
23.539 1.7047e-04
23.589 1.6990e-04
23.639 1.6941e-04
23.689 1.6907e-04
23.739 1.6876e-04
23.789 1.6833e-04
23.839 1.6778e-04
23.889 1.6722e-04
23.939 1.6676e-04
23.989 1.6637e-04
24.039 1.6617e-04
24.089 1.6596e-04
24.139 1.6568e-04
24.189 1.6520e-04
24.239 1.6464e-04
24.289 1.6403e-04
24.339 1.6348e-04
24.389 1.6309e-04
24.439 1.6275e-04
24.489 1.6231e-04
24.539 1.6175e-04
24.589 1.6119e-04
24.639 1.6075e-04
24.689 1.6042e-04
24.739 1.6029e-04
24.789 1.6010e-04
24.839 1.5983e-04
24.889 1.5935e-04
24.939 1.5880e-04
24.989 1.5817e-04
25.039 1.5763e-04
25.089 1.5726e-04
25.139 1.5691e-04
25.189 1.5646e-04
25.239 1.5586e-04
25.289 1.5528e-04
25.339 1.5480e-04
25.389 1.5444e-04
25.439 1.5425e-04
25.489 1.5400e-04
25.539 1.5364e-04
25.589 1.5310e-04
25.639 1.5247e-04
25.689 1.5182e-04
25.739 1.5128e-04
25.789 1.5088e-04
25.839 1.5048e-04
25.889 1.4996e-04
25.939 1.4929e-04
25.989 1.4865e-04
26.039 1.4811e-04
26.089 1.4770e-04
26.139 1.4743e-04
26.189 1.4711e-04
26.239 1.4669e-04
26.289 1.4611e-04
26.339 1.4546e-04
26.389 1.4484e-04
26.439 1.4432e-04
26.489 1.4395e-04
26.539 1.4356e-04
26.589 1.4307e-04
26.639 1.4246e-04
26.689 1.4191e-04
26.739 1.4144e-04
26.789 1.4110e-04
26.839 1.4091e-04
26.889 1.4068e-04
26.939 1.4032e-04
26.989 1.3984e-04
27.039 1.3925e-04
27.089 1.3867e-04
27.139 1.3821e-04
27.189 1.3795e-04
27.239 1.3765e-04
27.289 1.3728e-04
27.319 1.3701e-04
}\nkEfour
\pgfplotstableread{
lam E
1 1.1848e-05
0.5 5.4196e-06
0.33333 2.0709e-06
0.25 1.3296e-06
0.2 1.1580e-06
0.16667 3.8557e-07
0.14286 2.8777e-07
0.125 2.0203e-07
0.11111 1.3064e-07
0.1 8.3011e-08
0.090909 4.3214e-08
0.083333 3.2087e-08
0.076923 2.3143e-09
0.071429 2.5945e-14
0.066667 3.2641e-15
}\nkSpecOne
\pgfplotstableread{
lam E
4 3.4180e-04
2 7.1280e-05
1.3333 4.9000e-05
1 2.5433e-05
0.8 1.3235e-05
0.66667 9.0411e-06
0.57143 6.3977e-06
0.5 4.2602e-06
0.44444 3.5865e-06
0.4 2.8912e-06
0.36364 2.4385e-06
0.33333 1.8045e-06
0.30769 2.3893e-06
0.28571 1.5626e-06
0.26667 1.3497e-06
0.25 1.5104e-06
0.23529 9.9909e-07
0.22222 1.0837e-06
0.21053 1.1622e-06
0.2 1.0594e-06
0.19048 1.3990e-06
0.18182 8.9690e-07
0.17391 5.9436e-07
0.16667 5.7131e-07
0.16 3.6209e-07
0.15385 2.5845e-07
0.14815 2.5612e-07
0.14286 2.7443e-07
0.13793 1.4510e-07
0.13333 9.8900e-08
0.12903 1.1375e-07
0.125 8.8871e-08
0.12121 7.0216e-08
0.11765 6.8528e-08
0.11429 1.0488e-07
0.11111 6.4003e-08
0.10811 4.8319e-08
0.10526 4.8704e-08
0.10256 5.7321e-08
0.1 3.9230e-08
0.097561 2.6405e-08
0.095238 2.4010e-08
0.093023 2.1282e-08
0.090909 1.4998e-08
0.088889 1.9090e-08
0.086957 1.8069e-08
0.085106 1.5230e-08
0.083333 1.0774e-08
0.081633 1.1049e-08
0.08 9.4163e-09
0.078431 7.1710e-09
0.076923 2.5060e-09
0.075472 7.4291e-11
0.074074 1.1421e-12
0.072727 9.9950e-14
0.071429 1.5970e-14
0.070175 9.0738e-15
0.068966 4.8312e-15
}\nkSpecFour
\begin{tikzpicture}
\begin{axis}[r3d,name=pa,width=9.4cm,xlabel={$tU/c$},ylabel={$\Delta C_T$, span $4c$ $-$ span $c$},xmin=6,xmax=28,ymin=-0.025,ymax=0.025,
    ytick={-0.02,0,0.02},yticklabel style={/pgf/number format/fixed,/pgf/number format/precision=2},scaled y ticks=false]
  \fill[nkIn,opacity=0.10] (axis cs:21.75,-0.025) rectangle (axis cs:27.32,0.025);
  \draw[nkGrey!60] (axis cs:6,0) -- (axis cs:28,0);
  \addplot[nkAcc,line width=0.4pt] table[x=t,y=dCT] {\nkSpanDiff};
  \node[font=\scriptsize,text=nkIn,anchor=north] at (axis cs:24.5,0.024) {mean};
  \node[font=\scriptsize,text=nkGrey!80!black,anchor=south west] at (axis cs:6.3,-0.0245) {$C_T(t)$ itself: $-0.25$ to $0.64$};
  \node[font=\normalsize\bfseries,anchor=south east] at (rel axis cs:-0.07,1.0) {(a)};
\end{axis}
\begin{axis}[r3d,name=pb,width=9.4cm,at={(pa.south west)},anchor=north west,yshift=-1.5cm,xlabel={$tU/c$},ylabel={$E_{3D}$},ymode=log,
    xmin=6,xmax=28,ymin=1e-5,ymax=2e-3,legend style={at={(0.98,0.98)},anchor=north east}]
  \fill[nkIn,opacity=0.10] (axis cs:21.75,1e-5) rectangle (axis cs:27.32,2e-3);
  \addplot[nkOut,thick] table[x=t,y=E3D] {\nkEone};\addlegendentry{$L_z=c$}
  \addplot[nkAcc,thick,densely dashed] table[x=t,y=E3D] {\nkEfour};\addlegendentry{$L_z=4c$}
  \node[font=\normalsize\bfseries,anchor=south east] at (rel axis cs:-0.07,1.0) {(b)};
\end{axis}
\begin{axis}[r3d,name=pc,at={(pa.east)},anchor=west,xshift=1.9cm,ylabel={$\overline{C_T}$},xmin=-0.5,xmax=3.5,
    xtick={0,1,2,3},xticklabels={2D,{3D, $c$},{3D, $4c$},M2},x tick label style={font=\scriptsize},
    ymin=0.198,ymax=0.2035,ytick={0.198,0.200,0.202},yticklabel style={/pgf/number format/fixed,/pgf/number format/precision=3}]
  \node[font=\normalsize\bfseries,anchor=south east] at (rel axis cs:-0.12,1.0) {(c)};
  \draw[nkGrey!60,densely dotted] (axis cs:-0.5,0.20215) -- (axis cs:3.5,0.20215);
  \addplot[nkOut,only marks,mark=*,mark size=2.4pt,error bars/.cd,y dir=both,y explicit]
     coordinates {(0,0.20215) +- (0,0.00007) (1,0.20145) +- (0,0.00004)};
  \addplot[nkAcc,only marks,mark=diamond*,mark size=3.4pt,error bars/.cd,y dir=both,y explicit] coordinates {(2,0.20148) +- (0,0.00003)};
  \addplot[nkGreen,only marks,mark=square*,mark size=2.4pt] coordinates {(3,0.19981)};
\end{axis}
\begin{axis}[r3d,name=pd,at={(pb.east)},anchor=west,xshift=1.9cm,xmode=log,ymode=log,
    xlabel={spanwise wavelength $L_z/m$},ylabel={$E_m\,L_z/c$},
    xmin=0.05,xmax=6,ymin=1e-15,ymax=1e-3,ytick={1e-15,1e-12,1e-9,1e-6,1e-3},
    xtick={0.0625,0.25,1,4},xticklabels={$c/16$,$c/4$,$c$,$4c$},
    legend style={at={(0.98,0.03)},anchor=south east}]
  \node[font=\normalsize\bfseries,anchor=south east] at (rel axis cs:-0.12,1.0) {(d)};
  \addplot[nkOut,thick,mark=*,mark size=1.1pt] table[x=lam,y=E] {\nkSpecOne};\addlegendentry{$L_z=c$}
  \addplot[nkAcc,thick,mark=*,mark size=0.8pt] table[x=lam,y=E] {\nkSpecFour};\addlegendentry{$L_z=4c$}
\end{axis}
\end{tikzpicture}

\caption{Results of the three-dimensional simulations of the pitching foil at $Re=32{,}000$ ($k=4.5$,
$\theta_0=8^\circ$). (a) Difference between the instantaneous thrust with $L_z=4c$ and with $L_z=c$ (span averages, same times);
shaded: the last 8 periods, over which the mean is taken. (b) Energy of the spanwise Fourier modes, $E_{3D}$, from the start of the
three-dimensional runs at $tU/c=6.44$. (c) Mean thrust over the last 8 periods of the 2D and 3D simulations, and the
prediction of the law M2 (constants fitted to the experiments only); error bars: standard deviation of the period means;
dotted: the two-dimensional value. (d) Spanwise energy spectrum at the end of the runs: energy $E_m$ of the Fourier mode $m$,
multiplied by $L_z/c$ so that the two spans are compared per unit wavenumber, against the wavelength $L_z/m$; below the
wavelength $c/13$, the energy is removed by the spectral vanishing viscosity in both spans.}\label{fig:nek_3d}
\end{figure}

For $L_z=4c$, the flow develops differently in the wavelengths longer than one chord. After decreasing to
$3.4\times10^{-4}$ at $tU/c=11.5$, $E_{3D}$ grows again, in the wavelengths $4c$, $2c$ and $4c/3$, to $5.3\times10^{-4}$ at
$tU/c=15.4$, and then decays more slowly than for $L_z=c$, to $1.4\times10^{-4}$ at the end (Fig.~\ref{fig:nek_3d}b).
Figure~\ref{fig:nek_3d_q4} shows that this long-wave three-dimensional flow lies in the older vortices downstream, while the
recently shed vortices remain straight; at the end of the run, the vortices near the foil carry only a weak spanwise variation
($|\omega_x|\lesssim1\,U/c$). At the end, 84\,\% of $E_{3D}$ is in wavelengths longer than one chord, and per unit wavenumber
the spectra of the two spans agree within a factor of two at one chord and shorter (Fig.~\ref{fig:nek_3d}d). Below the
wavelength $c/13$, the energy is removed by the spectral vanishing viscosity, much as in the implicit large-eddy simulations
of Zurman-Nasution et al.~\cite{zurman2020}.

The long waves reduce the thrust while they are large: between $tU/c=14.8$ and 16.9, the mean thrust for $L_z=4c$
is 0.4\,\% lower than for $L_z=c$ (Fig.~\ref{fig:nek_3d}a). As these waves decay, the difference vanishes, and over the last
8 periods $\overline{C_T}=0.20145$ for $L_z=c$ and 0.20148 for $L_z=4c$, which differ by only 0.016\,\%
(Table~\ref{tab:nek_3d}), in agreement with the span study of Zurman-Nasution et al.~\cite{zurman2020}. Similarly, Moriche et
al.~\cite{moriche2016} found for a plunging and pitching NACA~0012 of infinite span at $Re=1000$ (span $3c$) that the vortices
are two-dimensional when shed and become three-dimensional a few chords downstream, while the force histories on the wing
change little (rms within 5\,\%); in their lift-dominated case with a leading-edge vortex, however, the mean lift decreased
by 15\,\% and the small streamwise force changed sign. Both values are
0.3\,\% below the two-dimensional thrust, 0.20215. Since this offset is the same for both spans, while their $E_{3D}$ differs
by a factor of six, we attribute it to small numerical differences between the two- and three-dimensional computations rather
than to the three-dimensional flow. Moreover, the law M2 predicts $\overline{C_T}=0.1998$, within 0.8\,\% of the
three-dimensional thrust.

In brief, at $Re=32{,}000$ a large spanwise disturbance makes the wake three-dimensional, and with a span of four
chords the long spanwise waves grow for several periods. For this motion, however, the three-dimensional flow is carried away
from the foil and decays, and the mean thrust equals the two-dimensional value within 0.35\,\% for both spans. Therefore, the
law and the thrust-efficiency factor obtained from the two-dimensional simulations hold at this condition, which lies at the
lower edge of the range $St_A\approx0.3$--0.6; outside this range, three-dimensional effects can
dominate~\cite{zurman2020}.

\section{Discussion}\label{sec:disc}
The results presented in Section~\ref{sec:results} show that the classical level holds. Once corrected, Garrick's formula
captures how the thrust depends on the frequency, the amplitudes, the phase and the pitch axis, and replacing it by Gordillo's
straight-wake formula or by the nonlinear inviscid simulations makes every law worse. We note that selecting the level-1 law
on the literature data does not make the reduced frequency or the Strouhal number unimportant. Both enter every law through
$\CTG$, which for pure heave is $\pi^3|C(k)|^2St^2$ (Eq.~\eqref{eq:heaveSt}). What does not transfer between the laboratories
are the \emph{additional} dependences on $k$ and $St$ of levels 2 and 3. In the literature data, $St$, $k$, $Re$ and the
facility change together from one laboratory to the next, and therefore these dependences cannot be separated from the
laboratory offsets. The Navier--Stokes simulations of Section~\ref{sec:nektar}, which change one parameter at a time, provide
such data, and on these data each of the terms selected by QIEA improves the prediction.

Our results also show that the answer to which law is best depends on the data. With the pooled literature data, a single
thrust-efficiency factor on Garrick's thrust together with the textbook drag is the most robust law for unseen laboratories.
With the controlled simulations, each term added along the hierarchy improves the prediction, and the full law M2 is as
accurate as the one-constant law. Moreover, the simulations show that the thrust-efficiency factor itself depends on the
Reynolds number, as anticipated by the viscous factor of M1-L, and that the Strouhal term is viscous in origin.

The drag terms of the laws are the least accurate part of the prediction, and they matter: in the experiments
of Vilumbrales-Garcia et al.~\cite{vilumbrales2024} on a pitching NACA~0012 at $Re=17{,}000$--33,000, the thrust increases up
to $Re=28{,}000$ and decreases at $Re=33{,}000$, following the drag of the same foil at rest, which is the dependence that the
drag term of the laws expresses. The simulated drag of the foil at
rest is 11 to 30\,\% higher than the estimate $C_{D0}$, the friction of a flat plate with a thickness correction
(Table~\ref{tab:nek_drag}), because it does not contain the pressure drag of the thick foil, and the difference grows with the
Reynolds number. At $Re=32{,}000$, this error partly cancels a small error of the thrust term: M2 predicts the net thrust
within 1\,\%, and within 4\,\% when $C_{D0}$ is replaced by the simulated drag. We have kept $C_{D0}$ in the laws because it was fixed before the discovery and is available for
any foil without a simulation; a drag fitted to the simulations of the foil at rest over $Re=500$--32,000 would remove most
of this error, and is left for future work.

\subsection{A note on the role of QIEA and QUBO}\label{sec:role}
The main advantage of the proposed framework over symbolic regression alone is that the search for a law is split into
choices that can be made exactly. Symbolic regression is good at finding the ingredients of a law, however it does not find
the law itself: on the worked example of Section~\ref{sec:toy}, \ToyRuns{} runs gave \ToyRuns{} different approximate
formulas, and none of them was the true law. QIEA comes to the rescue for the selection of terms. Since it needs only the value
of the score, it can minimize the leave-one-laboratory-out error, which is not differentiable, and it can enforce the
physical constraints, for example the non-positive drag coefficients and the inviscid limit. On the thrust library it reached
a law within one standard error of the exhaustive optimum in \QieaWithinU{} of 20 runs while evaluating only \QieaPctU\,\% of
the candidates, and for the worked example with \ToyLaws{} candidate laws, where an exhaustive search is not possible, it is
the only practical search. QUBO, on the other hand, turns the approximate constants of a least-squares fit into exact ones, by
writing each constant with a few bits. Together, QIEA and QUBO recover the formulas of Garrick (20 terms) and Gordillo (11
terms) exactly from designed data, every term and every constant, which symbolic regression alone could not do.

It is important to note that the framework did not only reproduce known formulas. On the literature data it discovered the
hierarchy of Section~\ref{sec:hier}, namely the viscous factor $g(\alpha_e,Re)$, the dynamic-stall factor and the Strouhal
term. The Navier--Stokes simulations, which were not used in the selection, confirm these terms: along M1-L, M1-k and M2 the
$R^2$ increases from 0.81 to 0.91 and 0.975, and the Reynolds-number dependence of $s$ is the effect represented by
$g(\alpha_e,Re)$. We also note that when the data cannot support additional terms, as with the pooled literature data, the
leave-one-laboratory-out score of QIEA, together with the one-standard-error rule, prevents the framework from adding them. In brief, the framework recovers known laws
exactly when the data separate the variables, and it does not invent structure when they do not. Both binary problems are in
the form accepted by quantum annealers, and therefore the framework can directly benefit from such hardware.

Another important observation is that the unit of independence is the laboratory. With the literature data, the covariates that
vary mostly between the laboratories allow a law to fit the laboratory offsets. A leave-one-laboratory-out score reduces this
effect, and the blind laboratories expose it. Therefore, what the optimizers need are data that vary one parameter at a time
within a laboratory, such as the simulations of Section~\ref{sec:nektar}.

Finally, we note the limitations of the present study. The values are digitized, with an uncertainty that is typically
0.005--0.05 in $C_T$. Moreover, the theory and the
simulations are two-dimensional while most of the experiments are finite-span, and the simulations at the highest Reynolds
numbers are laminar. The three-dimensional simulations (Section~\ref{sec:nek3d}) test one motion at one
Reynolds number, with periodic spans of one and four chords, and do not include the tip vortices of a finite span.

\section{Summary}\label{sec:conc}
We have developed a quantum-inspired framework for the discovery of a thrust law for heaving and pitching foils that holds
across the laboratories. Here, symbolic regression proposes the ingredients of the law, QIEA selects the terms under a
cross-laboratory score and physical constraints, and QUBO fixes the constants exactly. To this end, we have assembled a database
of \NTotal{} mean-thrust values from eleven experimental and computational studies, which are recovered from the published
figures and mapped to one kinematic convention; \NUsable{} values are used for fitting, where eight laboratories are used for
the selection and three are held back as blind tests. We have verified the classical level with two independent evaluations of
Garrick's thrust, which agree to \VOneErr{} and exposed an error in our first implementation of the leading-edge suction, and
with a vortex-lattice code, which reproduces Theodorsen's function, Wagner's lift growth and the results of
Gordillo~\cite{gordillo2025} within 2\,\%.

The main advantage of the framework is that it turns the search for a law into binary choices which can be made exactly. On
data with a known law, six symbolic-regression runs gave six different approximate formulas, whereas the same runs combined with
QIEA and QUBO gave the exact law (blind $R^2=\ToyBlind$, against at most \ToySRBest{} for any single formula). On designed data,
the framework recovers Garrick's formula (20 terms) and Gordillo's formula (11 terms) exactly, every term and every constant. On
the thrust library, QIEA reached a law within one standard error of the exhaustive optimum in \QieaWithinU{} of 20 runs while
evaluating only \QieaPctU\,\% of the candidates. On the literature data, the framework built a hierarchy of laws, in which the
cross-laboratory $R^2$ increases from \LoloMOneL{} (M1-L) to \LoloMTwo{} (M2), while the one-constant law
$C_T=s\,\CTG-C_{D0}-2\sinsq$ with $s=\SAll$ is the most robust on the three blind data sets (blind $R^2=\SZeroBlindA$,
\SZeroBlindB, \SZeroBlindC).

We have also validated the hierarchy against two-dimensional Navier--Stokes simulations with Nektar++, in which one parameter is
changed at a time and the drag of the foil at rest is removed. The simulations confirm the thrust-efficiency factor,
$s=0.72\pm0.03$, and every level of the hierarchy, whose constants were fitted only to the experiments. Along M1-L, M1-k and M2
each term selected by QIEA improves the prediction, from $R^2=0.81$ to 0.91 and 0.975. Moreover, the simulations show that $s$
increases with the Reynolds number, from 0.44 at $Re=500$ to 0.83 at $Re=32{,}000$, which confirms the viscous factor
$g(\alpha_e,Re)$ discovered by the framework and cannot be identified from the literature data alone. The inviscid
simulations of the same motions show that the Strouhal term of level~3 is viscous in origin. Three-dimensional
simulations at $Re=32{,}000$, started from two-dimensional snapshots placed on different spanwise planes, show that three-dimensional
flow does not change these conclusions for this motion: the disturbance breaks down nonlinearly, and with a span of four chords
long spanwise waves grow for several periods, but the three-dimensional flow is carried away from the foil and decays, and the
mean thrust equals the two-dimensional value within 0.35\,\% for spans of one and four chords, which agree with each other
to 0.016\,\%.

In all the computational experiments we observed that the framework recovers known laws exactly when the data separate the
variables, and does not add terms that are not supported by the data when they do not. For flapping-foil propulsion, Garrick's
linear theory, once evaluated correctly, remains the right baseline, and the corrections discovered by QIEA and QUBO describe
how a real foil departs from it. Running the two binary problems on quantum annealers, extending the baseline to finite span,
and using the framework to design the next experiments and simulations are the natural next steps of this work.

\section*{Acknowledgments}
{\sloppy This material is based upon work supported by the Defense Advanced Research Projects Agency (DARPA) and the Naval Information Warfare Center (NIWC) Pacific under Contract No.~N660012624005.\par}

We are grateful to Dr.~Mukund Vengalattore, DARPA Program Manager, for his vision and for his support of this program.

We thank Prof.~Alexander~J.~Smits (Princeton University), Prof.~Tyler Van~Buren (University of Delaware), and Prof.~Daniel Floryan (University of Houston) for generously sharing digital data from their experiments.

We dedicate this paper to the late Prof.~Charles~H.~K.~Williamson, whose experimental work with Dr.~Andrew~W.~Mackowski forms an integral component of the results presented here.

\bibliographystyle{unsrt}
\bibliography{refs}
\end{document}